\RequirePackage{fix-cm}
\PassOptionsToPackage{table}{xcolor}
\documentclass[smallextended]{svjour3}       %
\smartqed  %
\usepackage{graphicx}
\usepackage{url}
\usepackage{amsmath,fvextra}
\usepackage{adjustbox}
\usepackage{multirow}
\usepackage{booktabs}
\DeclareFontShape{OMX}{cmex}{m}{n}{<-> cmex10}{} %
\usepackage[font=small]{caption}
\usepackage{float}
\usepackage{subcaption}
\usepackage{rotating}

\usepackage[
  backend=biber,
  style=numeric,
  sorting=none
]{biblatex}
\usepackage{tcolorbox}
\usepackage{xspace}

\usepackage{siunitx}
\usepackage{array}

\definecolor{headerblack}{RGB}{25,25,25}
\definecolor{rowgray}{RGB}{245,245,245}
\definecolor{summarygray}{RGB}{225,225,225}

\usepackage[normalem]{ulem}
\usepackage{tikz}

\newcommand{\blackcircled}[1]{%
  \tikz[baseline=-0.6ex]{
    \node[circle, fill=black, text=white, inner sep=1.2pt,
          font=\scriptsize\bfseries] {#1};
  }%
}

\usepackage{makecell}
\newcommand{\approach}{\textsc{LLM4CCI}\xspace}
\newcommand*\circled[1]{%
       \tikz[baseline=(C.base)]\node[draw,circle,inner sep=0.5pt](C) {#1};\!}

\journalname{}
\begin{document}

\title{Code Change Intent Prediction: A Comparative and Instance Space Analysis of Large Language Models}

\titlerunning{Code Change Intent Prediction with LLMs}

\authorrunning{Oukhay et al.}

\author{Issam Oukhay \and Moataz Chouchen \and Ali Ouni \and Mahi Begoug \and Fatemeh H. Fard}

\institute{
             Issam Oukhay \at
              ÉTS Montreal, University of Quebec, Canada \\
              \email{issam.oukhay.1@ens.etsmtl.ca}
           \and
            Moataz Chouchen \at
              Concordia University, Canada \\
              \email{moataz.chouchen@concordia.ca}
            \and
           Ali Ouni \at
              ÉTS Montreal, University of Quebec, Canada \\
              \email{ali.ouni@etsmtl.ca}
           \and
            Mahi Begoug \at
              ÉTS Montreal, University of Quebec, Canada \\
              \email{mahi.begoug.1@ens.etsmtl.ca}
           \and
           Fatemeh H. Fard \at
              University of British Columbia, Canada \\
              \email{fatemeh.fard@ubc.ca}
}

\renewcommand{\makeheadbox}{}
\date{}

\maketitle

\begin{abstract}
Source code evolves through changes that fix defects, add features, refactor code, or improve performance. Understanding the intent behind these changes is essential for supporting Modern Code Review (MCR). Accurate intent inference helps reviewers interpret modifications and improves review quality. Prior studies have attempted to infer change intent using simple heuristics, such as keyword matching in commit messages. However, these heuristics are often ambiguous, inconsistent, and fail to capture nuanced intentions.
In this paper, we introduce \approach, an approach that uses Large Language Models (LLMs) to predict the intent of a Gerrit code change from both its textual description and its source code modifications. We evaluate \approach on 1,134 code changes from three large open-source projects, Android, OpenStack, and Qt, labeled with seven intents. We compare eight LLMs, proprietary and open-weight, general-purpose and code-specialized, under zero-shot and few-shot prompting, and compare the best ones with a keyword heuristic, traditional Machine Learning (ML) classifiers, and fine-tuned transformer encoders. We then use Instance Space Analysis (ISA) to study how the characteristics of each change relate to LLM performance. DeepSeek, GPT-4o, and Gemini form the top group, with a macro-F1 of 0.76--0.80, and outperform all baselines, the strongest baseline, GraphCodeBERT, reaches 0.56, and the heuristic 0.47. Few-shot prompting does not meaningfully change the top LLMs, and deprecate is the hardest intent. ISA shows that changes submitted by automated accounts, such as bot merges, are the hardest for almost all LLMs. Longer titles are associated with lower performance, and when the LLMs fail, they mostly miss intents rather than add them. Our results help practitioners choose an LLM for intent-aware code review and show on which changes its predictions need care.

\end{abstract}

\section{Introduction}
\label{intro}

Code review is a collaborative quality assurance process where developers assess code changes before merging~\cite{mccintosh2016empirical}. In Modern Code Review (MCR), developers submit code revisions through platforms such as Gerrit\footnote{\url{https://www.gerritcodereview.com}} or GitHub\footnote{\url{https://github.com}}, where reviewers provide feedback until the change is accepted or rejected~\cite{chouchen2024multicr,meqdadi2019mining}. These changes may include bug fixes, refactorings, new features, or documentation updates~\cite{paixao2020behind,beller2014modern}. Review effectiveness depends on understanding submissions~\cite{ochodek2022automated},yet developers spend 10--15\% of project effort on review~\cite{bosu2016process,yang2024survey}. A central challenge is that the intent behind a code change, referred to as Code Change Intent (CCI), is often not explicitly stated at submission time~\cite{meng2021classifying,meqdadi2013towards,alomar2022documentation}. Reviewers must therefore infer whether a change fixes a defect, introduces a new feature, or restructures existing functionality~\cite{tsay2014influence,ebert2019confusion}, which increases cognitive load~\cite{bacchelli2013expectations}, prolongs review time~\cite{thongtanunam2017review}, and can lead to inappropriate levels of scrutiny~\cite{thongtanunam2015should,wang2021large}. CCI classification is complementary to review comment generation~\cite{hong2022commentfinder,tufano2021towards,tufano2022using}. While comment generation produces textual feedback, CCI acts as an upstream task that characterizes the nature of a change, enabling reviewers to prioritize critical changes such as bug fixes over lower-priority modifications.

To automate CCI classification, existing approaches build on Swanson's taxonomy of \textit{Corrective}, \textit{Perfective}, and \textit{Adaptive} changes~\cite{swanson1976dimensions}, proposing techniques ranging from rule-based keyword matching in commit messages~\cite{meqdadi2019mining,honel2020using}, to traditional ML models that extract features from commit metadata~\cite{hindle2009automatic,levin2017boosting,zafar2019towards}, DL models that learn semantic representations from code changes~\cite{sarwar2020multi,ghadhab2021augmenting}, and more recently, LLM-based methods~\cite{oukhay2025performance}. Yet most methods treat CCI as single-label, rely on either the natural-language message or the code changes, and report only aggregate metrics that mask failures on rare intents and treat all intents equally. As a result, practitioners still lack tools that can consistently support intent-aware code review across diverse projects and change types.

Prior approaches present distinct shortcomings that limit their effectiveness. Heuristic methods~\cite{wang2021large,meqdadi2019mining} merely rely on predefined keyword patterns that often lead to misclassifications. %
Traditional ML models~\cite{hindle2009automatic,levin2017boosting,yan2016automatically} depend on hand-crafted features from commit messages, missing relationships with code modifications. DL approaches~\cite{sarwar2020multi,ghadhab2021augmenting} require large labeled sets and degrade in cross-project settings. LLM-based work, including our prior study~\cite{oukhay2025performance}, demonstrated feasibility but evaluated only a single model on aggregate metrics, providing no insight into instance-level characteristics driving success or failure. Although LLMs have proven effective for related SE tasks such as code summarization~\cite{zheng2025towards}, code review~\cite{zhang2023critical,khelifi2024gitrev}, and bug localization~\cite{wang2024software}, their application to CCI remains poorly understood. Two fundamental gaps persist across all prior work. First, relying on ``on-average'' performance masks critical per-instance failures, a missed bug fix demands far more scrutiny than a misclassified documentation update, yet average metrics treat both errors equally. Second, existing approaches lack the capability to learn the full context of a code change, heuristics and ML models operate on commit messages or metadata alone, while DL models encode only partial representations.

In this paper, we introduce LLM4CCI, an automated approach that leverages LLMs to predict code change intent by jointly modeling title, description, and source code changes. First, we compare eight LLMs, proprietary and open-weight, general-purpose and code-specialized, under zero-shot and few-shot prompting. Each change is turned into a natural-language prompt that contains its title, description, list of changed files, and diff. Second, we  tailor Instance Space Analysis (ISA)~\cite{smith2023instance} to provide a fine-grained understanding of model behavior by analyzing its performance at the instance level. According to the No-Free-Lunch (NFL) theorem~\cite{culberson1998futility,igel2005no}, no single model performs optimally across all problem instances. ISA allows us to identify \textit{where} in the problem space each LLM succeeds or struggles, characterizing model footprints through area, density, and purity metrics. Third, we examine how 43 instance-level features, describing the structure, complexity, history, and text of each change, relate to LLM performance, and why the LLMs fail. Together, LLM4CCI and ISA form a unified framework where LLM4CCI provides the classification capability, while ISA provides the diagnostic lens needed to understand it effectively.

We evaluate \approach on 1,134 code changes from Android, OpenStack, and Qt, labeled with seven intents. DeepSeek, GPT-4o, and Gemini form the top group in both prompting settings, with a macro-F1 of 0.76--0.80. DeepSeek has the highest score, but its lead over GPT-4o and Gemini is negligible in size. The open-weight LLMs perform significantly lower (small to medium effect sizes), Qwen is the strongest of them, and the code-specialized CodeLlama is the weakest. Few-shot prompting does not meaningfully change the top LLMs, and its effect on the open-weight LLMs is small and model-dependent. The three top LLMs outperform the heuristic (macro-F1 0.47), all ML classifiers (at most 0.43), and all fine-tuned encoders (at most 0.56, for GraphCodeBERT). This holds in every project at the change level, although the gap is small or negligible on Qt and OpenStack. ISA shows that changes submitted by automated accounts are the hardest for almost all LLMs. Elsewhere, the top LLMs perform evenly, whereas each weaker LLM does best in its own region. DeepSeek has the largest and purest footprint, the footprints of the open-weight LLMs mix good and bad predictions, and CodeLlama has no region where it is the best LLM. When the LLMs fail, they mostly miss intents, especially deprecate and resource. For practitioners, these results suggest using one of the top LLMs and checking its predictions on changes from automated accounts and on rare intents. For researchers, they open directions for intent-specific prompting and for choosing a model according to the region of a change in the instance space.

Our findings suggest that LLMs that read both the description and the code can support intent-aware code review, but that their errors concentrate on specific kinds of changes, which ISA helps to identify.

\subsection{Novelty statement}

This paper extends our previous work, published in the International Conference on Software Analysis, Evolution and Reengineering (SANER)~\cite{oukhay2025performance}, in the following ways:

\begin{itemize}
   \item We build a labeled dataset of 1,134 code changes from Android, OpenStack, and Qt.

    \item We extend our approach from a single LLM to eight LLMs, under zero-shot and few-shot prompting, and benchmark them against heuristic, traditional ML, and transformer-based baselines.

    \item We tailor and integrate Instance Space Analysis (ISA) to investigate LLMs behavior at the instance level. To the best of our knowledge, this is the first study to use ISA for diagnosing LLM behavior, defining each LLM's \textit{footprint} as the region of the instance space where it is expected to perform well.

    \item We present a visual mapping of the distribution of instance-level features and LLM performance across the instance space, which enables the identification of feature-driven patterns that influence model effectiveness and highlights regions where different techniques excel or fail.

\end{itemize}

\subsection{Open Science}
All experimental artifacts including datasets, scripts, and results are released as part of a publicly available replication package to support reproducibility and facilitate future research\footnote{\url{https://zenodo.org/records/24098069}}.

\section{Background \& Motivation}
\label{background}

This section provides the necessary background for our study as wel as a motivating example.
\subsection{Code Review Process}

\begin{figure}[ht]
    \centering
    \includegraphics[width=0.9\textwidth]{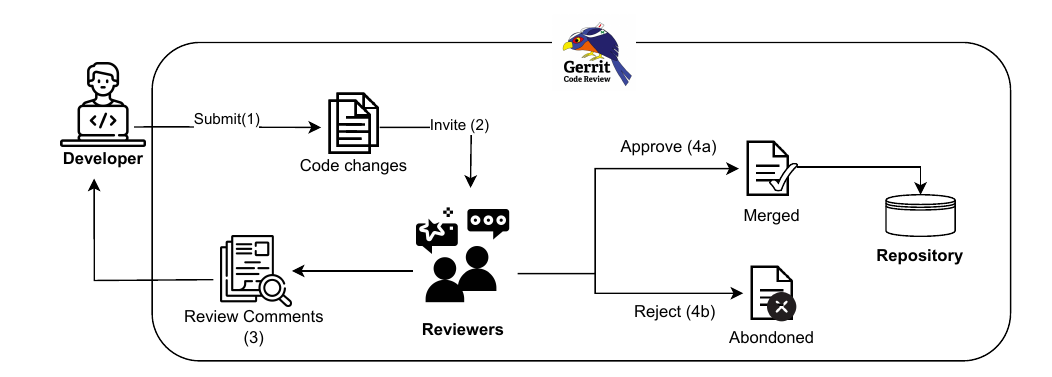}
    \caption{Gerrit code review process}
    \label{fig:process}
\end{figure}

Code review is a widely used quality assurance practice in modern software engineering, where developers systematically examine code changes to detect defects, improve design, and ensure adherence to project standards. Figure \ref{fig:process}  shows the code review process as supported by Gerrit\footnote{\url{https://www.gerritcodereview.com}}, a widely used MCR tool \cite{chouchen2023learning}. A developer submits a patch (1), Gerrit assigns reviewers (2), who provide feedback (3) across revisions until the patch is merged (4a) or rejected (4b)~\cite{fregnan2022evolution,ruangwan2019impact,mukadam2013gerrit}.
Our study specifically contributes where reviewers are selected and begin assessing the code change, helping them to understand the purpose of the code change. This understanding allows them to allocate their attention more effectively and tailor their feedback to the nature of the change (e.g., bug fix, feature addition, refactoring).

\subsection{Motivating Example}

\begin{figure*}
    \centering
    \includegraphics[width=0.9\textwidth]{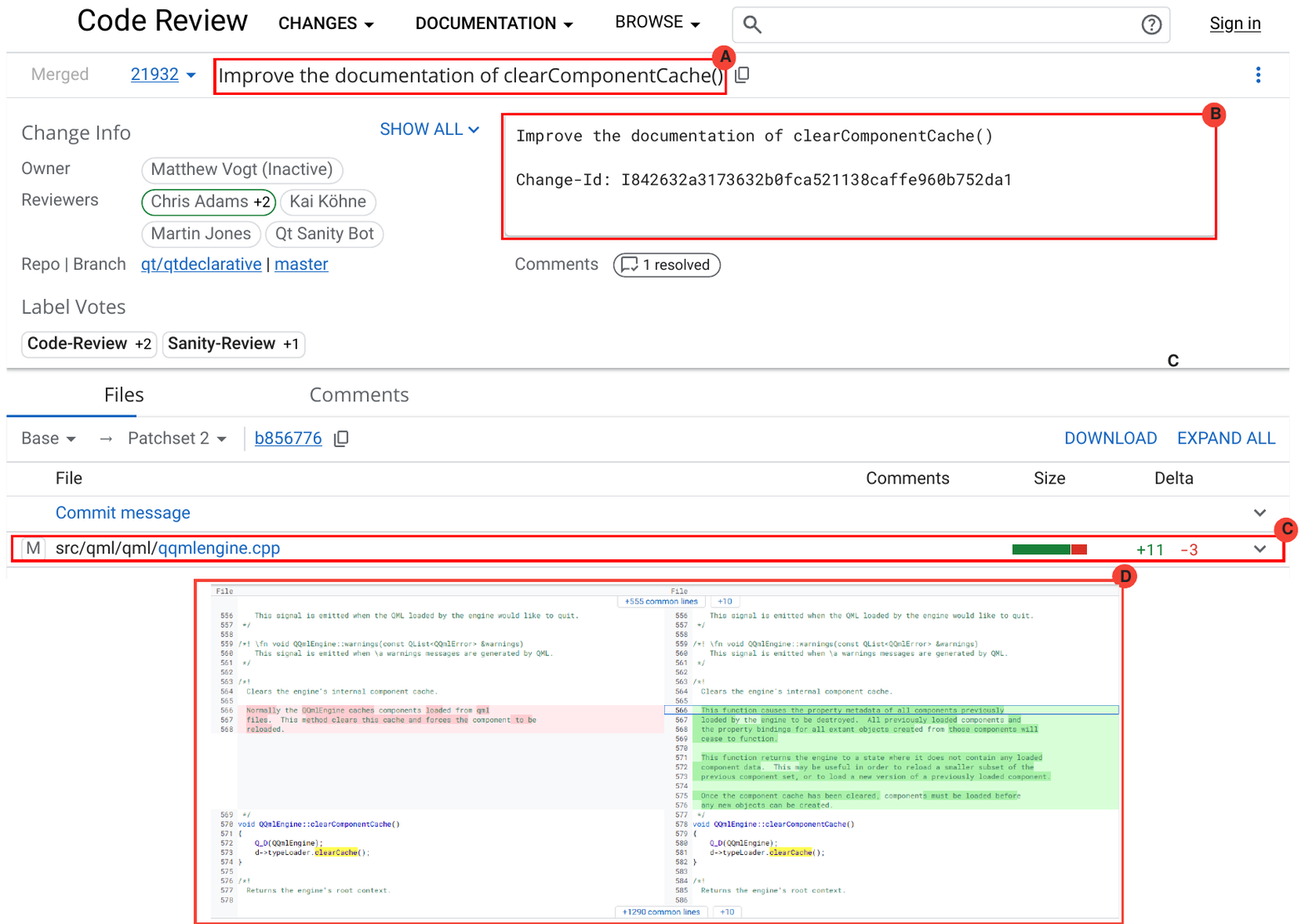}
    \caption{Example of code change from the QT project, code change ID \#21932.\protect\footnotemark}
    \label{fig:example_qt}
\end{figure*}

We illustrate limitations of current code change classification methods through a Qt project example (Change \#21932)\footnotemark, illustrated in Figure~\ref{fig:example_qt}. The commit message says, ``Improve the documentation of ..." (see parts \circled{A} and \circled{B} from Figure~\ref{fig:example_qt}), having the only change is made to the file \texttt{src/\allowbreak qml/\allowbreak qml/\allowbreak qqmlengine.cpp}, where comments were added to explain the method named \texttt{QQmlEngine::\allowbreak clearComponentCache()} (see parts \circled{C} and \circled{D}). This is a documentation update, which should fall under the ``Resource'' category which refer to modifications involving non-functional artifacts such as documentation, configuration files, or other auxiliary resources. However, the commit was wrongly classified as a ``Feature'' by the rule-based method proposed by Wang et al. \cite{wang2021large}. This method uses fixed keywords found in commit messages to decide the intent. For instance, if the message contains words like ``bug” or ``fix” (but not ``test case”), it is marked as a ``Bug Fix” code change; if it has ``add” or ``update”, it is labeled as a ``Feature.” In this example, the word ``improve” triggered a ``Feature” label, even though the actual change was only related to documentation. While this keyword-based method claims over 80\% accuracy, it often fails when commit messages are unclear or use unusual wording. This example highlights how keywords like ``improve'' can be misinterpreted as feature development when the actual intent is documentation enhancement (``Resource'' change).

\footnotetext{\url{https://codereview.qt-project.org/q/21932}}

\subsection{Instance Space Analysis Framework}
\label{sec:isa}

Instance Space Analysis (ISA) \cite{neelofar2022instance} visualizes algorithm performance across individual instances rather than aggregates, addressing the \emph{Algorithm Selection Problem (ASP)} \cite{rice1976algorithm} by revealing which instances are easy or hard and why. The goal in our case is to identify, from a set of candidate LLMs, the one most likely to yield optimal performance, where optimal performance refers to the model's ability to consistently perform well across a diverse range of instances in the feature space, especially for critical changes that require urgent attention. To support this, four distinct spaces must be defined \cite{smith2023instance}:
\begin{enumerate}
    \item \textbf{Problem Space} $\mathcal{P}$:
  The set of all problems or problem classes under consideration. Each problem may define a domain or context in which instances are drawn, and algorithms are applied. For example, in the context of code change intent classification, $\mathcal{P}$ represents all code changes whose intent can be predicted by different LLMs.

  \item \textbf{Feature Space} $\mathcal{F}$:
  The set of feature vectors extracted from instances. A feature extraction function maps each instance to its corresponding feature representation \cite{smith2023instance}. In our case $\mathcal{F}$ contains the characteristics of each problem instance.

  \item \textbf{Algorithm Space} $\mathcal{A}$:
  The set of candidate models. Each $\alpha \in \mathcal{A}$ is a potential LLM that can be applied to solve problem instances \cite{neelofar2022instance}.

  \item \textbf{Performance Space} $\mathcal{Y}$:
  This space includes a measure of ``goodness” that evaluates the effectiveness of LLMs in predicting the intents behind each instance in the Problem Space $\mathcal{P}$.

\end{enumerate}

\begin{figure}
    \centering
    \includegraphics[width=0.65\textwidth]{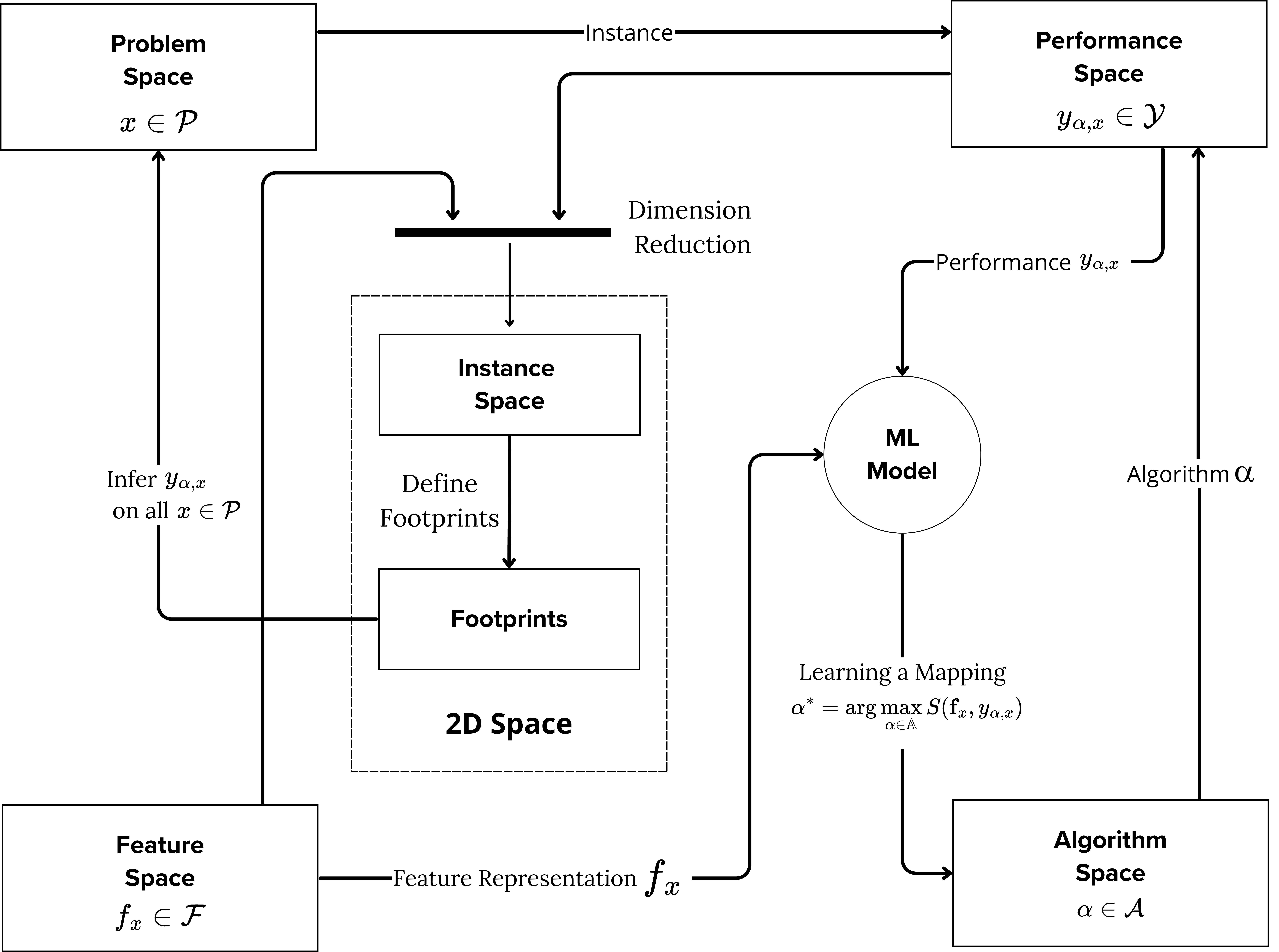}
    \caption{Instance Space Analysis}
    \label{fig:instance}
\end{figure}

As shown in Figure \ref{fig:instance}, a test instance $x$ from the problem space $\mathcal{P}$ is represented as a feature vector. A set of candidate LLMs is evaluated on this instance using a predefined performance metric, namely the Jaccard Score. The choice of this metric is highly motivated by the fact that it's widely adopted for multi-label classification problems \cite{gouk2016learning}. Repeating this process across all instances in $\mathcal{P}$ results in the construction of a meta-dataset, which contains both the feature vectors and the corresponding performance scores of each algorithm (In our work algorithm is one of the LLMs). The objective of algorithm selection is to learn a mapping from a feature vector $f(x) \in \mathcal{F}$ to an algorithm $\alpha^* \in \mathcal{A}$ such that $\alpha^*$ achieves the highest performance on a given instance $x$ among all algorithms in the set $\mathcal{A}$ \cite{de2022algorithm}. This is done by training a machine learning model on a dataset that contains feature representations of instances along with the performance outcomes of each candidate algorithm on those instances \cite{sun2024instance}. Following the ISA methodology~\cite{smith2023instance}, feature selection identifies the most performance-correlated features, and PILOT~\cite{smith2023instance} projects the data into a 2D space that preserves topological structure and reveals linear feature-performance relationships. Within the Instance Space Analysis (ISA) framework, the regions where an algorithm performs effectively are referred to as its \emph{footprint} $\phi$. These footprints are categorized into \emph{Good} and \emph{Best} regions. A Good footprint denotes areas where the algorithm achieves satisfactory performance, whereas a Best footprint corresponds to regions where the algorithm outperforms all others. Each footprint is characterized by three metrics: area ($\alpha$), representing the size of the footprint; density ($\rho$), referring to the number of instances enclosed within the footprint; and purity, indicating the percentage of correctly predicted instances among those included.($\mathcal{P}$). Higher values across these metrics indicate stronger and more consistent performance. In summary, the ISA methodology involves several steps, as detailed in previous studies \cite{munoz2018instance,smith2023instance}. These steps include (1) constructing the meta-dataset, (2) selecting the relevant features, (3) projecting the data into a two-dimensional instance space, and (4) identifying algorithm footprints $\phi$ to analyze their behavior across the problem space.

\textbf{Projection with PILOT.} ISA places the instances on a 2D map with PILOT (Projecting Instances with Linearly Observable Trends)~\cite{munoz2018instance,smith2023instance}, a projection method designed for ISA. Let $\tilde{F}$ be the matrix of the selected features and $Y$ the matrix of the performance of the algorithms. PILOT looks for a linear mapping $A_r$ from the features to the 2D coordinates $Z$ such that both the features and the performance can be predicted linearly from the position of an instance on the map. It solves
\begin{equation}
\min_{A_r, B_r, C_r} \lVert \tilde{F} - B_r Z \rVert_F^2 + \lVert Y - C_r Z \rVert_F^2, \qquad Z = A_r \tilde{F}.
\label{eq:pilot}
\end{equation}
Each feature and the performance of each algorithm therefore vary linearly across the map, from low values on one side to high values on the other, and each axis is a weighted sum of the features. This problem has infinitely many optimal solutions~\cite{munoz2018instance}. PILOT solves it 30 times and keeps the solution with the highest topological preservation $T_p$, defined as the correlation between the pairwise distances of the instances in the feature space and on the map~\cite{smith2023instance}
\begin{equation}
T_p = \operatorname{corr}\big(\lVert f_i - f_j \rVert,\ \lVert z_i - z_j \rVert\big).
\label{eq:topo}
\end{equation}

\section{Related Work}
\label{related_works}
In this section, we examine related work relevant to our study.

\paragraph{Code Change Intent Classification}

Understanding the purpose or intent behind code changes has been a key research topic in software engineering to support automation. This line of work began with Swanson's early study \cite{swanson1976dimensions}, which classified software maintenance into three types: \textit{corrective}, \textit{adaptive}, and \textit{perfective}. Buckley et al.~\cite{buckley2005towards} expanded this idea by creating a broader framework to describe how software evolves over time. Later, Mockus et al.~\cite{mockus2000identifying} analyzed historical software data to better understand why changes were made, linking them to Swanson's categories. Hassan~\cite{hassan2008automated} built on this by proposing an automated method to classify code changes such as bug fixes, general updates, or new features. Hindle et al.~\cite{hindle2009automatic} further refined this work by adding more detailed categories like feature additions and non-functional improvements. Yan et al.~\cite{yan2016automatically} introduced a machine learning model, based on a method called DPLSA, that could classify code changes into Swanson's categories with an average F-measure of about 0.76. More recently, Wang et al.~\cite{wang2021large} proposed a heuristic-based approach that uses predefined keywords in the commit title and description to infer intent. While this method achieved over 80\% accuracy, such heuristics tend to be rigid and error-prone, particularly in large-scale or fast-evolving projects. Recent advances have expanded this field. Heri\v{c}ko et al.~\cite{herivcko2024commit} proposed a commit-level intent classification method that extracts semantic features directly from source code modifications rather than relying solely on commit messages. Their method fine-tunes a pre-trained transformer-based code model (i.e., CodeBERT and GraphCodeBERT) with task-adaptive pre-training, and aggregates fine-grained change embeddings into a single commit-level representation. They report improved classification accuracy over prior code-representation baselines for categorizing commits by their maintenance intent. Their work builds on code-domain pre-trained transformers, namely CodeBERT~\cite{feng2020codebert} and GraphCodeBERT~\cite{guo2020graphcodebert}, which are trained jointly on source code and natural language. More recently, Zeng et al.~\cite{zeng2025first} studied fine-grained commit classification under the Conventional Commits Specification, which defines ten commit types (e.g., \texttt{feat}, \texttt{fix}, \texttt{docs}). Analyzing developer questions on GitHub and Stack Overflow, they found type confusion to be the main obstacle to consistent labeling, proposed clearer type definitions, and trained an automated classifier that reached a promising accuracy. A related line of work targets bug-fixing changes specifically, the SZZ algorithm~\cite{sliwerski2005changes} links version-control changes to bug reports to locate fix-inducing changes and underpins most modern defect datasets~\cite{lyu2024evaluating}. Code change intent prediction generalizes this bug-fix/non-bug-fix distinction to a multi-label setting that also covers feature, refactor, test, and other intents. Similarly, in our prior work~\cite{oukhay2025performance}, we evaluated LLM for code change intent classification on a different dataset, demonstrating that models like Gemini can outperform traditional approaches by up to 47\% on macro F1-score metrics when properly prompted with both commit messages and code diffs.

\paragraph{ISA for Software Engineering }

ISA is gaining popularity in software engineering as a methodology for understanding algorithm performance across diverse problem instances. Unlike traditional evaluation methods that only report average performance, ISA provides a more detailed view that can uncover biases in dataset selection and support the design of more balanced and realistic test suites~\cite{smith2023instance}.
In the field of Search-Based Software Engineering (SBSE), Neelofar et al.~\cite{neelofar2022instance} used ISA to analyze search-based software testing techniques. ISA helped them identify which types of problems were harder to solve and showed how diverse and effective commonly used benchmarks really are. More generally, ISA works by representing each test case as a set of features (called a feature vector), allowing researchers to map out the full space of possible problems~\cite{smith2023instance}. This makes it easier to see how algorithm performance changes based on the nature of each problem. ISA has also been used in machine learning to analyze regression models. For example, Muñoz et al.~\cite{munoz2021instance} applied ISA across thousands of datasets to explore how well different models perform. Their results showed patterns in how similar or difficult certain problems are, and helped highlight strengths and weaknesses in widely used datasets. Recent applications of ISA in software engineering have expanded its utility. Crespo et al.~\cite{crespo2025instance} applied ISA to autonomous vehicle testing, identifying key features of test scenarios associated with their effectiveness. Their work demonstrated that ISA can help characterize and prioritize test scenarios that are more likely to reveal safety-critical failures.

\paragraph{Large Language Model for Code Review}

LLMs have rapidly evolved to become instrumental across various software engineering domains. Recent developments have specifically focused on LLMs for code review tasks. Cihan et al.~\cite{cihan2025evaluating} evaluated GPT-4o and Gemini 2.0 Flash for code review and found that, when given problem descriptions, GPT-4o corrected 67.83\% of 492 code blocks of varying correctness, and that performance declined without problem descriptions. Yu et al.~\cite{yu2024fine} introduced a fine-tuned LLM specifically designed to improve both the accuracy and comprehensibility of automated code reviews. Similarly, Jaoua et al.~\cite{jaoua2025combining} proposed a hybrid approach that combines LLMs with static analyzers for code review generation. Tufano et al~\cite{tufano2022using} demonstrated that pre-training a T5 model on code-specific corpora (including Stack Overflow and CodeSearchNet) substantially boosts performance on three code review tasks, generating revised code, producing reviewer comments, and implementing reviewer-requested changes from natural language descriptions. A literature review by Hou et al.~\cite{hou2024large} analyzed 395 papers on LLMs for software engineering, categorizing applications across the software development lifecycle and identifying key challenges and opportunities. Their analysis revealed that while LLMs show promising results for many SE tasks, challenges remain in areas such as explainability, consistency, and domain adaptation. By introducing \approach, we position our work at the intersection of LLM-based SE tools and collaborative software development practices. Our approach jointly models source code and human description to support multi-label classification which addresses a broader need in code review workflows, including review assignment, prioritization, and effort estimation. CCI can serve as a pre-processing step that provides intent-aware context to comment and review generation models. Furthermore, we go beyond traditional performance reporting by integrating ISA to understand the structural and semantic factors that shape LLM effectiveness.

\section{Methodology}
\label{approach}
\label{study_setup}

This section describes our empirical study. Section~\ref{sec:method-goal} states its goal and research questions. Section~\ref{sec:method-context} describes the studied projects and the classification task. Section~\ref{sec:dataset_preparation} explains how we built and labeled the dataset. Section~\ref{sec:method-setup} describes the inputs, the prompts, and the evaluated models and baselines. Section~\ref{sec:method-analysis} specifies the analysis for each research question.

\subsection{Goal and Research Questions}
\label{sec:method-goal}

Our goal is to evaluate how well LLMs classify the intent of code changes submitted for review, and to characterize the changes on which they succeed or fail. We address four research questions.

\textbf{RQ1: What is the performance of LLMs in predicting code change intent?} We measure the classification performance of eight LLMs that differ in size, access, and specialization, under zero-shot and few-shot prompting.

\textbf{RQ2: How do LLMs compare to traditional ML and DL approaches in predicting code change intents?} We compare the best-ranked LLMs of RQ1 with a keyword heuristic, traditional machine learning (ML) classifiers, and fine-tuned deep learning (DL) encoders, all evaluated on the same changes.

\textbf{RQ3: What influences the effectiveness of LLMs for code change intent prediction?} We use Instance Space Analysis (ISA) to identify the characteristics of code changes that are associated with the performance of the LLMs.

\textbf{RQ4: What are the strengths and weaknesses of LLMs in code change intent classification?} We use the ISA footprints of each LLM and an analysis of its misclassifications to identify the types of changes on which it performs well and the errors it makes.

\subsection{Study Context}
\label{sec:method-context}
We study code changes from three open-source projects that use Gerrit\footnote{\url{https://www.gerritcodereview.com}} for code review, Android, a mobile operating system; OpenStack, a cloud infrastructure platform; and Qt, a cross-platform GUI framework. All three have long review histories and are widely used in code review research~\cite{mukadam2013gerrit,thongtanunam2015should,alomar2022code}. They are also the projects studied by Wang et al.~\cite{wang2021large}, which keeps our results comparable with this prior work on code change intent. The unit of analysis is a code change at its first submission for review. Each change is assigned one or more of the seven intents defined in Table~\ref{table:commit-intent}, so the task is multi-label classification: a single change can serve several purposes~\cite{hindle2008large,paixao2020behind}.

\begin{table}[ht]
    \centering
    \fontsize{8.5}{10}\selectfont
    \setlength{\tabcolsep}{5pt}
    \renewcommand{\arraystretch}{0.5}

    \caption{Code change intent definitions %
    }
    \label{table:commit-intent}

    \begin{adjustbox}{max width=\linewidth,max totalheight=0.88\textheight}
\begin{tabular}{
        >{\raggedright\arraybackslash}p{2.0cm}
        >{\raggedright\arraybackslash}p{9.0cm}
    }
        \toprule

        \rowcolor{headerblack}
        \color{white}\textbf{Intent} &
        \color{white}\textbf{Definition} \\[-0.3pt]

        \midrule

        Bug Fix
            & Addresses errors or defects in the code, excluding updates to test cases \\

        \rowcolor{rowgray}
        Resource
            & Updates non-code elements (e.g., configurations, licenses, documentation) \\

        Feature
            & Introduces new functionality or enhances existing features \\

        \rowcolor{rowgray}
        Test
            & Adds or modifies test cases, often involving test-specific files \\

        Refactor
            & Restructures code to improve readability or design without altering behavior \\

        \rowcolor{rowgray}
        Merge
            & Combines code from different branches (e.g., merging features) \\

        Deprecate
            & Removes obsolete or redundant code (e.g., ``deprecate" or ``clean up") \\

        \bottomrule
    \end{tabular}
\end{adjustbox}
\end{table}

We adopt the taxonomy of Wang et al.~\cite{wang2021large} because it was designed for code review, it was defined on the code changes of the same three Gerrit projects to identify changes that need a large review effort. Other taxonomies, such as the ten Conventional Commits types studied by Zeng et al.~\cite{zeng2025first}, are finer-grained but were designed to label commit messages rather than code review changes.

\subsection{Data Collection}
\label{sec:dataset_preparation}
This section describes the data collection process used to construct the datasets employed in our empirical evaluation.

\subsubsection{Sampling}
\label{sec:method-sampling}

We collected changes submitted between January 2025 and July 2026 from the Gerrit instances of Android\footnote{\url{https://android-review.googlesource.com}}, OpenStack\footnote{\url{https://review.opendev.org}}\, and Qt\footnote{\url{https://codereview.qt-project.org/}}. For each project, we randomly sampled code changes so that the sample is representative at a 95\% confidence level with a 5\% margin of error~\cite{chouchen2024so,alomar2022code}. This gives 1,134 changes: 380 from Android, 376 from OpenStack, and 378 from Qt. For each sampled change, we used the Gerrit REST API\footnote{\url{https://gerrit-review.googlesource.com/Documentation/rest-api.html}} to collect its title, description, list of modified files, and diff as they were at the first submission (first patch set), i.e., what a reviewer sees when the review starts~\cite{wang2021large,oukhay2025performance}. We sampled recent changes to limit data leakage, i.e., the risk that an LLM saw a change during training. Table~\ref{tab:change-dates} shows the period covered by the sampled changes, based on the author date of each change's first patch set.

\begin{table}[ht]
    \centering
    \fontsize{8.5}{10}\selectfont
    \setlength{\tabcolsep}{8pt}
    \renewcommand{\arraystretch}{0.5}

    \caption{Period covered by the sampled code changes.}
    \label{tab:change-dates}

    \begin{adjustbox}{max width=\linewidth,max totalheight=0.88\textheight}
\begin{tabular}{
        >{\raggedright\arraybackslash}p{3.0cm}
        >{\centering\arraybackslash}p{2.0cm}
        >{\centering\arraybackslash}p{2.0cm}
        >{\centering\arraybackslash}p{2.0cm}
    }
        \toprule

        \rowcolor{headerblack}
        \color{white}\textbf{Project} &
        \color{white}\textbf{\#Changes} &
        \color{white}\textbf{Oldest} &
        \color{white}\textbf{Newest} \\[-0.3pt]

        \midrule

        Android
            & \textbf{380}
            & Jul 2025
            & Jun 2026 \\

        \rowcolor{rowgray}
        OpenStack
            & \textbf{376}
            & Feb 2025
            & Jul 2026 \\

        Qt
            & \textbf{378}
            & Sep 2025
            & Jun 2026 \\

        \midrule

        \rowcolor{summarygray}
        \textbf{Total}
            & \textbf{1,134}
            & \textbf{Feb 2025}
            & \textbf{Jul 2026} \\

        \bottomrule
    \end{tabular}
\end{adjustbox}
\end{table}

\subsubsection{Ground-Truth labeling}
\label{sec:method-labeling}

Two annotators labeled each change independently, following the intent definitions of Table~\ref{table:commit-intent}. Each annotator could assign one or more intents per change. We measured inter-rater agreement before any discussion. The two annotators gave the exact same label set for 54.6\% of the changes, with a mean Jaccard overlap of 0.68. Kappa per intent ranged from 0.42 (deprecate, moderate) to 0.82 (merge, almost perfect), with a macro average of 0.54 (moderate) as shown in Table~\ref{tab:kappa-agreement}. When the two label sets were identical, they became the final labels (610 changes). A third experienced annotator adjudicated the remaining 524 changes.

\begin{table}[ht]
    \centering
    \fontsize{8.5}{10}\selectfont
    \setlength{\tabcolsep}{8pt}
    \renewcommand{\arraystretch}{0.5}

    \caption{Cohen's Kappa agreement per intent before discussion.}
    \label{tab:kappa-agreement}

    \begin{adjustbox}{max width=\linewidth,max totalheight=0.88\textheight}
\begin{tabular}{
        >{\raggedright\arraybackslash}p{3.0cm}
        >{\centering\arraybackslash}p{2.0cm}
        >{\centering\arraybackslash}p{3.0cm}
    }
        \toprule

        \rowcolor{headerblack}
        \color{white}\textbf{Label} &
        \color{white}\textbf{Kappa} &
        \color{white}\textbf{Agreement} \\[-0.3pt]

        \midrule

        Bug & \textbf{0.62} & Substantial \\

        \rowcolor{rowgray}
        Deprecate & \textbf{0.42} & Moderate \\

        Test & \textbf{0.66} & Substantial \\

        \rowcolor{rowgray}
        Feature & \textbf{0.59} & Moderate \\

        Resource & \textbf{0.66} & Substantial \\

        \rowcolor{rowgray}
        Merge & \textbf{0.82} & \textbf{Almost perfect} \\

        Refactor & \textbf{0.58} & Moderate \\

        \midrule

        \rowcolor{summarygray}
        \textbf{Macro average} & \textbf{0.54} & \textbf{Moderate} \\

        \bottomrule
    \end{tabular}
\end{adjustbox}
\end{table}

\subsubsection{Final Dataset}
\label{sec:method-composition}

Table~\ref{tab:patch-distribution} shows the final distribution of intents per project. 370 of the 1,134 changes (32.6\%) carry more than one intent, of which 344 carry two and 26 carry three. This share is 27.4\% on Android, 27.5\% on Qt, and 43.1\% on OpenStack. The most frequent combinations are bug and test (103 changes), bug and resource (58), and test and feature (56). Test is the intent that most often co-occurs with another one (86\% of the changes labeled test), whereas merge almost always occurs alone (8\%). Three automated accounts submitted 276 of the changes (24\%).

\begin{table}[ht]
    \centering
    \fontsize{8.5}{10}\selectfont
    \setlength{\tabcolsep}{8pt}
    \renewcommand{\arraystretch}{0.5}

    \caption{Intent label distribution for the studied projects.}
    \label{tab:patch-distribution}

    \begin{adjustbox}{max width=\linewidth,max totalheight=0.88\textheight}
\begin{tabular}{
        >{\raggedright\arraybackslash}p{3.0cm}
        >{\centering\arraybackslash}p{2.0cm}
        >{\centering\arraybackslash}p{2.0cm}
        >{\centering\arraybackslash}p{2.0cm}
    }
        \toprule

        \rowcolor{headerblack}
        \color{white}\textbf{Label} &
        \color{white}\textbf{OpenStack} &
        \color{white}\textbf{Android} &
        \color{white}\textbf{Qt} \\[-0.3pt]

        \midrule

        Bug
            & \textbf{131} (35\%)
            & \textbf{127} (33\%)
            & \textbf{158} (42\%) \\

        \rowcolor{rowgray}
        Refactor
            & \textbf{41} (11\%)
            & \textbf{43} (11\%)
            & \textbf{80} (21\%) \\

        Deprecate
            & \textbf{22} (6\%)
            & \textbf{10} (3\%)
            & \textbf{13} (3\%) \\

        \rowcolor{rowgray}
        Feature
            & \textbf{66} (18\%)
            & \textbf{67} (18\%)
            & \textbf{58} (15\%) \\

        Merge
            & \textbf{7} (2\%)
            & \textbf{95} (25\%)
            & \textbf{1} (0.3\%) \\

        \rowcolor{rowgray}
        Resource
            & \textbf{187} (50\%)
            & \textbf{78} (21\%)
            & \textbf{108} (29\%) \\

        Test
            & \textbf{99} (26\%)
            & \textbf{68} (18\%)
            & \textbf{71} (19\%) \\

        \midrule

        \rowcolor{summarygray}
        \textbf{Total}
            & \textbf{376}
            & \textbf{380}
            & \textbf{378} \\

        \bottomrule
    \end{tabular}
\end{adjustbox}
\end{table}

\subsection{Experimental Setup}
\label{sec:method-setup}

\begin{figure}[t]
    \centering
    \includegraphics[width=0.9\textwidth]{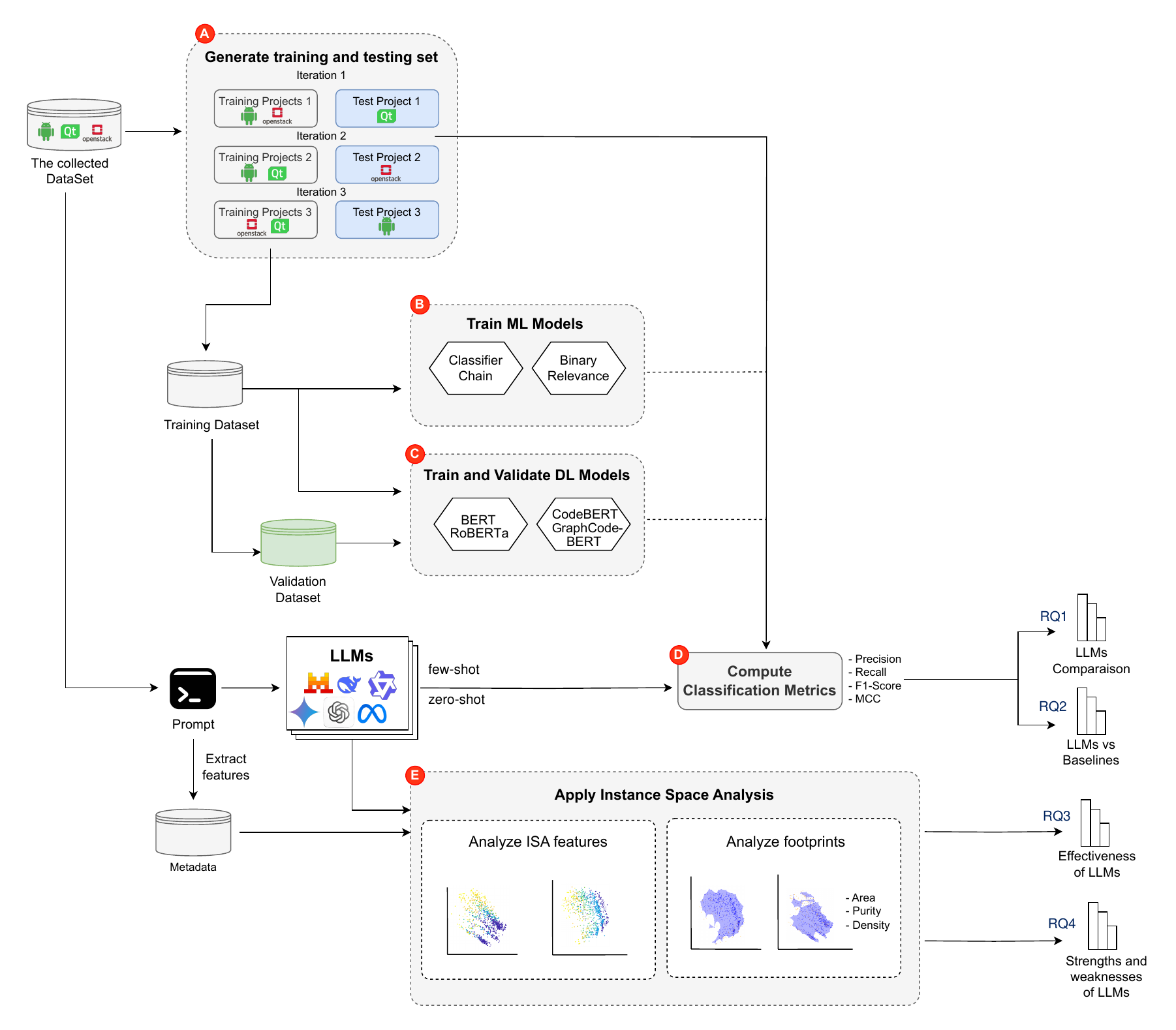}
    \caption{Experimental setup of our study.}
    \label{fig:setup}
\end{figure}

Figure~\ref{fig:setup} summarizes the study. We evaluate every approach with a leave-one-project-out design, step \blackcircled{A} keep each project held out in turn as the test set, and the changes of the other two projects are the labeled data, either as training and validating data for the baselines (step \blackcircled{B} and \blackcircled{C}), or as candidate demonstrations for few-shot prompting. The LLMs classify each change through prompting, then in step \blackcircled{D}, we compute the classification metrics for each approach. Finally we perform ISA in step \blackcircled{E}, where we analyze the footprints of each model and identify the characteristics of code changes linked to the performance of LLMs

\subsubsection{Input Representation and Change features}
\label{sec:method-input}

We describe each change in two ways. The \textit{input representation} is what a classifier receives to predict the intents. The \textit{change features} are numerical features that we use to analyses performance in RQ3 and RQ4, no classifier receives them.

\textit{Input representation.} Each change is represented by four fields: (1) the code change title, (2) description, (3) the list of modified files, and (4) the source code diff. The title summaries the developer's stated intent, the description explains its rationale, the file list shows the affected components (e.g., test, documentation, or configuration files), and the diff contains the line-level modifications. Together, these fields form the \textit{full context} of a change, the information available to a reviewer when the change is first submitted. We use them because they are the main sources that reviewers use to understand a change~\cite{bacchelli2013expectations,paixao2020behind}, and because LLMs can process natural language and code together~\cite{alsakran2024exploring}. The LLMs and the learned baselines receive all four fields; the keyword heuristic uses only the title and description, as in its original design~\cite{wang2021large}.

\textit{Change features.} We characterize each change with the 43 features of Table~\ref{tab:all_features}, organized in six groups: structural, file-type, historical, complexity, textual, and field-size features. We compute the structural, file-type, and historical features from the Gerrit REST API of each project~\cite{wang2021large}. The historical features cover earlier activity on the same project and branch, and the change owner's history. We compute the complexity features on each modified source file, before and after the change. They comprise cyclomatic complexity, the change entropy~\cite{kamei2012large}, and the three Delta Maintainability Model (DMM) metrics of unit size, unit complexity, and unit interfacing~\cite{di2019delta}. We compute the textual features on the developer's title and description. Equations~\ref{eq:flesch}--\ref{eq:token} define the Flesch-Kincaid readability (FK), the Gunning Fog index (GF), the lexical diversity (LD), the ambiguity score (AS), and the token density (TD)

\begin{small}
\begin{equation}
\text{FK} = 0.39 \left(\frac{\text{total words}}{\text{total sentences}}\right) + 11.8 \left(\frac{\text{total syllables}}{\text{total words}}\right) - 15.59
\label{eq:flesch}
\end{equation}
\begin{equation}
\text{GF} = 0.4 \left( \frac{\text{N. words}}{\text{N. sentences}} + 100 \cdot \frac{\text{N. complex words}}{\text{N. words}} \right)
\label{eq:gf}
\end{equation}
\begin{equation}
\text{LD} = \frac{\text{Number of unique words}}{\text{Total number of words}}
\label{eq:lexical}
\end{equation}
\begin{equation}
\text{AS} = \frac{1}{N} \sum_{i=1}^{N} \text{senses}(w_i)
\label{eq:ambiguity}
\end{equation}
\begin{equation}
\text{TD} = \frac{\text{Total number of tokens}}{\text{Number of sentences}}
\label{eq:token}
\end{equation}
\end{small}

\noindent where complex words have three or more syllables, $N$ is the number of words, and $\text{senses}(w_i)$ is the number of WordNet senses of the $i$-th word. The field-size features count the tokens in each of the four input fields.

\begin{table}[ht]
    \centering
    \fontsize{8.5}{5}\selectfont
    \setlength{\tabcolsep}{8pt}
    \renewcommand{\arraystretch}{0.5}

    \caption{Feature set used for instance space analysis (ISA).}
    \label{tab:all_features}

    \begin{adjustbox}{max width=\linewidth,max totalheight=0.88\textheight}
\begin{tabular}{
        >{\raggedright\arraybackslash}p{3.0cm}
        >{\raggedright\arraybackslash}p{7cm}
    }

        \toprule

        \rowcolor{headerblack}
        \color{white}\textbf{Feature} &
        \color{white}\textbf{Description} \\[-0.3pt]

        \midrule

        \rowcolor{summarygray}
        \multicolumn{2}{l}{\textbf{Structural Features}} \\[-1pt]

        \texttt{deletion}
            & Number of deleted lines \\

        \rowcolor{rowgray}
        \texttt{total\_added\_line}
            & Number of added lines \\

        \texttt{total}
            & Total number of files changed \\

        \rowcolor{rowgray}
        \texttt{add}
            & Number of added files \\

        \texttt{delete}
            & Number of deleted files \\

        \rowcolor{rowgray}
        \texttt{modify}
            & Number of modified files \\

        \texttt{rename}
            & Number of renamed files \\

        \rowcolor{rowgray}
        \texttt{total\_methods}
            & Total number of methods \\

       \texttt{total\_loc}
            & Number of lines of code \\

        \rowcolor{rowgray}
        \texttt{avg\_method}
            & Share of the methods touched by the change \\

        \texttt{avg\_line}
            & Modified lines per modified method \\

        \midrule

        \rowcolor{summarygray}
        \multicolumn{2}{l}{\textbf{File-Type Features}} \\[-1pt]

        \texttt{source}
            & Changes made to source code files \\

        \rowcolor{rowgray}
        \texttt{test}
            & Changes made to test files \\

        \texttt{resource}
            & Changes to docs or config files \\

        \rowcolor{rowgray}
        \texttt{config}
            & Configuration file modifications \\

        \texttt{makefile}
            & Makefile changes \\

        \rowcolor{rowgray}
        \texttt{script}
            & Script file modifications \\

        \texttt{other}
            & Changes to unspecified file types \\

        \rowcolor{rowgray}
        \texttt{binary}
            & Binary file modifications \\

        \midrule

        \rowcolor{summarygray}
        \multicolumn{2}{l}{\textbf{Historical Features}} \\[-1pt]

        \texttt{changed\_file\_30}
            & Files of the change modified in the same project and branch in the last 30 days \\

        \rowcolor{rowgray}
        \texttt{changed\_file\_90}
            & Files of the change modified in the same project and branch in the last 90 days \\

        \texttt{total\_changed\_30}
            & Modifications of those files in the last 30 days \\

        \rowcolor{rowgray}
        \texttt{total\_changed\_90}
            & Modifications of those files in the last 90 days \\

        \texttt{redo}
            & Owner's changes closed before the change \\

        \rowcolor{rowgray}
        \texttt{undorate}
            & Share of the owner's 100 last closed changes with more than two patch sets \\

        \midrule

        \rowcolor{summarygray}
        \multicolumn{2}{l}{\textbf{Complexity Features}} \\[-1pt]

        \texttt{total\_complexity}
            & Cyclomatic complexity of the modified source files \\

        \rowcolor{rowgray}
        \texttt{entropy}
            & Entropy of code changes \cite{kamei2012large} \\

        \texttt{dmm\_unit\_size}
            & DMM size metric \\

        \rowcolor{rowgray}
        \texttt{dmm\_unit\_complexity}
            & DMM complexity metric \cite{di2019delta} \\

        \texttt{dmm\_unit\_\allowbreak interfacing}
            & DMM interfacing metric \\

        \midrule

        \rowcolor{summarygray}
        \multicolumn{2}{l}{\textbf{Textual Features}} \\[-1pt]

        \texttt{title\_length}
            & Title length \\

        \rowcolor{rowgray}
        \texttt{description\_length}
            & Description length \\

        \texttt{TokenDensity}
            & Avg. number of tokens per sentence \\

        \rowcolor{rowgray}
        \texttt{FleschKincaid}
            & Flesch-Kincaid readability score \cite{rodriguez2019software} \\

        \texttt{GunningFog}
            & Gunning Fog index \cite{rodriguez2019software} \\

        \rowcolor{rowgray}
        \texttt{AvgSentenceLength}
            & Avg. number of words per sentence \\

        \texttt{NumClauses}
            & Number of clauses \\

        \rowcolor{rowgray}
        \texttt{LexicalDiversity}
            & Vocabulary richness \cite{jarvis2013capturing} \\

        \texttt{AmbiguityScore}
            & Avg. number of word senses \cite{navigli2009word} \\

        \midrule

        \rowcolor{summarygray}
        \multicolumn{2}{l}{\textbf{Size of Each Field (Tokens)}} \\[-1pt]

        \texttt{title\_tokens}
            & Tokens in the title \\

        \rowcolor{rowgray}
        \texttt{description\_tokens}
            & Tokens in the description \\

        \texttt{files\_tokens}
            & Tokens in the list of changed files \\

        \rowcolor{rowgray}
        \texttt{diff\_tokens}
            & Tokens in the diff \\

        \bottomrule

    \end{tabular}
\end{adjustbox}
\end{table}

\subsubsection{Prompt Design}
\label{sec:method-prompts}

All LLMs receive the same prompt (Figure~\ref{fig:prompt}). The prompt asks the model to act as an expert developer of the project under study and to categories a code change submitted to Gerrit. It then describes the four fields of a change, defines the seven intents, and states that one or more intents can be assigned, which poses the task as multi-label classification, then the fields of the change to classify follow. We query every model with two prompting strategies. When a prompt exceeds the context window of an LLM, we shorten the diff first, then the list of changed files, then the description, and always keep the instructions. This affects 0.6\% of the changes for DeepSeek and Gemini, 2.2\% for GPT-4o and Llama, 5\%--7\% for Qwen and Mixtral, 10\%--11\% for CodeLlama, and 14\%--18\% for Gemma, whose context window is the smallest (8,192 tokens). The description is shortened for at most four changes.

\textit{Zero-shot prompting.} The zero-shot prompt is the template of Figure~\ref{fig:prompt} without demonstrations.

\textit{Few-shot prompting.} The few-shot prompt inserts seven labeled demonstrations before the change to classify. Each demonstration shows the four fields of a change followed by its true intents. The block introduces them as labeled examples from other projects that illustrate the labeling convention, including that a change may carry several intents. Examples are drawn only from the training changes of the current fold, i.e., from the two projects that are not held out, so no change of the evaluated project is ever shown to a model. The selection guarantees that each intent is demonstrated at least once.

\begin{figure}[t]
\begin{tcolorbox}[colback=gray!5, colframe=gray!60, boxrule=0.4pt, left=2pt, right=2pt]
\scriptsize
\begin{Verbatim}[breaklines,breakanywhere]
SYSTEM: You are an expert developer.
USER:   You are an expert developer specializing in {project}. Your task is to
        categorize {project} code changes hosted in Gerrit. Analyze the following
        information for each change: Project, Title, Description, Files (the list
        of modified files), Changed_Files (the diff).
        Assign one or more of the following categories to each change:
          bug: ...   deprecate: ...   feature: ...   merge: ...
          refactor: ...   resource: ...   test: ...
        [Few-shot only: seven labeled examples, each with Project, Title, Files,
         Changed_Files, Description, Category(ies)]
        Input:  Project: {project}  Title: {title}  Files: {files}
                Changed_Files: {diff}  Description: {description}
        Output: Just answer with the category without any explanation:
                Category(ies): CAT1, CAT2, ... (comma-separated if multiple)
        Important considerations: be precise; if the purpose is unclear,
        prioritize the most likely category; use your expertise in {project}.
\end{Verbatim}
\end{tcolorbox}
\caption{Prompt used to classify a code change.}
\label{fig:prompt}
\end{figure}

\subsubsection{Models, Baselines, and Experimental Configuration}
\label{sec:method-configuration}

\textit{Evaluated LLMs.} We evaluate eight LLMs that are widely used in software engineering research (Table~\ref{tab:study_subjects}): GPT-4o, Gemini 2.5 Pro, DeepSeek-V4.1-Flash, Llama-3.1-8B, CodeLlama-7B, Qwen2.5-7B, Gemma-2-9B, and Mixtral-8x7B. GPT-4o, Gemini 2.5 Pro, and DeepSeek-V4.1-Flash are queried through their providers' APIs. We run the instruction-tuned checkpoints of the five open-weight models (Llama 3.1 8B, CodeLlama 7B, Qwen 2.5 7B, Gemma 2 9B, and Mixtral 8x7B) on our own servers with Hugging Face Transformers\footnote{\url{https://huggingface.co/docs/transformers/en/index}}. Mixtral is loaded with 4-bit quantization; Llama, CodeLlama, and Qwen are loaded in float16, and Gemma in the default precision of its checkpoint. To make the predictions reproducible, all models are decoded deterministically, the open-weight models use greedy decoding (sampling disabled), and the API models are queried with a temperature of 0.

\begin{table}[t]
    \centering
    \fontsize{8.5}{10}\selectfont
    \setlength{\tabcolsep}{5pt}
    \renewcommand{\arraystretch}{0.5}

    \caption{LLMs evaluated in our empirical study.}
    \label{tab:study_subjects}

    \resizebox{\textwidth}{!}{\begin{tabular}{
        >{\raggedright\arraybackslash}p{2.7cm}
        >{\raggedright\arraybackslash}p{3.9cm}
        >{\centering\arraybackslash}p{1.7cm}
        >{\centering\arraybackslash}p{1.5cm}
        >{\centering\arraybackslash}p{1.4cm}
        >{\centering\arraybackslash}p{2.8cm}
    }

        \toprule

        \rowcolor{headerblack}
        \color{white}\textbf{Model} &
        \color{white}\textbf{Description} &
        \color{white}\textbf{Access} &
        \color{white}\textbf{\#Params} &
        \color{white}\textbf{Release} &
        \color{white}\textbf{Knowledge cutoff} \\[-0.3pt]

        \midrule

        GPT-4o~\cite{achiam2023gpt}
            & OpenAI; multimodal flagship model (\texttt{gpt-4o-2024-08-06})
            & API
            & --
            & Aug 2024
            & Oct 2023 \\

        \rowcolor{rowgray}
        Gemini 2.5 Pro~\cite{team2023gemini}
            & Google; multimodal model with built-in reasoning
            & API
            & --
            & Jun 2025
            & Jan 2025 \\

        DeepSeek-V4.1-Flash
            & DeepSeek; general-purpose model
            & API
            & 763B (MoE)
            & Sep 2026
            & n/r \\

        \rowcolor{rowgray}
        Llama-3.1-8B~\cite{grattafiori2024llama}
            & Meta; instruction-tuned general-purpose model
            & Open weights
            & 8B
            & Jul 2024
            & Dec 2023 \\

        CodeLlama-7B~\cite{roziere2023code}
            & Meta; Llama~2 further trained on source code
            & Open weights
            & 7B
            & Aug 2023
            & n/r \\

        \rowcolor{rowgray}
        Qwen2.5-7B~\cite{qwen2.5}
            & Alibaba Cloud; instruction-tuned general-purpose model
            & Open weights
            & 7.6B
            & Sep 2024
            & n/r \\

        Gemma-2-9B~\cite{team2024gemma}
            & Google; lightweight model built from Gemini research
            & Open weights
            & 9B
            & Jun 2024
            & n/r \\

        \rowcolor{rowgray}
        Mixtral-8x7B~\cite{jiang2024mixtral}
            & Mistral AI; sparse MoE, run with 4-bit quantization
            & Open weights
            & 47B (13B active)
            & Dec 2023
            & n/r \\

        \bottomrule
    \end{tabular}}

    \vspace{2pt}
    \par\noindent
    {\scriptsize
    \textit{n/r = not reported by the provider. Open-weight models use their instruction-tuned versions.}}

\end{table}

\textit{Heuristic baseline.} We re-implement the keyword rules of Wang et al.~\cite{wang2021large}, which assign intents from the title and description and require no training.

\textit{Traditional ML baselines.} We formulate the multi-label task in two standard ways. Binary Relevance (BR)~\cite{zhang2018binary} trains seven independent binary classifiers, one per intent, and combines their outputs. Classifier Chains (CC)~\cite{guo2014improved} link the seven classifiers, so that each classifier also receives the predictions for the previous intents and can exploit dependencies between intents. In both settings, we use three widely used tree-based classifiers~\cite{wang2021large,huang2022reviewing}: Decision Tree (DT), Random Forest (RF), and LightGBM (LGBM). To convert a change into a fixed-size vector, we embed each of its four fields separately and concatenate the four vectors, the title and the description are encoded with a pre-trained BERT model~\cite{devlin2019bert}, and the file list and the diff with a pre-trained CodeBERT model~\cite{feng2020codebert}. For each intent, we tune the hyperparameters with a grid search (Table~\ref{tab:param_grid}), using a 3-fold stratified cross-validation on the training changes and the F1-score as the selection criterion.

\textit{Splitting data.} Within each fold, we hold out 20\% of the training changes as a validation set using iterative stratification~\cite{haryono2022automated}, which distributes multi-label instances so that each intent keeps approximately the same proportion in both parts and favors rare intents during assignment~\cite{begoug2026characterizing}. Each fold therefore contains 604--610 training, 148--151 validation, and 376--380 test changes.

\textit{DL baselines.} We fine-tune two general-purpose encoders, BERT~\cite{devlin2019bert} and RoBERTa~\cite{liu2019roberta}, and two code-domain encoders, CodeBERT~\cite{feng2020codebert} and GraphCodeBERT~\cite{guo2020graphcodebert}. The four fields of a change are concatenated into one input, and the whole network is fine-tuned with one sigmoid output per intent. The encoders accept at most 512 tokens, so we truncate the concatenated input at this length and drop the text beyond it. Since the fields appear in a fixed order (title, description, changed files, diff), truncation cuts the end of the input first. It affects 74\% (BERT) to 77\% (RoBERTa, CodeBERT, and GraphCodeBERT) of the changes. The title and the description are kept in full for at least 97\% of them, whereas the diff is dropped entirely for about 12\%, and a truncated change keeps a median of 13\%--16\% of its diff. Early stopping uses the macro-F1 on the validation set. Table~\ref{tab:param_grid} lists all settings. The ML and DL baselines output a score per intent. For each intent, we choose the decision threshold that maximizes the F1-score on the validation set and apply it to the test changes.

\begin{table}[t]
    \centering
    \fontsize{8.5}{10}\selectfont
    \setlength{\tabcolsep}{5pt}
    \renewcommand{\arraystretch}{1.1}

    \caption{Hyperparameters of the ML and DL baselines.}
    \label{tab:param_grid}

    \begin{adjustbox}{max width=\linewidth,max totalheight=0.88\textheight}
\begin{tabular}{
        >{\raggedright\arraybackslash}p{2.4cm}
        >{\raggedright\arraybackslash}p{8.7cm}
    }

        \toprule

        \rowcolor{headerblack}
        \color{white}\textbf{Model} &
        \color{white}\textbf{Hyperparameters} \\[-0.3pt]

        \midrule

        \multicolumn{2}{l}{\textit{Traditional ML}} \\

        \rowcolor{rowgray}

        Decision Tree
            & \texttt{max\_depth}: \{2, 3, 5, 10, 20\}; \texttt{min\_samples\_leaf}: \{5, 10, 20, 50, 100\}; \texttt{criterion}: \{gini, entropy\} \\

        \rowcolor{rowgray}
        Random Forest
            & \texttt{n\_estimators}: \{100, 200, 300\}; \texttt{criterion}: \{gini, entropy\}; \texttt{max\_depth}: \{None, 10, 20, 30\}; \texttt{min\_samples\_split}: \{2, 5, 10\}; \texttt{min\_samples\_leaf}: \{1, 2, 4\}; \texttt{max\_features}: \{sqrt, log2\} \\

        LightGBM
            & \texttt{num\_leaves}: \{31, 63, 127\}; \texttt{max\_depth}: \{$-1$, 3, 5\}; \texttt{subsample}: \{0.8, 1.0\}; \texttt{colsample\_bytree}: \{0.8, 1.0\}; fixed: \texttt{subsample\_freq} = 1 \\

        \midrule

        \multicolumn{2}{l}{\textit{Deep learning}} \\

        \rowcolor{rowgray}
        Output and loss
            & One sigmoid output per intent (7); binary cross-entropy, unweighted \\

        Optimization
            & AdamW; learning rate $2\times10^{-5}$; training batch size 16; evaluation batch size 64; seed 1 \\

        \rowcolor{rowgray}
        Epochs
            & At most 10; early stopping after 3 epochs without improvement of the validation macro-F1; the best epoch is kept \\

        \bottomrule
    \end{tabular}
\end{adjustbox}
\end{table}

\subsection{Data Analysis}
\label{sec:method-analysis}

We first define the performance measures and statistical conventions shared by RQ1 and RQ2. We then describe the analysis of each research question.

\paragraph{\textbf{Performance measures.}}
For each intent $l$, we compare the predictions with the final labels and count the true positives $TP_l$, false positives $FP_l$, false negatives $FN_l$, and true negatives $TN_l$. From these counts we compute the standard multi-label metrics~\cite{pereira2018correlation}: precision $P_l = TP_l/(TP_l+FP_l)$, recall $R_l = TP_l/(TP_l+FN_l)$, F1-score $F1_l = 2 P_l R_l/(P_l+R_l)$, and the Matthews correlation coefficient 
\[
MCC_l = \frac{TP_l TN_l - FP_l FN_l}
{\sqrt{(TP_l+FP_l)(TP_l+FN_l)(TN_l+FP_l)(TN_l+FN_l)}}.
\]
We include MCC because, unlike F1, it also accounts for true negatives and remains informative when an intent is rare~\cite{herbold2017comparative}.

The \textit{macro-average} $M^{(macro)} = \frac{1}{L}\sum_{l=1}^{L} M_l$ is taken over the intents with at least one positive change in the evaluated set. It gives each intent the same weight, so rare intents are not hidden by frequent ones. The \textit{micro-average} computes the metric from the confusion counts summed over all intents, so each predicted label counts equally. Macro-F1 is our primary metric. Weighted averages are dominated by the bug intent; we report the weighted F1 of every approach in our replication package. We measure how well each change is classified with the Jaccard index~\cite{pereira2018correlation} between its true label set $Y$ and its predicted label set $\hat{Y}$, $J = |Y \cap \hat{Y}|/|Y \cup \hat{Y}|$. This gives one score per change; it is the unit of our statistical tests (RQ1, RQ2) and the performance measure of our instance spaces (RQ3, RQ4).

\paragraph{\textbf{Statistical Analysis.}}
Our statistical analysis answers two kinds of questions. Jaccard scores are bounded and not normally distributed, the Shapiro-Wilk test rejects normality, so all our tests are non-parametric~\cite{arcuri2011practical,kitchenham2017robust,demvsar2006statistical}, with a significance level of 0.05.

The first question is how a set of approaches ranks. We answer it with the Scott-Knott Effect Size Difference (SK-ESD) test~\cite{tantithamthavorn2017empirical}. SK-ESD partitions the approaches into statistically distinct groups with the Scott-Knott test, and merges two groups when the difference between them is negligible (Cohen's $d < 0.2$). Approaches in the same group are therefore not meaningfully different, and groups are ordered from best (rank 1) to worst. We apply SK-ESD at two levels. To rank the approaches overall, we apply it to the per-change Jaccard scores. To rank the approaches per intent in the per-project result tables, we apply it to the bootstrap distribution of each metric for each intent. The ``Median Rank'' column of these tables is the median of an approach's per-intent ranks.

The second question is whether one approach differs from another, for example an LLM and a baseline, or the same LLM with and without few-shot examples. SK-ESD does not answer it, because it ranks a whole set of approaches at once and does not use the fact that both approaches classify the same changes~\cite{tantithamthavorn2017empirical}. When the two samples are paired, we use the two-sided Wilcoxon signed-rank test~\cite{demvsar2006statistical}. When they are not (single-label versus multi-label changes in RQ1), we use the two-sided Mann-Whitney U test~\cite{arcuri2011practical}. The null hypothesis $H_0$ of both tests is that the two samples have the same distribution of Jaccard scores. We correct the p-values of each family of comparisons with Holm's method~\cite{arcuri2011practical,demvsar2006statistical}; each RQ defines its families. We report the size of each difference with Cliff's $\delta$~\cite{kitchenham2017robust,herbold2017comparative}, interpreted as negligible ($|\delta| < 0.147$), small ($< 0.33$), medium ($< 0.474$), or large ($\geq 0.474$).

Finally, macro-F1 is computed on a whole set of changes, so no per-change test applies to it. We report its uncertainty with 95\% confidence intervals from 1,000 bootstrap resamples of the changes~\cite{kitchenham2017robust}, drawn with replacement within each project. The same resamples are used for every approach, so the difference between two approaches is estimated on the same changes.

\subsubsection{RQ1: Performance of the LLMs}
\label{sec:method-rq1}
\hspace{5mm}\uline{Motivation.} Identifying the intent behind code changes such as bug fixes, refactoring, or feature additions is essential to optimize the review effort and improve software quality \cite{mauczka2012tracing,yang2025code,ma2020impact,trautsch2023really,jin2023inferfix}. However, this remains a challenge for practitioners due to vague or ambiguous commit messages, overlapping intents, and the high cognitive load of manual inspection \cite{fan2018early,turzo2022towards,fregnan2022evolution}. LLMs, with their ability to understand both natural language and source code, provide a promising solution for automating intent classification.

\uline{Analysis Method.}
RQ1 compares the eight LLMs under zero-shot and few-shot prompting. We report precision, recall, F1-score, and MCC per intent, their macro- and micro-averages, and bootstrap confidence intervals, pooled and per held-out project (Tables~\ref{tab:rq1-android}--\ref{tab:rq1-qt}). Within each prompting setting, we rank the LLMs with SK-ESD. To compare two LLMs, we use the two-sided Wilcoxon signed-rank test, Holm-corrected over all pairs, with Cliff's $\delta$. For each LLM, we compare its few-shot and zero-shot predictions on the same changes. We report the bootstrap confidence interval of the difference in macro-F1, and apply the Wilcoxon signed-rank test (Holm-corrected over the eight LLMs) with Cliff's $\delta$ to the per-change Jaccard scores. We also check whether the LLMs are ranked the same way by macro-F1 in the three held-out projects and under both prompting settings. To test whether the LLMs struggle more with changes that carry several intents, we compare, for each LLM and setting, the per-change Jaccard scores of single-label and multi-label changes with the two-sided Mann-Whitney U test, Holm-corrected over the 16 comparisons (eight LLMs, two settings), and Cliff's $\delta$.

\subsubsection{RQ2: Comparison with the Baselines}
\label{sec:method-rq2}

\hspace{5mm}\uline{Motivation.} Before the emergence of LLMs, intent classification in code review was commonly addressed using rule and keyword-based methods and traditional ML/DL models \cite{rosen2015commit,wang2021large,kamei2012large,yang2015deep}. While LLMs offer better flexibility and context-aware understanding, their adoption increases computational cost and complexity. It is therefore critical to assess whether these newer models truly outperform established methods or if traditional models remain competitive under certain conditions.

\uline{Analysis Method.}
RQ2 compares the LLMs of the top SK-ESD group of RQ1 under few-shot prompting with the eleven baselines of Section~\ref{sec:method-configuration}. We use few-shot prompting because, in this setting, the LLMs draw on labeled changes from the same training projects as the baselines. We report the same metrics, aggregation, and confidence intervals as in RQ1, pooled and per held-out project (Tables~\ref{tab:rq2-android}--\ref{tab:rq2-qt}). We apply SK-ESD to all compared approaches together. Our comparisons are each selected LLM against each of the eleven baselines, with the two-sided Wilcoxon signed-rank test, Holm-corrected over these comparisons, and Cliff's $\delta$, whose sign gives the direction of the difference.

\subsubsection{RQ3: Change Characteristics and LLM Performance}
\label{sec:method-rq3}

\hspace{5mm}\uline{Motivation.} While LLMs have demonstrated promising capabilities, they are often treated as black boxes, with little insight into how specific instance features affect their performance. We often don’t fully understand why they perform well or poorly in specific situations. This makes it hard to explain their classifications, improve their accuracy, or choose the right model for a given task. Understanding how certain features of a code change like the size of the code diff, how complex it is, or how clear the commit message is, affect the model’s behavior can help us make better decisions. For example, we might learn which kinds of changes are easier or harder for a model to handle. In addition, recent research has shown that the way we write the prompt (the input we give to the model) also plays a big role in performance. Even small changes in the prompt’s wording or format can lead to very different results \cite{zhu2023promptrobust,zhuo2024prosa}. This research question looks at what factors, both in the code change and in the prompt, affect how well LLMs perform.

\uline{Analysis Method.} To answer RQ3, we use Instance Space Analysis (ISA)~\cite{smith2023instance,munoz2018instance}, described in Section~\ref{sec:isa}. Local explanation techniques look at one prediction at a time. ISA instead looks at all changes at once, it places them on a 2D map, shows where each LLM succeeds or fails, and shows which characteristics of the changes go with success or failure.

\textbf{\blackcircled{1} Building the meta-data.} We build one data set per prompting setting, $\mathcal{M}_{zero}$ and $\mathcal{M}_{few}$, because RQ1 shows that few-shot prompting changes how well the open-weight LLMs perform. For each of the 1,134 changes, a dataset gives its features and the Jaccard score that each of the eight LLMs of RQ1 obtains on it. We call a change \textit{good} for an LLM when this score is at least 0.5, that is, when the predicted and true intents agree on at least half of all the intents involved.

\textbf{\blackcircled{2} Choosing the projection.} Every conclusion drawn from an instance space relies on its 2D map, so changes that are neighbors in the feature space should remain neighbors on the map~\cite{munoz2018instance,neelofar2022instance}. We use PILOT (Section~\ref{sec:isa}) rather than PCA or t-SNE, because these methods pursue other goals. PCA keeps the most variance and t-SNE keeps local neighborhoods, and neither uses the performance of the LLMs. PILOT instead places the changes so that the features and the scores of the LLMs vary linearly across the map, which is what ISA requires~\cite{smith2023instance}. Since PILOT is linear, each axis is a weighted sum of the selected features (Equations~\ref{eq:proj-zero} and~\ref{eq:proj-few}), so we can explain the map in terms of features and compare footprint areas. Among 30 candidate projections, PILOT keeps the one with the highest topological preservation (Equation~\ref{eq:topo}), which is 0.66 for the zero-shot space and 0.67 for the few-shot space. We therefore interpret the regions of the map, but not exact distances within a region.

\textbf{\blackcircled{3} Constructing the instance spaces.} We build one instance space per data set with the MATLAB implementation of ISA~\cite{smith2023instance}. We keep its default settings. ISA works in three steps. It first normalizes the features. It then selects the features that best explain how well the LLMs perform. Finally, PILOT places each change on a 2D map, so that the selected features and the scores of the LLMs vary as linearly as possible across the map.

\textbf{\blackcircled{4} Describing the instance spaces.} To describe each instance space, we split it into four quadrants at $z_1=0$ and $z_2=0$ (Q1 top-right, Q2 top-left, Q3 bottom-left, Q4 bottom-right), and we compare the changes and the scores of the LLMs in each quadrant.

\textbf{\blackcircled{5} Ablation of the prompt fields.} To measure what each of the four fields of a change contributes to the prompt, we run DeepSeek (top LLM of RQ1), four times with one field removed, once with only the title and description, and once with only the changed files and diff. We repeat the same six conditions with GraphCodeBERT, the strongest baseline of RQ2. We compare each condition with the full prompt on macro-F1.

\textbf{\blackcircled{6} Features across intents.} To find the features that matter for each intent, we build one more instance space per intent and prompting setting (14 in total), with the same 43 features and settings. Here, an LLM scores 1 on a change when it gets that intent right, i.e., when it predicts the intent for a change that has it, or does not predict it for a change that does not, and 0 otherwise. We then count, for each feature, how many intents select it.

\subsubsection{RQ4: Strengths and Weaknesses of the LLMs}
\label{sec:method-rq4}

\hspace{5mm}\uline{Motivation.} The common practice of reporting model performance using aggregate metrics such as accuracy, F1-score, or MCC provides only a partial view of a model’s effectiveness. While these metrics capture overall trends, they obscure the nuanced behavior of models across different types of instances. For example, a model with lower average performance might still excel at particularly challenging or rare instances where higher-ranked models consistently fail, making it a valuable candidate in specific contexts.

\uline{Analysis Method.} To answer RQ4, we use the two instance spaces built in RQ3 and follow two steps: \blackcircled{1} building the footprint of each LLM, and \blackcircled{2} analyzing the changes on which each LLM fails.

\textbf{\blackcircled{1} Building the footprints.} The footprint of an LLM is the part of the instance space where it performs well~\cite{smith2023instance}. ISA's TRACE module builds it from the changes marked as good for that LLM (Jaccard score of at least 0.5, as in RQ3). It groups nearby good changes into dense clusters, draws a region around each cluster, and removes the regions where good and bad changes are too mixed, i.e., where fewer than 55\% of the changes are good. It also builds a \textit{best} footprint, the regions where the LLM is the best of the eight. Each footprint is described by three measures~\cite{smith2023instance}. The \textit{area} ($\alpha$) is the share of the instance space it covers, relative to the area covered by all the changes; the \textit{density} ($d$) is the number of changes it contains relative to its area, normalized so that 1 is the average density of the space; and the \textit{purity} ($p$) is the share of good changes inside it. A large and pure footprint means that the LLM performs well on a wide variety of changes, and a best footprint shows where an LLM outperforms all the others.

\textbf{\blackcircled{2} Analyzing the failures.} For each LLM and setting, we take the changes on which it fails (Jaccard score below 0.5) and, on these changes only, compute two error rates for each intent~\cite{begoug2026characterizing}. The false-negative rate, $FN/(TP+FN)$, measures how often the LLM misses the intent when the change has it. The false-positive rate, $FP/(TN+FP)$, measures how often the LLM adds the intent when the change does not have it. Together, they show whether the failures of an LLM come from missing intents or from adding wrong ones.

\section{Empirical Study Results}
In this section, we present and discuss the results obtained to answer our research questions.

\label{results}
\subsection{RQ1 Results: Performance of the LLMs}
\label{sec:rq1-results}
Tables~\ref{tab:rq1-android}, \ref{tab:rq1-openstack} and~\ref{tab:rq1-qt} report the per-project and per-category results of all LLMs. We compare the LLMs within each prompting setting. We group the LLMs with the Scott-Knott ESD test, and compare pairs of LLMs with Holm-adjusted Wilcoxon signed-rank tests and Cliff's $\delta$. To assess the effect of few-shot prompting, we compare the two settings of each LLM on the same changes with the same tests.

\begin{table}[t]
\caption{LLMs under zero-shot and few-shot prompting for Android project.}
\label{tab:rq1-android}
\centering

\fontsize{8.5}{10}\selectfont
\setlength{\tabcolsep}{3pt}
\renewcommand{\arraystretch}{0.5}

\adjustbox{max width=\textwidth, max totalheight=0.9\textheight}{%
\begin{tabular}{@{}lll ccccccc ccc@{}}

\toprule

\rowcolor{headerblack}
\multirow{2}{*}{\color{white}\textbf{Metric}} &
\multirow{2}{*}{\color{white}\textbf{Setting}} &
\multirow{2}{*}{\color{white}\textbf{Model}} &
\multicolumn{7}{c}{\color{white}\textbf{Categories}} &
\multirow{2}{*}{\color{white}\textbf{Median Rank}} &
\multirow{2}{*}{\color{white}\textbf{Ma. Avg}} &
\multirow{2}{*}{\color{white}\textbf{Mi. Avg}}
\\[5pt]

\rowcolor{headerblack}
& & &
\color{white}\textbf{bug} &
\color{white}\textbf{resource} &
\color{white}\textbf{test} &
\color{white}\textbf{feature} &
\color{white}\textbf{refactor} &
\color{white}\textbf{merge} &
\color{white}\textbf{deprec.} &
& & \\

\midrule

 &
 &
GPT-4o
& .81 (4) & .65 (2) & .61 (3) & .58 (4) & .45 (2) & .85 (4) & .38 (3)
& 3.0 & .62 & .66 \\

\rowcolor{rowgray}
& & Gemini
& .64 (6) & .56 (3) & .67 (2) & .70 (2) & .37 (3) & .77 (5) & .57 (2)
& 3.0 & .61 & .61 \\

& & DeepSeek
& .89 (3) & \textbf{.69 (1)} & \textbf{.80 (1)} & \textbf{.73 (1)} & \textbf{.74 (1)} & .90 (2) & \textbf{1.0 (1)}
& \textbf{1.0} & \textbf{.82} & \textbf{.80} \\

\rowcolor{rowgray}
& & Gemma
& .55 (7) & .43 (5) & .53 (4) & .55 (5) & .24 (5) & \textbf{.95 (1)} & .60 (2)
& 5.0 & .55 & .46 \\

& \multirow{-2}{*}{\textbf{Zero-shot}} & Llama
& .71 (5) & .33 (6) & .51 (5) & .33 (7) & .23 (5) & .87 (3) & .24 (5)
& 5.0 & .46 & .41 \\

\rowcolor{rowgray}
& & CodeLlama
& .54 (7) & .29 (8) & .22 (7) & .25 (8) & .22 (6) & .67 (6) & .00 (6)
& 7.0 & .31 & .35 \\

& & Qwen
& .93 (2) & .51 (4) & .62 (3) & .43 (6) & .30 (4) & \textbf{.96 (1)} & .55 (2)
& 3.0 & .61 & .56 \\

\rowcolor{rowgray}
&  & Mixtral
& \textbf{.94 (1)} & .32 (7) & .36 (6) & .65 (3) & .20 (7) & .64 (7) & .29 (4)
& 6.0 & .49 & .40 \\

\cmidrule(l){2-13}

\multirow{-2}{*}{\textbf{Precision}} &
& GPT-4o
& .85 (3) & .69 (2) & .54 (4) & .56 (3) & .53 (2) & .92 (4) & .41 (5)
& 3.0 & .64 & .67 \\

\rowcolor{rowgray}
& & Gemini
& .62 (5) & .61 (5) & .65 (3) & .70 (2) & .43 (3) & .86 (6) & .38 (6)
& 5.0 & .61 & .63 \\

& & DeepSeek
& .87 (2) & \textbf{.75 (1)} & .77 (2) & \textbf{.75 (1)} & \textbf{.74 (1)} & .90 (5) & \textbf{.75 (1)}
& \textbf{1.0} & \textbf{.79} & \textbf{.81} \\

\rowcolor{rowgray}
& & Gemma
& .46 (6) & .64 (4) & .53 (5) & .56 (3) & .19 (6) & .96 (3) & .33 (6)
& 5.0 & .52 & .43 \\

& \multirow{-2}{*}{\textbf{Few-shot}} & Llama
& .82 (4) & .50 (6) & \textbf{.91 (1)} & .33 (6) & .29 (5) & \textbf{1.0 (1)} & .62 (2)
& 4.0 & .64 & .47 \\

\rowcolor{rowgray}
& & CodeLlama
& .37 (7) & .24 (8) & .18 (7) & .26 (7) & .14 (7) & .27 (7) & .07 (7)
& 7.0 & .22 & .25 \\

& & Qwen
& .86 (3) & .66 (3) & .65 (3) & .53 (4) & .43 (3) & .98 (2) & .50 (4)
& 3.0 & .66 & .66 \\

\rowcolor{rowgray}
 &  & Mixtral
& \textbf{.97 (1)} & .45 (7) & .30 (6) & .49 (5) & .39 (4) & .89 (5) & .56 (3)
& 5.0 & .58 & .51 \\

\midrule

 &
 &
GPT-4o
& .84 (3) & .65 (4) & \textbf{.96 (1)} & .94 (3) & .81 (4) & .78 (3) & .50 (2)
& 3.0 & .78 & .82 \\

\rowcolor{rowgray}
& & Gemini
& \textbf{.97 (1)} & .87 (2) & .85 (2) & .87 (4) & \textbf{.93 (1)} & .84 (2) & .40 (3)
& \textbf{2.0} & \textbf{.82} & \textbf{.88} \\

& & DeepSeek
& .80 (4) & .82 (3) & .76 (3) & .84 (5) & .74 (5) & \textbf{.91 (1)} & .30 (4)
& 4.0 & .74 & .81 \\

\rowcolor{rowgray}
& & Gemma
& .91 (2) & .55 (5) & .47 (6) & .87 (4) & .91 (2) & .22 (6) & .30 (4)
& 4.0 & .60 & .64 \\

& \multirow{-2}{*}{\textbf{Zero-shot}} & Llama
& .75 (5) & .33 (7) & .35 (7) & .96 (2) & .86 (3) & .21 (7) & \textbf{.60 (1)}
& 5.0 & .58 & .56 \\

\rowcolor{rowgray}
& & CodeLlama
& .64 (6) & .13 (8) & .03 (8) & .72 (6) & .30 (6) & .04 (8) & .00 (6)
& 6.0 & .27 & .32 \\

& & Qwen
& .63 (7) & .40 (6) & .54 (5) & \textbf{.97 (1)} & .91 (2) & .48 (4) & \textbf{.60 (1)}
& 4.0 & .65 & .62 \\

\rowcolor{rowgray}
&  & Mixtral
& .39 (8) & \textbf{.91 (1)} & .63 (4) & .70 (7) & .81 (4) & .36 (5) & .20 (5)
& 5.0 & .57 & .58 \\

\cmidrule(l){2-13}

\multirow{-2}{*}{\textbf{Recall}} &
& GPT-4o
& .83 (4) & .67 (4) & \textbf{.99 (1)} & \textbf{.97 (1)} & .67 (7) & .68 (3) & \textbf{.70 (1)}
& 3.0 & .79 & .80 \\

\rowcolor{rowgray}
& & Gemini
& \textbf{.99 (1)} & .87 (2) & \textbf{.99 (1)} & .87 (5) & \textbf{.93 (1)} & .77 (2) & .30 (3)
& \textbf{2.0} & \textbf{.82} & \textbf{.89} \\

& & DeepSeek
& .83 (4) & .77 (3) & .91 (2) & .88 (4) & .79 (4) & \textbf{.91 (1)} & .30 (3)
& 3.0 & .77 & .84 \\

\rowcolor{rowgray}
& & Gemma
& .94 (3) & .54 (6) & .43 (5) & .73 (7) & \textbf{.93 (1)} & .25 (7) & .10 (5)
& 5.0 & .56 & .62 \\

& \multirow{-2}{*}{\textbf{Few-shot}} & Llama
& .51 (7) & .08 (8) & .15 (7) & \textbf{.97 (1)} & .84 (3) & .27 (6) & .50 (2)
& 6.0 & .47 & .44 \\

\rowcolor{rowgray}
& & CodeLlama
& .98 (2) & .42 (7) & .41 (6) & .91 (2) & .77 (5) & .52 (4) & .20 (4)
& 4.0 & .60 & .68 \\

& & Qwen
& .70 (5) & .55 (5) & .57 (4) & .90 (3) & .86 (2) & .49 (5) & .50 (2)
& 4.0 & .65 & .66 \\

\rowcolor{rowgray}
 &  & Mixtral
& .54 (6) & \textbf{.88 (1)} & .72 (3) & .81 (6) & .70 (6) & .53 (4) & .50 (2)
& 4.0 & .67 & .67 \\

\midrule

 &
 &
GPT-4o
& .83 (2) & .65 (3) & .75 (2) & .72 (2) & .58 (2) & .81 (2) & .43 (2)
& 2.0 & .68 & .73 \\

\rowcolor{rowgray}
& & Gemini
& .77 (3) & .68 (2) & .75 (2) & \textbf{.77 (1)} & .53 (3) & .80 (3) & .47 (2)
& 2.0 & .68 & .72 \\

& & DeepSeek
& \textbf{.84 (1)} & \textbf{.75 (1)} & \textbf{.78 (1)} & \textbf{.78 (1)} & \textbf{.74 (1)} & \textbf{.90 (1)} & .46 (2)
& \textbf{1.0} & \textbf{.75} & \textbf{.80} \\

\rowcolor{rowgray}
& & Gemma
& .68 (6) & .48 (4) & .50 (4) & .67 (3) & .38 (5) & .36 (6) & .40 (3)
& 4.0 & .50 & .54 \\

& \multirow{-2}{*}{\textbf{Zero-shot}} & Llama
& .73 (5) & .33 (7) & .42 (6) & .49 (5) & .37 (5) & .34 (7) & .34 (4)
& 5.0 & .43 & .47 \\

\rowcolor{rowgray}
& & CodeLlama
& .58 (7) & .18 (8) & .05 (7) & .37 (6) & .25 (7) & .08 (8) & .00 (6)
& 7.0 & .22 & .34 \\

& & Qwen
& .75 (4) & .45 (6) & .58 (3) & .59 (4) & .45 (4) & .64 (4) & \textbf{.57 (1)}
& 4.0 & .58 & .59 \\

\rowcolor{rowgray}
&  & Mixtral
& .56 (8) & .47 (5) & .46 (5) & .68 (3) & .33 (6) & .46 (5) & .24 (5)
& 5.0 & .45 & .47 \\

\cmidrule(l){2-13}

\multirow{-2}{*}{\textbf{F1}} &
& GPT-4o
& .84 (2) & .68 (3) & .70 (3) & .71 (3) & .59 (2) & .78 (3) & \textbf{.52 (1)}
& 3.0 & .69 & .73 \\

\rowcolor{rowgray}
& & Gemini
& .76 (4) & .72 (2) & .78 (2) & .77 (2) & .59 (2) & .81 (2) & .33 (4)
& 2.0 & .68 & .74 \\

& & DeepSeek
& \textbf{.85 (1)} & \textbf{.76 (1)} & \textbf{.83 (1)} & \textbf{.81 (1)} & \textbf{.76 (1)} & \textbf{.90 (1)} & .43 (3)
& \textbf{1.0} & \textbf{.76} & \textbf{.82} \\

\rowcolor{rowgray}
& & Gemma
& .62 (7) & .58 (5) & .47 (5) & .64 (5) & .31 (6) & .40 (6) & .15 (5)
& 5.0 & .45 & .51 \\

& \multirow{-2}{*}{\textbf{Few-shot}} & Llama
& .63 (6) & .13 (7) & .25 (7) & .49 (7) & .43 (5) & .43 (5) & \textbf{.56 (1)}
& 6.0 & .42 & .45 \\

\rowcolor{rowgray}
& & CodeLlama
& .53 (8) & .30 (6) & .25 (7) & .41 (8) & .24 (7) & .35 (7) & .11 (6)
& 7.0 & .31 & .37 \\

& & Qwen
& .77 (3) & .60 (4) & .61 (4) & .66 (4) & .57 (3) & .66 (4) & .50 (2)
& 4.0 & .63 & .66 \\

\rowcolor{rowgray}
 &  & Mixtral
& .69 (5) & .59 (5) & .42 (6) & .61 (6) & .50 (4) & .66 (4) & \textbf{.53 (1)}
& 5.0 & .57 & .58 \\

\midrule

 &
 &
GPT-4o
& .74 (2) & .56 (3) & .70 (2) & .67 (2) & .54 (2) & .76 (2) & .42 (4)
& 2.0 & .63 & .67 \\

\rowcolor{rowgray}
& & Gemini
& .66 (4) & .60 (2) & .69 (3) & \textbf{.72 (1)} & .52 (3) & .74 (3) & .47 (3)
& 3.0 & .63 & .67 \\

& & DeepSeek
& \textbf{.77 (1)} & \textbf{.68 (1)} & \textbf{.74 (1)} & \textbf{.73 (1)} & \textbf{.71 (1)} & \textbf{.87 (1)} & .54 (2)
& \textbf{1.0} & \textbf{.72} & \textbf{.76} \\

\rowcolor{rowgray}
& & Gemma
& .50 (7) & .33 (4) & .40 (5) & .61 (3) & .34 (5) & .40 (5) & .41 (4)
& 5.0 & .43 & .42 \\

& \multirow{-2}{*}{\textbf{Zero-shot}} & Llama
& .59 (5) & .16 (5) & .33 (6) & .41 (5) & .32 (6) & .36 (6) & .35 (5)
& 5.0 & .36 & .34 \\

\rowcolor{rowgray}
& & CodeLlama
& .35 (8) & .06 (6) & .02 (7) & .20 (6) & .15 (8) & .12 (7) & .00 (7)
& 7.0 & .13 & .20 \\

& & Qwen
& .68 (3) & .33 (4) & .49 (4) & .54 (4) & .43 (4) & .62 (4) & \textbf{.56 (1)}
& 4.0 & .52 & .49 \\

\rowcolor{rowgray}
&  & Mixtral
& .52 (6) & .33 (4) & .32 (6) & .60 (3) & .26 (7) & .36 (6) & .22 (6)
& 6.0 & .37 & .34 \\

\cmidrule(l){2-13}

\multirow{-2}{*}{\textbf{MCC}} &
& GPT-4o
& .76 (2) & .60 (3) & .66 (3) & .66 (3) & .54 (3) & .74 (3) & \textbf{.52 (1)}
& 3.0 & .64 & .67 \\

\rowcolor{rowgray}
& & Gemini
& .65 (4) & .64 (2) & .75 (2) & .72 (2) & .57 (2) & .75 (2) & .32 (3)
& 2.0 & .63 & .69 \\

& & DeepSeek
& \textbf{.77 (1)} & \textbf{.70 (1)} & \textbf{.80 (1)} & \textbf{.77 (1)} & \textbf{.73 (1)} & \textbf{.87 (1)} & .47 (2)
& \textbf{1.0} & \textbf{.73} & \textbf{.78} \\

\rowcolor{rowgray}
& & Gemma
& .39 (7) & .49 (5) & .37 (5) & .55 (5) & .26 (6) & .44 (7) & .17 (4)
& 5.0 & .38 & .38 \\

& \multirow{-2}{*}{\textbf{Few-shot}} & Llama
& .53 (6) & .13 (6) & .33 (6) & .42 (7) & .39 (5) & .47 (6) & \textbf{.55 (1)}
& 6.0 & .40 & .33 \\

\rowcolor{rowgray}
& & CodeLlama
& .20 (8) & .06 (7) & .01 (8) & .28 (8) & .12 (7) & .04 (8) & .08 (5)
& 8.0 & .11 & .18 \\

& & Qwen
& .68 (3) & .51 (4) & .53 (4) & .60 (4) & .54 (3) & .64 (4) & .49 (2)
& 4.0 & .57 & .58 \\

\rowcolor{rowgray}
 &  & Mixtral
& .64 (5) & .49 (5) & .28 (7) & .53 (6) & .44 (4) & .62 (5) & \textbf{.51 (1)}
& 5.0 & .50 & .47 \\

\bottomrule

\end{tabular}%
}

\vspace{2pt}

\par\noindent
{\scriptsize
\textit{Results are reported as Value (Rank), where Rank is the Scott-Knott ESD rank among the 8 models of the setting, lower is better. Median Rank is the median over the seven categories.}
}

\end{table}

\begin{table}[t]
\caption{LLMs under zero-shot and few-shot prompting for OpenStack project.}
\label{tab:rq1-openstack}
\centering

\fontsize{8.5}{10}\selectfont
\setlength{\tabcolsep}{3pt}
\renewcommand{\arraystretch}{0.5}

\adjustbox{max width=\textwidth, max totalheight=0.9\textheight}{%
\begin{tabular}{@{}lll ccccccc ccc@{}}

\toprule

\rowcolor{headerblack}
\multirow{2}{*}{\color{white}\textbf{Metric}} &
\multirow{2}{*}{\color{white}\textbf{Setting}} &
\multirow{2}{*}{\color{white}\textbf{Model}} &
\multicolumn{7}{c}{\color{white}\textbf{Categories}} &
\multirow{2}{*}{\color{white}\textbf{Median Rank}} &
\multirow{2}{*}{\color{white}\textbf{Ma. Avg}} &
\multirow{2}{*}{\color{white}\textbf{Mi. Avg}}
\\[5pt]

\rowcolor{headerblack}
& & &
\color{white}\textbf{bug} &
\color{white}\textbf{resource} &
\color{white}\textbf{test} &
\color{white}\textbf{feature} &
\color{white}\textbf{refactor} &
\color{white}\textbf{merge} &
\color{white}\textbf{deprec.} &
& & \\

\midrule

 &
 &
GPT-4o
& .94 (2) & .81 (3) & .74 (3) & .67 (3) & .67 (2) & .88 (2) & .77 (3)
& 3.0 & .78 & .79 \\

\rowcolor{rowgray}
& & Gemini
& .85 (5) & .81 (3) & \textbf{.84 (1)} & .82 (2) & .47 (3) & \textbf{1.0 (1)} & .71 (4)
& 3.0 & .79 & .78 \\

& & DeepSeek
& .92 (3) & .82 (2) & .81 (2) & \textbf{.84 (1)} & \textbf{.93 (1)} & .88 (2) & .82 (2)
& \textbf{2.0} & \textbf{.86} & \textbf{.85} \\

\rowcolor{rowgray}
& & Gemma
& .57 (7) & .79 (4) & .62 (4) & .42 (5) & .27 (5) & .83 (3) & .65 (5)
& 5.0 & .59 & .54 \\

& \multirow{-2}{*}{\textbf{Zero-shot}} & Llama
& .74 (6) & .72 (5) & .63 (4) & .33 (7) & .23 (6) & .43 (6) & .51 (6)
& 6.0 & .51 & .52 \\

\rowcolor{rowgray}
& & CodeLlama
& .53 (8) & .69 (6) & .26 (7) & .23 (8) & .23 (6) & .44 (6) & .50 (7)
& 7.0 & .41 & .38 \\

& & Qwen
& .91 (4) & \textbf{.85 (1)} & .48 (5) & .38 (6) & .34 (4) & .60 (4) & .52 (6)
& 4.0 & .58 & .56 \\

\rowcolor{rowgray}
&  & Mixtral
& \textbf{1.0 (1)} & .59 (7) & .37 (6) & .53 (4) & .27 (5) & .50 (5) & \textbf{.85 (1)}
& 5.0 & .59 & .50 \\

\cmidrule(l){2-13}

\multirow{-2}{*}{\textbf{Precision}} &
& GPT-4o
& .95 (2) & .80 (3) & .76 (4) & .63 (3) & .70 (2) & .70 (4) & .54 (4)
& 3.0 & .72 & .77 \\

\rowcolor{rowgray}
& & Gemini
& .87 (6) & .79 (4) & .84 (3) & .79 (2) & .55 (3) & \textbf{1.0 (1)} & .58 (3)
& 3.0 & .77 & .78 \\

& & DeepSeek
& \textbf{.96 (1)} & \textbf{.85 (1)} & .86 (2) & \textbf{.83 (1)} & \textbf{.88 (1)} & .88 (2) & \textbf{.72 (1)}
& \textbf{1.0} & \textbf{.86} & \textbf{.87} \\

\rowcolor{rowgray}
& & Gemma
& .53 (7) & .70 (6) & .62 (6) & .43 (5) & .29 (7) & .38 (5) & .60 (3)
& 6.0 & .51 & .51 \\

& \multirow{-2}{*}{\textbf{Few-shot}} & Llama
& .88 (5) & .76 (5) & \textbf{.94 (1)} & .32 (7) & .38 (5) & .80 (3) & .58 (3)
& 5.0 & .66 & .53 \\

\rowcolor{rowgray}
& & CodeLlama
& .52 (8) & .58 (8) & .23 (8) & .20 (8) & .09 (8) & .02 (7) & .25 (6)
& 8.0 & .27 & .27 \\

& & Qwen
& .94 (3) & .85 (2) & .67 (5) & .41 (6) & .44 (4) & .71 (4) & .52 (5)
& 4.0 & .65 & .64 \\

\rowcolor{rowgray}
 &  & Mixtral
& .92 (4) & .62 (7) & .48 (7) & .47 (4) & .32 (6) & .19 (6) & .67 (2)
& 6.0 & .52 & .55 \\

\midrule

 &
 &
GPT-4o
& .82 (4) & .87 (3) & \textbf{.94 (1)} & .95 (2) & .85 (2) & \textbf{1.0 (1)} & .77 (2)
& 2.0 & .89 & .88 \\

\rowcolor{rowgray}
& & Gemini
& \textbf{.97 (1)} & \textbf{.93 (1)} & .90 (2) & .88 (4) & \textbf{.90 (1)} & \textbf{1.0 (1)} & .68 (4)
& \textbf{1.0} & \textbf{.89} & \textbf{.92} \\

& & DeepSeek
& .85 (3) & .81 (4) & .79 (3) & .74 (6) & .63 (6) & \textbf{1.0 (1)} & .64 (5)
& 4.0 & .78 & .79 \\

\rowcolor{rowgray}
& & Gemma
& .89 (2) & .65 (6) & .36 (6) & .94 (3) & .85 (2) & .71 (2) & .50 (6)
& 3.0 & .70 & .70 \\

& \multirow{-2}{*}{\textbf{Zero-shot}} & Llama
& .85 (3) & .66 (5) & .41 (5) & \textbf{.98 (1)} & .76 (4) & .43 (4) & \textbf{.86 (1)}
& 4.0 & .71 & .71 \\

\rowcolor{rowgray}
& & CodeLlama
& .52 (6) & .32 (8) & .07 (8) & .79 (5) & .37 (7) & .57 (3) & .05 (7)
& 7.0 & .38 & .37 \\

& & Qwen
& .53 (5) & .51 (7) & .31 (7) & \textbf{.98 (1)} & .80 (3) & .43 (4) & .73 (3)
& 4.0 & .61 & .57 \\

\rowcolor{rowgray}
&  & Mixtral
& .22 (7) & .93 (2) & .72 (4) & .73 (7) & .68 (5) & .43 (4) & .50 (6)
& 5.0 & .60 & .66 \\

\cmidrule(l){2-13}

\multirow{-2}{*}{\textbf{Recall}} &
& GPT-4o
& .76 (4) & .90 (4) & .95 (2) & .92 (3) & .73 (3) & \textbf{1.0 (1)} & \textbf{.95 (1)}
& 3.0 & .89 & .87 \\

\rowcolor{rowgray}
& & Gemini
& \textbf{.95 (1)} & \textbf{.96 (1)} & \textbf{.99 (1)} & .85 (4) & \textbf{.88 (1)} & \textbf{1.0 (1)} & \textbf{.95 (1)}
& \textbf{1.0} & \textbf{.94} & \textbf{.94} \\

& & DeepSeek
& .76 (4) & .90 (3) & .89 (3) & .68 (5) & .71 (4) & \textbf{1.0 (1)} & .59 (4)
& 4.0 & .79 & .81 \\

\rowcolor{rowgray}
& & Gemma
& .89 (2) & .61 (6) & .21 (7) & .92 (3) & .78 (2) & .86 (2) & .68 (3)
& 3.0 & .71 & .66 \\

& \multirow{-2}{*}{\textbf{Few-shot}} & Llama
& .43 (6) & .40 (8) & .16 (8) & \textbf{1.0 (1)} & .68 (5) & .57 (4) & .68 (3)
& 5.0 & .56 & .47 \\

\rowcolor{rowgray}
& & CodeLlama
& .79 (3) & .81 (5) & .27 (6) & \textbf{1.0 (1)} & .59 (6) & .57 (4) & .18 (6)
& 5.0 & .60 & .69 \\

& & Qwen
& .50 (5) & .59 (7) & .41 (5) & .98 (2) & .59 (6) & .71 (3) & .73 (2)
& 5.0 & .64 & .59 \\

\rowcolor{rowgray}
 &  & Mixtral
& .41 (7) & .93 (2) & .45 (4) & .65 (6) & .49 (7) & \textbf{1.0 (1)} & .36 (5)
& 5.0 & .61 & .63 \\

\midrule

 &
 &
GPT-4o
& .88 (2) & .84 (2) & .83 (2) & .79 (2) & \textbf{.75 (1)} & .93 (2) & \textbf{.77 (1)}
& 2.0 & .83 & .83 \\

\rowcolor{rowgray}
& & Gemini
& \textbf{.91 (1)} & \textbf{.87 (1)} & \textbf{.87 (1)} & \textbf{.85 (1)} & .62 (2) & \textbf{1.0 (1)} & .70 (3)
& \textbf{1.0} & \textbf{.83} & \textbf{.84} \\

& & DeepSeek
& .88 (2) & .82 (3) & .80 (3) & .79 (2) & \textbf{.75 (1)} & .93 (2) & .72 (2)
& 2.0 & .81 & .82 \\

\rowcolor{rowgray}
& & Gemma
& .69 (4) & .71 (5) & .46 (6) & .58 (4) & .41 (4) & .77 (3) & .56 (6)
& 4.0 & .60 & .61 \\

& \multirow{-2}{*}{\textbf{Zero-shot}} & Llama
& .79 (3) & .69 (6) & .50 (4) & .49 (6) & .36 (6) & .43 (5) & .64 (4)
& 5.0 & .56 & .60 \\

\rowcolor{rowgray}
& & CodeLlama
& .53 (6) & .43 (8) & .11 (8) & .35 (7) & .29 (7) & .50 (4) & .08 (7)
& 7.0 & .33 & .38 \\

& & Qwen
& .67 (5) & .64 (7) & .38 (7) & .55 (5) & .47 (3) & .50 (4) & .60 (5)
& 5.0 & .55 & .56 \\

\rowcolor{rowgray}
&  & Mixtral
& .36 (7) & .72 (4) & .49 (5) & .61 (3) & .39 (5) & .46 (5) & .63 (4)
& 5.0 & .52 & .57 \\

\cmidrule(l){2-13}

\multirow{-2}{*}{\textbf{F1}} &
& GPT-4o
& .84 (2) & .85 (3) & .84 (3) & .75 (2) & .71 (2) & .82 (3) & .69 (2)
& 2.0 & .79 & .81 \\

\rowcolor{rowgray}
& & Gemini
& \textbf{.91 (1)} & .87 (2) & \textbf{.91 (1)} & \textbf{.82 (1)} & .67 (3) & \textbf{1.0 (1)} & \textbf{.72 (1)}
& \textbf{1.0} & \textbf{.84} & \textbf{.86} \\

& & DeepSeek
& .85 (2) & \textbf{.88 (1)} & .88 (2) & .75 (2) & \textbf{.78 (1)} & .93 (2) & .65 (3)
& 2.0 & .82 & .84 \\

\rowcolor{rowgray}
& & Gemma
& .67 (3) & .65 (7) & .32 (6) & .59 (3) & .42 (6) & .52 (6) & .64 (3)
& 6.0 & .54 & .58 \\

& \multirow{-2}{*}{\textbf{Few-shot}} & Llama
& .57 (6) & .52 (8) & .28 (7) & .49 (5) & .49 (5) & .67 (5) & .62 (4)
& 5.0 & .52 & .50 \\

\rowcolor{rowgray}
& & CodeLlama
& .62 (5) & .68 (6) & .25 (8) & .33 (6) & .16 (8) & .03 (8) & .21 (7)
& 7.0 & .33 & .39 \\

& & Qwen
& .65 (4) & .69 (5) & .51 (4) & .58 (3) & .50 (4) & .71 (4) & .60 (5)
& 4.0 & .61 & .61 \\

\rowcolor{rowgray}
 &  & Mixtral
& .57 (6) & .75 (4) & .47 (5) & .55 (4) & .39 (7) & .33 (7) & .47 (6)
& 6.0 & .50 & .59 \\

\midrule

 &
 &
GPT-4o
& .82 (2) & .66 (2) & .77 (2) & .75 (2) & .72 (2) & .93 (2) & \textbf{.76 (1)}
& 2.0 & .77 & .78 \\

\rowcolor{rowgray}
& & Gemini
& \textbf{.86 (1)} & \textbf{.72 (1)} & \textbf{.82 (1)} & \textbf{.81 (1)} & .60 (3) & \textbf{1.0 (1)} & .68 (3)
& \textbf{1.0} & \textbf{.78} & \textbf{.80} \\

& & DeepSeek
& .82 (2) & .64 (3) & .73 (3) & .75 (2) & \textbf{.75 (1)} & .93 (2) & .71 (2)
& 2.0 & .76 & .78 \\

\rowcolor{rowgray}
& & Gemma
& .50 (5) & .49 (4) & .35 (5) & .52 (3) & .37 (5) & .77 (3) & .55 (6)
& 5.0 & .51 & .50 \\

& \multirow{-2}{*}{\textbf{Zero-shot}} & Llama
& .67 (3) & .41 (6) & .38 (4) & .42 (5) & .30 (7) & .42 (6) & .64 (4)
& 5.0 & .46 & .48 \\

\rowcolor{rowgray}
& & CodeLlama
& .28 (7) & .21 (8) & .00 (8) & .17 (6) & .18 (8) & .49 (4) & .14 (7)
& 7.0 & .21 & .21 \\

& & Qwen
& .60 (4) & .46 (5) & .23 (7) & .49 (4) & .43 (4) & .50 (4) & .58 (5)
& 4.0 & .47 & .45 \\

\rowcolor{rowgray}
&  & Mixtral
& .40 (6) & .35 (7) & .25 (6) & .52 (3) & .32 (6) & .45 (5) & .64 (4)
& 6.0 & .42 & .44 \\

\cmidrule(l){2-13}

\multirow{-2}{*}{\textbf{MCC}} &
& GPT-4o
& .78 (3) & .68 (3) & .79 (3) & .70 (2) & .68 (2) & .83 (3) & .70 (2)
& 3.0 & .74 & .76 \\

\rowcolor{rowgray}
& & Gemini
& \textbf{.85 (1)} & .73 (2) & \textbf{.88 (1)} & \textbf{.78 (1)} & .65 (3) & \textbf{1.0 (1)} & \textbf{.73 (1)}
& \textbf{1.0} & \textbf{.80} & \textbf{.82} \\

& & DeepSeek
& .79 (2) & \textbf{.75 (1)} & .83 (2) & .71 (2) & \textbf{.77 (1)} & .93 (2) & .63 (3)
& 2.0 & .77 & .80 \\

\rowcolor{rowgray}
& & Gemma
& .46 (7) & .35 (6) & .25 (7) & .52 (3) & .37 (5) & .56 (6) & .62 (3)
& 6.0 & .45 & .46 \\

& \multirow{-2}{*}{\textbf{Few-shot}} & Llama
& .50 (6) & .31 (7) & .33 (5) & .42 (5) & .43 (4) & .67 (5) & .60 (4)
& 5.0 & .47 & .38 \\

\rowcolor{rowgray}
& & CodeLlama
& .38 (8) & .26 (8) & $-.06$ (8) & .15 (6) & $-.07$ (7) & $-.01$ (8) & .17 (6)
& 8.0 & .12 & .15 \\

& & Qwen
& .59 (4) & .51 (4) & .41 (4) & .53 (3) & .43 (4) & .71 (4) & .58 (4)
& 4.0 & .54 & .52 \\

\rowcolor{rowgray}
 &  & Mixtral
& .51 (5) & .42 (5) & .28 (6) & .44 (4) & .30 (6) & .42 (7) & .47 (5)
& 5.0 & .41 & .48 \\

\bottomrule

\end{tabular}%
}

\vspace{2pt}

\end{table}

\begin{table}[t]
\caption{LLMs under zero-shot and few-shot prompting for Qt project.}
\label{tab:rq1-qt}
\centering

\fontsize{8.5}{10}\selectfont
\setlength{\tabcolsep}{3pt}
\renewcommand{\arraystretch}{0.5}

\adjustbox{max width=\textwidth, max totalheight=0.9\textheight}{%
\begin{tabular}{@{}lll ccccccc ccc@{}}

\toprule

\rowcolor{headerblack}
\multirow{2}{*}{\color{white}\textbf{Metric}} &
\multirow{2}{*}{\color{white}\textbf{Setting}} &
\multirow{2}{*}{\color{white}\textbf{Model}} &
\multicolumn{7}{c}{\color{white}\textbf{Categories}} &
\multirow{2}{*}{\color{white}\textbf{Median Rank}} &
\multirow{2}{*}{\color{white}\textbf{Ma. Avg}} &
\multirow{2}{*}{\color{white}\textbf{Mi. Avg}}
\\[5pt]

\rowcolor{headerblack}
& & &
\color{white}\textbf{bug} &
\color{white}\textbf{resource} &
\color{white}\textbf{test} &
\color{white}\textbf{feature} &
\color{white}\textbf{refactor} &
\color{white}\textbf{merge} &
\color{white}\textbf{deprec.} &
& & \\

\midrule

 &
 &
GPT-4o
& .87 (2) & \textbf{.96 (1)} & .91 (3) & .65 (3) & .68 (2) & \textbf{1.0 (1)} & \textbf{1.0 (1)}
& \textbf{2.0} & .87 & .82 \\

\rowcolor{rowgray}
& & Gemini
& .76 (6) & .94 (3) & \textbf{.98 (1)} & \textbf{.86 (1)} & .62 (3) & .50 (2) & 1.0 (3)
& 3.0 & .81 & .79 \\

& & DeepSeek
& .85 (4) & .95 (2) & .97 (2) & .78 (2) & \textbf{.83 (1)} & \textbf{1.0 (1)} & .80 (2)
& \textbf{2.0} & \textbf{.88} & \textbf{.88} \\

\rowcolor{rowgray}
& & Gemma
& .67 (7) & .82 (5) & .75 (6) & .46 (5) & .39 (7) & \textbf{1.0 (1)} & .71 (3)
& 5.0 & .69 & .58 \\

& \multirow{-2}{*}{\textbf{Zero-shot}} & Llama
& .78 (5) & .68 (7) & .90 (4) & .33 (7) & .43 (6) & .00 (4) & .38 (6)
& 6.0 & .50 & .55 \\

\rowcolor{rowgray}
& & CodeLlama
& .57 (8) & .74 (6) & .70 (7) & .23 (8) & .50 (5) & .00 (4) & .50 (5)
& 6.0 & .46 & .44 \\

& & Qwen
& .86 (3) & .91 (4) & .79 (5) & .39 (6) & .51 (4) & .00 (4) & .50 (5)
& 4.0 & .57 & .63 \\

\rowcolor{rowgray}
&  & Mixtral
& \textbf{.98 (1)} & .44 (8) & .58 (8) & .56 (4) & .35 (8) & .12 (3) & .60 (4)
& 4.0 & .52 & .47 \\

\cmidrule(l){2-13}

\multirow{-2}{*}{\textbf{Precision}} &
& GPT-4o
& \textbf{.97 (1)} & \textbf{.96 (1)} & .92 (4) & .60 (3) & .65 (2) & .33 (2) & .56 (3)
& \textbf{2.0} & .71 & .80 \\

\rowcolor{rowgray}
& & Gemini
& .74 (6) & .95 (2) & .95 (3) & .75 (2) & .63 (3) & .05 (3) & .67 (2)
& 3.0 & .68 & .75 \\

& & DeepSeek
& .88 (4) & .92 (3) & .97 (2) & \textbf{.85 (1)} & \textbf{.77 (1)} & \textbf{1.0 (1)} & .67 (2)
& \textbf{2.0} & \textbf{.86} & \textbf{.87} \\

\rowcolor{rowgray}
& & Gemma
& .77 (5) & .81 (4) & \textbf{1.0 (1)} & .48 (5) & .33 (7) & \textbf{1.0 (1)} & \textbf{1.0 (1)}
& 4.0 & .77 & .56 \\

& \multirow{-2}{*}{\textbf{Few-shot}} & Llama
& .93 (2) & \textbf{.96 (1)} & \textbf{1.0 (1)} & .43 (7) & .48 (5) & .00 (4) & .71 (2)
& \textbf{2.0} & .65 & .62 \\

\rowcolor{rowgray}
& & CodeLlama
& .48 (7) & .49 (5) & .21 (7) & .23 (8) & .26 (8) & .00 (4) & .29 (4)
& 7.0 & .28 & .34 \\

& & Qwen
& .89 (3) & .92 (3) & .90 (5) & .46 (6) & .51 (4) & .00 (4) & .53 (3)
& 4.0 & .60 & .68 \\

\rowcolor{rowgray}
 &  & Mixtral
& .88 (4) & .46 (6) & .80 (6) & .53 (4) & .36 (6) & .00 (4) & 1.0 (2)
& 4.0 & .58 & .50 \\

\midrule

 &
 &
GPT-4o
& .82 (4) & .79 (4) & \textbf{.96 (1)} & .88 (3) & .89 (4) & \textbf{1.0 (1)} & .38 (3)
& 3.0 & \textbf{.82} & .84 \\

\rowcolor{rowgray}
& & Gemini
& \textbf{.94 (1)} & .83 (2) & .87 (2) & .64 (6) & \textbf{.95 (1)} & \textbf{1.0 (1)} & .08 (6)
& \textbf{2.0} & .76 & \textbf{.85} \\

& & DeepSeek
& .85 (3) & .81 (3) & .83 (3) & .55 (7) & .84 (6) & \textbf{1.0 (1)} & .31 (4)
& 3.0 & .74 & .79 \\

\rowcolor{rowgray}
& & Gemma
& .89 (2) & .60 (5) & .38 (6) & .79 (4) & .91 (2) & \textbf{1.0 (1)} & .38 (3)
& 3.0 & .71 & .73 \\

& \multirow{-2}{*}{\textbf{Zero-shot}} & Llama
& .80 (5) & .40 (7) & .37 (7) & \textbf{.95 (1)} & .82 (7) & .00 (2) & .46 (2)
& 5.0 & .54 & .66 \\

\rowcolor{rowgray}
& & CodeLlama
& .66 (6) & .16 (8) & .10 (8) & .69 (5) & .30 (8) & .00 (2) & .08 (6)
& 6.0 & .28 & .40 \\

& & Qwen
& .63 (7) & .56 (6) & .52 (5) & .90 (2) & .90 (3) & .00 (2) & \textbf{.54 (1)}
& 3.0 & .58 & .67 \\

\rowcolor{rowgray}
&  & Mixtral
& .30 (8) & \textbf{.96 (1)} & .61 (4) & .40 (8) & .88 (5) & \textbf{1.0 (1)} & .23 (5)
& 5.0 & .62 & .60 \\

\cmidrule(l){2-13}

\multirow{-2}{*}{\textbf{Recall}} &
& GPT-4o
& .70 (4) & .81 (4) & \textbf{.97 (1)} & \textbf{.88 (1)} & .94 (3) & \textbf{1.0 (1)} & \textbf{.77 (1)}
& \textbf{1.0} & \textbf{.87} & .83 \\

\rowcolor{rowgray}
& & Gemini
& \textbf{.94 (1)} & .87 (2) & .86 (3) & .67 (4) & .95 (2) & \textbf{1.0 (1)} & .31 (4)
& 2.0 & .80 & \textbf{.87} \\

& & DeepSeek
& .82 (3) & .83 (3) & .87 (2) & .57 (5) & .82 (7) & \textbf{1.0 (1)} & .31 (4)
& 3.0 & .75 & .79 \\

\rowcolor{rowgray}
& & Gemma
& .70 (4) & .69 (5) & .30 (5) & .76 (3) & \textbf{.97 (1)} & \textbf{1.0 (1)} & .15 (5)
& 4.0 & .65 & .67 \\

& \multirow{-2}{*}{\textbf{Few-shot}} & Llama
& .44 (6) & .44 (8) & .14 (8) & \textbf{.88 (1)} & .93 (4) & .00 (2) & .38 (3)
& 4.0 & .46 & .52 \\

\rowcolor{rowgray}
& & CodeLlama
& .92 (2) & .50 (7) & .24 (7) & .84 (2) & .88 (6) & .00 (2) & .15 (5)
& 5.0 & .51 & .69 \\

& & Qwen
& .65 (5) & .63 (6) & .54 (4) & .84 (2) & .90 (5) & .00 (2) & .62 (2)
& 4.0 & .60 & .69 \\

\rowcolor{rowgray}
 &  & Mixtral
& .34 (7) & \textbf{.96 (1)} & .28 (6) & .43 (6) & .71 (8) & .00 (2) & .08 (6)
& 6.0 & .40 & .53 \\

\midrule

 &
 &
GPT-4o
& .84 (2) & .86 (3) & \textbf{.93 (1)} & \textbf{.74 (1)} & .77 (2) & \textbf{1.0 (1)} & \textbf{.56 (1)}
& \textbf{1.0} & \textbf{.82} & .83 \\

\rowcolor{rowgray}
& & Gemini
& .84 (3) & \textbf{.88 (1)} & \textbf{.93 (1)} & .73 (2) & .75 (3) & .67 (2) & .14 (5)
& 2.0 & .71 & .82 \\

& & DeepSeek
& \textbf{.85 (1)} & .88 (2) & .89 (2) & .65 (3) & \textbf{.83 (1)} & \textbf{1.0 (1)} & .44 (3)
& 2.0 & .79 & \textbf{.83} \\

\rowcolor{rowgray}
& & Gemma
& .77 (5) & .70 (4) & .50 (6) & .58 (4) & .54 (6) & \textbf{1.0 (1)} & .50 (2)
& 4.0 & .66 & .64 \\

& \multirow{-2}{*}{\textbf{Zero-shot}} & Llama
& .79 (4) & .50 (6) & .52 (5) & .49 (6) & .57 (5) & .00 (4) & .41 (3)
& 5.0 & .47 & .60 \\

\rowcolor{rowgray}
& & CodeLlama
& .62 (7) & .26 (7) & .17 (7) & .34 (8) & .38 (8) & .00 (4) & .13 (5)
& 7.0 & .27 & .42 \\

& & Qwen
& .73 (6) & .70 (4) & .63 (3) & .54 (5) & .65 (4) & .00 (4) & .52 (2)
& 4.0 & .54 & .65 \\

\rowcolor{rowgray}
&  & Mixtral
& .46 (8) & .60 (5) & .59 (4) & .46 (7) & .50 (7) & .22 (3) & .33 (4)
& 5.0 & .45 & .53 \\

\cmidrule(l){2-13}

\multirow{-2}{*}{\textbf{F1}} &
& GPT-4o
& .81 (3) & .88 (2) & \textbf{.95 (1)} & \textbf{.71 (1)} & .77 (2) & .50 (2) & \textbf{.65 (1)}
& \textbf{2.0} & .75 & .82 \\

\rowcolor{rowgray}
& & Gemini
& .82 (2) & \textbf{.91 (1)} & .90 (3) & \textbf{.71 (1)} & .76 (3) & .10 (3) & .42 (4)
& 3.0 & .66 & .80 \\

& & DeepSeek
& \textbf{.85 (1)} & .87 (3) & .92 (2) & .68 (2) & \textbf{.80 (1)} & \textbf{1.0 (1)} & .42 (4)
& \textbf{2.0} & \textbf{.79} & \textbf{.83} \\

\rowcolor{rowgray}
& & Gemma
& .73 (5) & .74 (4) & .46 (5) & .59 (3) & .49 (6) & \textbf{1.0 (1)} & .27 (5)
& 5.0 & .61 & .61 \\

& \multirow{-2}{*}{\textbf{Few-shot}} & Llama
& .59 (7) & .60 (6) & .25 (7) & .58 (4) & .63 (5) & .00 (4) & .50 (3)
& 5.0 & .45 & .57 \\

\rowcolor{rowgray}
& & CodeLlama
& .63 (6) & .49 (7) & .22 (8) & .36 (6) & .40 (8) & .00 (4) & .20 (6)
& 6.0 & .33 & .46 \\

& & Qwen
& .75 (4) & .75 (4) & .67 (4) & .59 (3) & .65 (4) & .00 (4) & .57 (2)
& 4.0 & .57 & .69 \\

\rowcolor{rowgray}
 &  & Mixtral
& .49 (8) & .62 (5) & .42 (6) & .48 (5) & .48 (7) & .00 (4) & .14 (7)
& 6.0 & .37 & .51 \\

\midrule

 &
 &
GPT-4o
& .74 (2) & .82 (2) & \textbf{.92 (1)} & \textbf{.70 (1)} & .71 (2) & \textbf{1.0 (1)} & \textbf{.61 (1)}
& \textbf{1.0} & \textbf{.79} & .79 \\

\rowcolor{rowgray}
& & Gemini
& .71 (3) & \textbf{.84 (1)} & \textbf{.91 (1)} & \textbf{.70 (1)} & .70 (3) & .71 (2) & .27 (5)
& 2.0 & .69 & .78 \\

& & DeepSeek
& \textbf{.74 (1)} & \textbf{.84 (1)} & .88 (2) & .61 (2) & \textbf{.79 (1)} & \textbf{1.0 (1)} & .49 (2)
& \textbf{1.0} & .76 & \textbf{.80} \\

\rowcolor{rowgray}
& & Gemma
& .58 (6) & .61 (4) & .47 (6) & .51 (3) & .43 (6) & \textbf{1.0 (1)} & .51 (2)
& 4.0 & .59 & .56 \\

& \multirow{-2}{*}{\textbf{Zero-shot}} & Llama
& .64 (4) & .39 (6) & .52 (4) & .44 (5) & .44 (5) & .00 (4) & .39 (3)
& 4.0 & .40 & .50 \\

\rowcolor{rowgray}
& & CodeLlama
& .31 (8) & .26 (7) & .22 (7) & .20 (7) & .27 (8) & .00 (4) & .19 (6)
& 7.0 & .20 & .29 \\

& & Qwen
& .59 (5) & .64 (3) & .58 (3) & .48 (4) & .57 (4) & .00 (4) & .50 (2)
& 4.0 & .48 & .57 \\

\rowcolor{rowgray}
&  & Mixtral
& .43 (7) & .44 (5) & .50 (5) & .39 (6) & .36 (7) & .35 (3) & .36 (4)
& 5.0 & .40 & .41 \\

\cmidrule(l){2-13}

\multirow{-2}{*}{\textbf{MCC}} &
& GPT-4o
& .73 (2) & .84 (2) & \textbf{.93 (1)} & \textbf{.67 (1)} & .71 (2) & .58 (2) & \textbf{.64 (1)}
& 2.0 & .73 & .77 \\

\rowcolor{rowgray}
& & Gemini
& .69 (3) & \textbf{.88 (1)} & .88 (3) & \textbf{.66 (1)} & .70 (3) & .22 (3) & .44 (4)
& 3.0 & .64 & .76 \\

& & DeepSeek
& \textbf{.75 (1)} & .83 (3) & .90 (2) & \textbf{.65 (1)} & \textbf{.74 (1)} & \textbf{1.0 (1)} & .44 (4)
& \textbf{1.0} & \textbf{.76} & \textbf{.79} \\

\rowcolor{rowgray}
& & Gemma
& .56 (5) & .66 (5) & .50 (5) & .52 (3) & .37 (6) & \textbf{1.0 (1)} & .39 (5)
& 5.0 & .57 & .52 \\

& \multirow{-2}{*}{\textbf{Few-shot}} & Llama
& .51 (6) & .58 (6) & .34 (7) & .52 (3) & .54 (5) & .00 (4) & .51 (3)
& 5.0 & .43 & .48 \\

\rowcolor{rowgray}
& & CodeLlama
& .26 (8) & .29 (8) & .03 (8) & .23 (5) & .17 (8) & .00 (4) & .19 (7)
& 8.0 & .17 & .31 \\

& & Qwen
& .64 (4) & .69 (4) & .65 (4) & .53 (2) & .57 (4) & .00 (4) & .56 (2)
& 4.0 & .52 & .62 \\

\rowcolor{rowgray}
 &  & Mixtral
& .41 (7) & .47 (7) & .42 (6) & .40 (4) & .31 (7) & .00 (4) & .27 (6)
& 6.0 & .32 & .40 \\

\bottomrule

\end{tabular}%
}

\vspace{2pt}

\end{table}

\textbf{Finding \#1: DeepSeek, GPT-4o and Gemini form the top Scott-Knott group, the open-weight LLMs form lower groups, and CodeLlama forms the lowest one. DeepSeek achieves the highest observed performance in both settings (macro-F1 0.79 zero-shot and 0.80 few-shot), followed by GPT-4o and Gemini (0.76--0.77). DeepSeek's lead over GPT-4o and Gemini is small: 0.02--0.03 macro-F1. At the change level, it is statistically significant but negligible in size ($|\delta| \leq 0.09$). GPT-4o and Gemini are not statistically distinguishable from each other in either setting. The three produce a label set that is at least half correct (Jaccard $\geq 0.5$) for 83\%--90\% of the changes. GPT-4o and Gemini mostly add labels: they assign 1.51--1.69 labels per change, against 1.35 in the ground truth. DeepSeek is more conservative: it assigns 1.27--1.29 labels per change, so its macro-precision (0.83--0.84) exceeds its macro-recall (0.76--0.77). Qwen is the strongest open-weight LLM (macro-F1 0.59 zero-shot and 0.64 few-shot), but it remains below the three top LLMs, by at least 0.16 macro-F1 under zero-shot and 0.13 under few-shot prompting. This difference is statistically significant, with a small effect size; against Gemma, Llama and Mixtral, the effect size is medium. Under zero-shot prompting, Qwen, Gemma, Llama and Mixtral share the second Scott-Knott group, since their per-change differences are negligible. Under few-shot prompting, Qwen forms a group of its own, above Mixtral, Gemma and Llama. Model size does not order these open-weight LLMs: Mixtral, the largest, has a lower macro-F1 than the 7.6B-parameter Qwen in both settings. CodeLlama, the only code-specialized LLM, forms the lowest group in both settings and also ranks below the general-purpose Llama.}

\textbf{Finding \#2: Few-shot prompting does not meaningfully change the top LLMs and has small, model-dependent effects on the open-weight LLMs.} For GPT-4o and Gemini, we found no statistically significant difference between the two settings, and the change in macro-F1 is within $\pm 0.01$, with 95\% confidence intervals ($[-0.030, +0.011]$ for GPT-4o and $[-0.016, +0.029]$ for Gemini). For DeepSeek, the per-change difference is statistically significant but negligible in size, and its macro-F1 changes by only $+0.004$ (95\% CI $[-0.014, +0.022]$). For the open-weight LLMs, the direction of the effect depends on the model, but its size is negligible for all of them. Few-shot prompting yields a statistically significant improvement for Qwen (macro-F1 $+0.04$, 95\% CI $[+0.02, +0.06]$; mean Jaccard from 0.56 to 0.61) and Mixtral (mean Jaccard from 0.47 to 0.51), and a statistically significant decrease for Gemma (mean Jaccard from 0.53 to 0.49). For Llama, the evidence of a decrease is weak: macro-F1 drops by 0.03, but the per-change difference is not significant. For CodeLlama, the two measures disagree. Macro-F1 increases by 0.07, but the per-change difference is not significant, and the share of changes with a Jaccard of at least 0.5 falls from 40\% to 26\%. This coincides with an increase in the number of predicted labels, from 1.27 to 3.28 per change. Few-shot prompting therefore does not narrow the gap between the top LLMs and the open-weight LLMs.

\textbf{Finding \#3: The relative ranking of the LLMs is consistent across projects and prompting settings.} The LLMs are ranked almost the same way in the three projects and under both prompting settings. DeepSeek, GPT-4o and Gemini occupy the first three positions, and CodeLlama the last, in every project and setting (Tables~\ref{tab:rq1-android}--\ref{tab:rq1-qt}); DeepSeek ranks first on Android in both settings and on Qt under few-shot prompting. The other differences are confined to the middle of the ranking, where Qwen, Gemma and Mixtral change places across projects and settings. Absolute performance, however, varies by project: the top LLMs perform lowest on Android. The drop is small for DeepSeek, which reaches a mean per-change Jaccard of 0.78--0.80 on Android against 0.78--0.81 on OpenStack and Qt, but large for GPT-4o and Gemini, which reach 0.68--0.70 on Android against 0.76--0.82, with the largest per-category drop on resource. Per-project macro-F1 should be interpreted with caution for OpenStack and Qt, where merge has only 7 and 1 positive changes, respectively.

\textbf{Finding \#4: Deprecate is the most difficult intent for the top LLMs in both prompting settings, refactor is the second most difficult for GPT-4o and Gemini but not for DeepSeek, and test and merge show the largest differences between LLMs.} For DeepSeek, GPT-4o and Gemini, deprecate is the lowest-scoring category in both settings (F1 0.54--0.64). Refactor is the second lowest for GPT-4o and Gemini (F1 0.65--0.71), whereas their other five categories reach 0.72--0.87. For refactor, the LLMs mostly lose precision: all of them except DeepSeek predict refactor for more changes than carry it, and none of them exceeds a precision of 0.63. DeepSeek predicts refactor at about its true rate and reaches a precision of 0.78--0.82 and an F1 of 0.78--0.79 on it. Although the few-shot examples include both intents, few-shot prompting changes the F1 of deprecate and refactor by at most 0.09 for any LLM, in both directions. In contrast, test and merge separate the top LLMs (F1 0.82--0.87 on test and 0.75--0.90 on merge) from the open-weight LLMs (at most 0.59 and 0.66).

Overlapping intents do not make a change harder for GPT-4o and Gemini. They reach a similar or higher mean Jaccard on the 370 multi-label changes than on the single-label ones, and all their differences are negligible. DeepSeek, in contrast, scores lower on multi-label changes. This follows from its conservative labeling (Finding~\#1): it often returns only one of the intents of a multi-label change, so its label set is still at least half correct for 92\% of these changes. For the open-weight LLMs, multi-label changes are harder in several cases: Qwen loses 0.15 and 0.17 Jaccard under zero-shot and few-shot prompting, and Llama and Mixtral lose 0.18 and 0.11 under few-shot prompting. CodeLlama under few-shot prompting is the exception, with a higher score on multi-label changes (0.36 versus 0.26), which follows from the many labels it predicts per change (Finding~\#2).

\begin{tcolorbox}[colback=gray!10, colframe=gray!80!black, title=RQ1 Summary]DeepSeek, GPT-4o and Gemini form the top Scott-Knott group. DeepSeek achieves the highest macro-F1. The open-weight LLMs perform significantly lower, with Qwen the strongest, and CodeLlama forms the lowest group. Few-shot prompting does not meaningfully change the top LLMs, and its effect on the open-weight LLMs is small and model-dependent. Deprecate is the most difficult intent for the top LLMs.
\end{tcolorbox}

\subsection{RQ2 Results: Comparison with the Baselines}

Tables~\ref{tab:rq2-android}, \ref{tab:rq2-openstack} and~\ref{tab:rq2-qt} report the per-project and per-category results of ML, DL, and heuristic approaches. Scott-Knott ESD places DeepSeek, Gemini and GPT-4o in the top group, GraphCodeBERT and RoBERTa in the second, CodeBERT, the heuristic, LGBM, BERT, and RF in the third, and DT in the last.

\begin{table}[t]
\caption{LLMs versus heuristic, ML and DL baselines for Android.}
\label{tab:rq2-android}
\centering

\fontsize{8.5}{10}\selectfont
\setlength{\tabcolsep}{3pt}
\renewcommand{\arraystretch}{0.5}

\adjustbox{max width=\textwidth, max totalheight=0.9\textheight}{%
\begin{tabular}{@{}lll ccccccc ccc@{}}

\toprule

\rowcolor{headerblack}
\multirow{2}{*}{\color{white}\textbf{Metric}} &
\multirow{2}{*}{\color{white}\textbf{Approach}} &
\multirow{2}{*}{\color{white}\textbf{Model}} &
\multicolumn{7}{c}{\color{white}\textbf{Categories}} &
\multirow{2}{*}{\color{white}\textbf{Median Rank}} &
\multirow{2}{*}{\color{white}\textbf{Ma. Avg}} &
\multirow{2}{*}{\color{white}\textbf{Mi. Avg}}
\\[5pt]

\rowcolor{headerblack}
& & &
\color{white}\textbf{bug} &
\color{white}\textbf{resource} &
\color{white}\textbf{test} &
\color{white}\textbf{feature} &
\color{white}\textbf{refactor} &
\color{white}\textbf{merge} &
\color{white}\textbf{deprec.} &
& & \\

\midrule

 &
\textbf{Heuristic} &
Wang et al.
& .49 (9) & .33 (9) & .42 (7) & .57 (3) & \textbf{.80 (1)} & .63 (6) & .15 (4)
& 6.0 & .48 & .44 \\

\cmidrule(l){2-13}

\rowcolor{rowgray}
&  &
DT
& .45 (10) & .28 (11) & .22 (11) & .24 (7) & .20 (7) & .75 (5) & .03 (9)
& 9.0 & .31 & .19 \\

& \textbf{ML (BR)} & RF
& .45 (10) & .54 (6) & .31 (9) & .22 (8) & .16 (10) & .00 (8) & .03 (8)
& 8.0 & .24 & .32 \\

&  & LGBM
& .55 (7) & .57 (4) & .27 (10) & .32 (5) & .28 (5) & \textbf{1.0 (1)} & .12 (5)
& 5.0 & .44 & .40 \\

\cmidrule(l){2-13}

\rowcolor{rowgray}
&  &
DT
& .44 (10) & .32 (10) & .22 (11) & .18 (10) & .20 (7) & .92 (2) & .03 (9)
& 10.0 & .33 & .20 \\

& \textbf{ML (CC)} & RF
& .51 (8) & .55 (5) & .37 (8) & .21 (9) & .16 (10) & .00 (8) & .04 (7)
& 8.0 & .26 & .35 \\

&  & LGBM
& .54 (7) & .54 (6) & .27 (10) & .24 (7) & .28 (5) & \textbf{1.0 (1)} & .00 (10)
& 7.0 & .41 & .39 \\

\cmidrule(l){2-13}

\rowcolor{rowgray}
\multirow{-2}{*}{\textbf{Precision}} &  &
BERT
& .57 (6) & .44 (7) & .48 (6) & .20 (9) & .13 (11) & .33 (7) & .07 (6)
& 7.0 & .32 & .34 \\

& & RoBERTa
& .60 (4) & .40 (8) & .55 (4) & .45 (4) & .27 (6) & 1.0 (6) & .00 (10)
& 6.0 & .47 & .49 \\

& \multirow{-2}{*}{\textbf{DL}} & CodeBERT
& .58 (5) & .56 (5) & .41 (7) & .20 (9) & .17 (9) & .70 (5) & .04 (8)
& 7.0 & .38 & .30 \\

&  & GraphCodeBERT
& .58 (5) & .54 (6) & .59 (3) & .30 (6) & .18 (8) & .73 (5) & .00 (10)
& 6.0 & .42 & .47 \\

\cmidrule(l){2-13}

\rowcolor{rowgray}
&  &
Gemini
& .62 (3) & .61 (3) & .65 (2) & .70 (2) & .43 (4) & .86 (4) & .38 (3)
& 3.0 & .61 & .63 \\

& \textbf{LLM (few-shot)} & GPT-4o
& .85 (2) & .69 (2) & .54 (5) & .56 (3) & .53 (3) & .92 (2) & .41 (2)
& 2.0 & .64 & .67 \\

 &  & DeepSeek
& \textbf{.87 (1)} & \textbf{.75 (1)} & \textbf{.77 (1)} & \textbf{.75 (1)} & .74 (2) & .90 (3) & \textbf{.75 (1)}
& \textbf{1.0} & \textbf{.79} & \textbf{.81} \\

\midrule

 &
\textbf{Heuristic} &
Wang et al.
& .87 (4) & \textbf{.92 (1)} & .94 (2) & .25 (12) & .19 (11) & .59 (4) & .60 (3)
& 4.0 & .62 & .68 \\

\cmidrule(l){2-13}

\rowcolor{rowgray}
&  &
DT
& .54 (11) & .71 (4) & .35 (11) & .19 (14) & .63 (4) & .03 (9) & \textbf{1.0 (1)}
& 9.0 & .49 & .41 \\

& \textbf{ML (BR)} & RF
& .88 (3) & .58 (8) & .47 (9) & .24 (13) & .37 (9) & .00 (11) & .30 (4)
& 9.0 & .41 & .46 \\

&  & LGBM
& .76 (8) & .69 (5) & .74 (6) & .36 (9) & .53 (6) & .07 (8) & .20 (5)
& 6.0 & .48 & .52 \\

\cmidrule(l){2-13}

\rowcolor{rowgray}
&  &
DT
& .64 (10) & .68 (6) & .35 (11) & \textbf{1.0 (1)} & .63 (4) & .12 (6) & \textbf{1.0 (1)}
& 6.0 & .63 & .56 \\

& \textbf{ML (CC)} & RF
& .86 (5) & .53 (10) & .37 (10) & .39 (8) & .37 (9) & .00 (11) & .20 (5)
& 9.0 & .39 & .45 \\

&  & LGBM
& .74 (9) & .67 (7) & .74 (6) & .31 (10) & .53 (6) & .09 (7) & .00 (6)
& 7.0 & .44 & .51 \\

\cmidrule(l){2-13}

\rowcolor{rowgray}
\multirow{-2}{*}{\textbf{Recall}} &  &
BERT
& .85 (6) & .55 (9) & .69 (7) & .51 (6) & .42 (8) & .01 (10) & .30 (4)
& 7.0 & .48 & .52 \\

& & RoBERTa
& .91 (2) & .58 (8) & .90 (4) & .43 (7) & .47 (7) & .01 (10) & .00 (6)
& 7.0 & .47 & .56 \\

& \multirow{-2}{*}{\textbf{DL}} & CodeBERT
& .74 (9) & .54 (10) & .50 (8) & .28 (11) & .56 (5) & .07 (8) & .70 (2)
& 8.0 & .48 & .47 \\

&  & GraphCodeBERT
& .91 (2) & .33 (11) & .87 (5) & .64 (5) & .35 (10) & .35 (5) & .00 (6)
& 5.0 & .49 & .60 \\

\cmidrule(l){2-13}

\rowcolor{rowgray}
&  &
Gemini
& \textbf{.99 (1)} & .87 (2) & \textbf{.99 (1)} & .87 (4) & \textbf{.93 (1)} & .77 (2) & .30 (4)
& \textbf{2.0} & \textbf{.82} & \textbf{.89} \\

& \textbf{LLM (few-shot)} & GPT-4o
& .83 (7) & .67 (7) & \textbf{.99 (1)} & .97 (2) & .67 (3) & .68 (3) & .70 (2)
& 3.0 & .79 & .80 \\

 &  & DeepSeek
& .83 (7) & .77 (3) & .91 (3) & .88 (3) & .79 (2) & \textbf{.91 (1)} & .30 (4)
& 3.0 & .77 & .84 \\

\midrule

 &
\textbf{Heuristic} &
Wang et al.
& .62 (9) & .49 (9) & .58 (5) & .35 (6) & .30 (5) & .61 (4) & .24 (4)
& 5.0 & .46 & .53 \\

\cmidrule(l){2-13}

\rowcolor{rowgray}
&  &
DT
& .49 (12) & .41 (12) & .27 (10) & .21 (11) & .30 (5) & .06 (9) & .05 (9)
& 10.0 & .26 & .26 \\

& \textbf{ML (BR)} & RF
& .60 (10) & .56 (6) & .38 (9) & .23 (10) & .22 (8) & .00 (11) & .06 (8)
& 9.0 & .29 & .38 \\

&  & LGBM
& .64 (8) & .63 (4) & .39 (8) & .34 (6) & .37 (3) & .14 (8) & .15 (5)
& 6.0 & .38 & .46 \\

\cmidrule(l){2-13}

\rowcolor{rowgray}
&  &
DT
& .52 (11) & .43 (11) & .27 (10) & .30 (7) & .30 (5) & .21 (6) & .05 (9)
& 9.0 & .30 & .29 \\

& \textbf{ML (CC)} & RF
& .64 (8) & .54 (7) & .37 (9) & .27 (9) & .22 (8) & .00 (11) & .07 (7)
& 8.0 & .30 & .39 \\

&  & LGBM
& .63 (9) & .59 (5) & .39 (8) & .27 (9) & .37 (3) & .17 (7) & .00 (10)
& 8.0 & .35 & .44 \\

\cmidrule(l){2-13}

\rowcolor{rowgray}
\multirow{-2}{*}{\textbf{F1 Score}} &  &
BERT
& .68 (6) & .49 (8) & .57 (6) & .29 (8) & .20 (9) & .02 (10) & .11 (6)
& 8.0 & .34 & .41 \\

& & RoBERTa
& .72 (4) & .47 (10) & .69 (4) & .44 (4) & .34 (4) & .02 (10) & .00 (10)
& 4.0 & .38 & .52 \\

& \multirow{-2}{*}{\textbf{DL}} & CodeBERT
& .65 (7) & .55 (6) & .45 (7) & .23 (10) & .26 (6) & .13 (8) & .07 (7)
& 7.0 & .34 & .36 \\

&  & GraphCodeBERT
& .71 (5) & .41 (12) & .70 (3) & .41 (5) & .24 (7) & .47 (5) & .00 (10)
& 5.0 & .42 & .52 \\

\cmidrule(l){2-13}

\rowcolor{rowgray}
&  &
Gemini
& .76 (3) & .72 (2) & .78 (2) & .77 (2) & .59 (2) & .81 (2) & .33 (3)
& 2.0 & .68 & .74 \\

& \textbf{LLM (few-shot)} & GPT-4o
& .84 (2) & .68 (3) & .70 (3) & .71 (3) & .59 (2) & .78 (3) & \textbf{.52 (1)}
& 3.0 & .69 & .73 \\

 &  & DeepSeek
& \textbf{.85 (1)} & \textbf{.76 (1)} & \textbf{.83 (1)} & \textbf{.81 (1)} & \textbf{.76 (1)} & \textbf{.90 (1)} & .43 (2)
& \textbf{1.0} & \textbf{.76} & \textbf{.82} \\

\midrule

 &
\textbf{Heuristic} &
Wang et al.
& .40 (10) & .36 (7) & .52 (6) & .30 (5) & .36 (4) & .48 (4) & .27 (4)
& 5.0 & .38 & .41 \\

\cmidrule(l){2-13}

\rowcolor{rowgray}
&  &
DT
& .20 (13) & .20 (10) & .07 (11) & .07 (9) & .20 (7) & .12 (9) & .01 (10)
& 10.0 & .12 & .02 \\

& \textbf{ML (BR)} & RF
& .34 (11) & .44 (6) & .21 (10) & .06 (10) & .08 (10) & .00 (12) & .02 (9)
& 10.0 & .16 & .21 \\

&  & LGBM
& .42 (8) & .52 (4) & .23 (9) & .19 (7) & .27 (5) & .24 (7) & .12 (5)
& 7.0 & .28 & .32 \\

\cmidrule(l){2-13}

\rowcolor{rowgray}
&  &
DT
& .22 (12) & .25 (9) & .07 (11) & .00 (12) & .20 (7) & .28 (6) & .01 (10)
& 10.0 & .15 & .04 \\

& \textbf{ML (CC)} & RF
& .42 (8) & .42 (6) & .23 (9) & .06 (10) & .08 (10) & .00 (12) & .04 (8)
& 9.0 & .18 & .24 \\

&  & LGBM
& .41 (9) & .48 (5) & .23 (9) & .09 (8) & .27 (5) & .27 (6) & .00 (11)
& 8.0 & .25 & .30 \\

\cmidrule(l){2-13}

\rowcolor{rowgray}
\multirow{-2}{*}{\textbf{MCC}} &  &
BERT
& .50 (6) & .35 (7) & .46 (7) & .06 (10) & .04 (11) & .02 (11) & .09 (6)
& 7.0 & .22 & .26 \\

& & RoBERTa
& .57 (4) & .31 (8) & .63 (5) & .33 (4) & .24 (6) & .09 (10) & .00 (11)
& 6.0 & .31 & .41 \\

& \multirow{-2}{*}{\textbf{DL}} & CodeBERT
& .45 (7) & .44 (6) & .32 (8) & .04 (11) & .13 (8) & .17 (8) & .06 (7)
& 8.0 & .23 & .19 \\

&  & GraphCodeBERT
& .55 (5) & .32 (8) & .64 (4) & .26 (6) & .11 (9) & .41 (5) & $-.02$ (12)
& 6.0 & .32 & .41 \\

\cmidrule(l){2-13}

\rowcolor{rowgray}
&  &
Gemini
& .65 (3) & .64 (2) & .75 (2) & .72 (2) & .57 (2) & .75 (2) & .32 (3)
& 2.0 & .63 & .69 \\

& \textbf{LLM (few-shot)} & GPT-4o
& .76 (2) & .60 (3) & .66 (3) & .66 (3) & .54 (3) & .74 (3) & \textbf{.52 (1)}
& 3.0 & .64 & .67 \\

 &  & DeepSeek
& \textbf{.77 (1)} & \textbf{.70 (1)} & \textbf{.80 (1)} & \textbf{.77 (1)} & \textbf{.73 (1)} & \textbf{.87 (1)} & .47 (2)
& \textbf{1.0} & \textbf{.73} & \textbf{.78} \\

\bottomrule

\end{tabular}%
}

\vspace{2pt}

\par\noindent
{\scriptsize
\textit{Results are reported as Value (Rank), where Rank is the Scott-Knott ESD rank among the 14 models of the metric, lower is better. Median Rank is the median over the seven categories. BR = binary relevance, CC = classifier chains.}
}

\end{table}

\begin{table}[t]
\caption{LLMs versus heuristic, ML and DL baselines for OpenStack.}
\label{tab:rq2-openstack}
\centering

\fontsize{8.5}{10}\selectfont
\setlength{\tabcolsep}{3pt}
\renewcommand{\arraystretch}{0.5}

\adjustbox{max width=\textwidth, max totalheight=0.9\textheight}{%
\begin{tabular}{@{}lll ccccccc ccc@{}}

\toprule

\rowcolor{headerblack}
\multirow{2}{*}{\color{white}\textbf{Metric}} &
\multirow{2}{*}{\color{white}\textbf{Approach}} &
\multirow{2}{*}{\color{white}\textbf{Model}} &
\multicolumn{7}{c}{\color{white}\textbf{Categories}} &
\multirow{2}{*}{\color{white}\textbf{Median Rank}} &
\multirow{2}{*}{\color{white}\textbf{Ma. Avg}} &
\multirow{2}{*}{\color{white}\textbf{Mi. Avg}}
\\[5pt]

\rowcolor{headerblack}
& & &
\color{white}\textbf{bug} &
\color{white}\textbf{resource} &
\color{white}\textbf{test} &
\color{white}\textbf{feature} &
\color{white}\textbf{refactor} &
\color{white}\textbf{merge} &
\color{white}\textbf{deprec.} &
& & \\

\midrule

 &
\textbf{Heuristic} &
Wang et al.
& .75 (7) & .68 (9) & .39 (12) & .59 (4) & .67 (3) & .54 (5) & .25 (4)
& 5.0 & .55 & .59 \\

\cmidrule(l){2-13}

\rowcolor{rowgray}
&  &
DT
& .47 (12) & .55 (10) & .61 (10) & .28 (11) & .11 (9) & .19 (6) & .06 (7)
& 10.0 & .32 & .28 \\

& \textbf{ML (BR)} & RF
& .59 (10) & .81 (3) & .55 (11) & .31 (9) & .37 (7) & \textbf{1.0 (1)} & .08 (6)
& 7.0 & .53 & .54 \\

&  & LGBM
& .62 (9) & .75 (8) & .66 (9) & .35 (8) & .38 (7) & 1.0 (2) & .13 (5)
& 8.0 & .56 & .58 \\

\cmidrule(l){2-13}

\rowcolor{rowgray}
&  &
DT
& .43 (13) & .55 (10) & .61 (10) & .31 (9) & .11 (9) & .08 (7) & .00 (9)
& 9.0 & .30 & .34 \\

& \textbf{ML (CC)} & RF
& .54 (11) & .79 (5) & .67 (8) & .53 (6) & .37 (7) & \textbf{1.0 (1)} & .03 (8)
& 7.0 & .56 & .56 \\

&  & LGBM
& .64 (8) & .77 (6) & .61 (10) & .29 (10) & .38 (7) & \textbf{1.0 (1)} & .13 (5)
& 7.0 & .55 & .57 \\

\cmidrule(l){2-13}

\rowcolor{rowgray}
\multirow{-2}{*}{\textbf{Precision}} &  &
BERT
& .62 (9) & \textbf{.88 (1)} & .81 (6) & .21 (12) & .18 (8) & .00 (8) & .00 (9)
& 8.0 & .39 & .43 \\

& & RoBERTa
& .89 (3) & .85 (2) & .90 (3) & .56 (5) & .58 (3) & \textbf{1.0 (1)} & .00 (9)
& 3.0 & .68 & .79 \\

& \multirow{-2}{*}{\textbf{DL}} & CodeBERT
& .84 (6) & .81 (3) & .93 (2) & .42 (7) & .43 (6) & .80 (3) & .00 (9)
& 6.0 & .60 & .69 \\

&  & GraphCodeBERT
& .86 (5) & .76 (7) & \textbf{.95 (1)} & .63 (3) & .53 (5) & 1.0 (2) & .00 (9)
& 5.0 & .68 & .78 \\

\cmidrule(l){2-13}

\rowcolor{rowgray}
&  &
Gemini
& .87 (4) & .79 (5) & .84 (5) & .79 (2) & .55 (4) & \textbf{1.0 (1)} & .58 (2)
& 4.0 & .77 & .78 \\

& \textbf{LLM (few-shot)} & GPT-4o
& .95 (2) & .80 (4) & .76 (7) & .63 (3) & .70 (2) & .70 (4) & .54 (3)
& 3.0 & .72 & .77 \\

 &  & DeepSeek
& \textbf{.96 (1)} & .85 (2) & .86 (4) & \textbf{.83 (1)} & \textbf{.88 (1)} & .88 (2) & \textbf{.72 (1)}
& \textbf{1.0} & \textbf{.86} & \textbf{.87} \\

\midrule

 &
\textbf{Heuristic} &
Wang et al.
& .74 (3) & .81 (8) & .40 (13) & .35 (8) & .05 (10) & \textbf{1.0 (1)} & .77 (3)
& 8.0 & .59 & .61 \\

\cmidrule(l){2-13}

\rowcolor{rowgray}
&  &
DT
& .66 (5) & .86 (7) & .53 (12) & .29 (9) & \textbf{1.0 (1)} & .57 (3) & \textbf{1.0 (1)}
& 5.0 & .70 & .70 \\

& \textbf{ML (BR)} & RF
& .60 (8) & .86 (7) & .77 (6) & .74 (3) & .41 (9) & .57 (3) & .18 (5)
& 6.0 & .59 & .70 \\

&  & LGBM
& .63 (7) & .91 (2) & .66 (10) & .73 (4) & .44 (8) & .29 (4) & .18 (5)
& 5.0 & .55 & .71 \\

\cmidrule(l){2-13}

\rowcolor{rowgray}
&  &
DT
& .56 (10) & .86 (7) & .53 (12) & .24 (10) & \textbf{1.0 (1)} & .14 (5) & .00 (8)
& 8.0 & .47 & .62 \\

& \textbf{ML (CC)} & RF
& .76 (2) & .87 (6) & .73 (8) & .47 (7) & .41 (9) & .57 (3) & .14 (6)
& 6.0 & .56 & .70 \\

&  & LGBM
& .64 (7) & .91 (3) & .69 (9) & .74 (3) & .44 (8) & .57 (3) & .09 (7)
& 7.0 & .58 & .71 \\

\cmidrule(l){2-13}

\rowcolor{rowgray}
\multirow{-2}{*}{\textbf{Recall}} &  &
BERT
& .69 (4) & .30 (11) & .88 (4) & \textbf{.92 (1)} & .61 (6) & .00 (6) & .00 (8)
& 6.0 & .49 & .58 \\

& & RoBERTa
& .54 (11) & .77 (9) & .76 (7) & .73 (4) & .63 (5) & .71 (2) & .00 (8)
& 7.0 & .59 & .67 \\

& \multirow{-2}{*}{\textbf{DL}} & CodeBERT
& .58 (9) & .67 (10) & .54 (11) & .68 (5) & .63 (5) & .57 (3) & .00 (8)
& 8.0 & .52 & .59 \\

&  & GraphCodeBERT
& .65 (6) & .87 (6) & .83 (5) & .62 (6) & .46 (7) & .29 (4) & .00 (8)
& 6.0 & .53 & .71 \\

\cmidrule(l){2-13}

\rowcolor{rowgray}
&  &
Gemini
& \textbf{.95 (1)} & \textbf{.96 (1)} & \textbf{.99 (1)} & .85 (2) & .88 (2) & \textbf{1.0 (1)} & .95 (2)
& \textbf{1.0} & \textbf{.94} & \textbf{.94} \\

& \textbf{LLM (few-shot)} & GPT-4o
& .76 (2) & .90 (5) & .95 (2) & \textbf{.92 (1)} & .73 (3) & \textbf{1.0 (1)} & .95 (2)
& 2.0 & .89 & .87 \\

 &  & DeepSeek
& .76 (2) & .90 (4) & .89 (3) & .68 (5) & .71 (4) & \textbf{1.0 (1)} & .59 (4)
& 4.0 & .79 & .81 \\

\midrule

 &
\textbf{Heuristic} &
Wang et al.
& .74 (3) & .74 (7) & .40 (11) & .44 (7) & .09 (10) & .70 (4) & .38 (4)
& 7.0 & .50 & .60 \\

\cmidrule(l){2-13}

\rowcolor{rowgray}
&  &
DT
& .55 (10) & .67 (9) & .57 (10) & .28 (10) & .20 (9) & .29 (7) & .11 (6)
& 9.0 & .38 & .39 \\

& \textbf{ML (BR)} & RF
& .59 (9) & .83 (4) & .64 (9) & .44 (7) & .39 (7) & .73 (4) & .11 (6)
& 7.0 & .53 & .61 \\

&  & LGBM
& .63 (8) & .82 (5) & .66 (8) & .47 (6) & .40 (7) & .44 (6) & .15 (5)
& 6.0 & .51 & .64 \\

\cmidrule(l){2-13}

\rowcolor{rowgray}
&  &
DT
& .49 (11) & .67 (9) & .57 (10) & .27 (10) & .20 (9) & .10 (8) & .00 (8)
& 9.0 & .33 & .44 \\

& \textbf{ML (CC)} & RF
& .63 (8) & .82 (5) & .70 (6) & .50 (5) & .39 (7) & .73 (4) & .05 (7)
& 6.0 & .55 & .62 \\

&  & LGBM
& .64 (7) & .84 (4) & .65 (9) & .42 (8) & .40 (7) & .73 (4) & .11 (6)
& 7.0 & .54 & .63 \\

\cmidrule(l){2-13}

\rowcolor{rowgray}
\multirow{-2}{*}{\textbf{F1}} &  &
BERT
& .66 (6) & .45 (10) & .84 (4) & .34 (9) & .28 (8) & .00 (9) & .00 (8)
& 8.0 & .37 & .49 \\

& & RoBERTa
& .67 (5) & .81 (6) & .82 (5) & .64 (3) & .60 (4) & .83 (3) & .00 (8)
& 5.0 & .63 & .72 \\

& \multirow{-2}{*}{\textbf{DL}} & CodeBERT
& .69 (4) & .73 (8) & .68 (7) & .52 (4) & .51 (5) & .67 (5) & .00 (8)
& 5.0 & .54 & .64 \\

&  & GraphCodeBERT
& .74 (3) & .81 (6) & .89 (2) & .63 (3) & .49 (6) & .44 (6) & .00 (8)
& 6.0 & .57 & .74 \\

\cmidrule(l){2-13}

\rowcolor{rowgray}
&  &
Gemini
& \textbf{.91 (1)} & .87 (2) & \textbf{.91 (1)} & \textbf{.82 (1)} & .67 (3) & \textbf{1.0 (1)} & \textbf{.72 (1)}
& \textbf{1.0} & \textbf{.84} & \textbf{.86} \\

& \textbf{LLM (few-shot)} & GPT-4o
& .84 (2) & .85 (3) & .84 (4) & .75 (2) & .71 (2) & .82 (3) & .69 (2)
& 2.0 & .79 & .81 \\

 &  & DeepSeek
& .85 (2) & \textbf{.88 (1)} & .88 (3) & .75 (2) & \textbf{.78 (1)} & .93 (2) & .65 (3)
& 2.0 & .82 & .84 \\

\midrule

 &
\textbf{Heuristic} &
Wang et al.
& .61 (5) & .45 (9) & .18 (12) & .37 (5) & .16 (8) & .73 (4) & .39 (4)
& 5.0 & .41 & .49 \\

\cmidrule(l){2-13}

\rowcolor{rowgray}
&  &
DT
& .25 (12) & .19 (11) & .43 (11) & .12 (11) & .00 (9) & .31 (7) & .04 (7)
& 11.0 & .19 & .17 \\

& \textbf{ML (BR)} & RF
& .37 (11) & .66 (4) & .50 (10) & .31 (7) & .31 (6) & .75 (4) & .04 (7)
& 7.0 & .42 & .49 \\

&  & LGBM
& .42 (9) & .63 (6) & .54 (8) & .35 (6) & .33 (6) & .53 (6) & .09 (5)
& 6.0 & .41 & .53 \\

\cmidrule(l){2-13}

\rowcolor{rowgray}
&  &
DT
& .15 (13) & .19 (11) & .43 (11) & .14 (10) & .00 (9) & .08 (8) & $-.06$ (10)
& 10.0 & .13 & .25 \\

& \textbf{ML (CC)} & RF
& .39 (10) & .64 (5) & .59 (7) & .40 (4) & .31 (6) & .75 (4) & $-.06$ (10)
& 6.0 & .43 & .51 \\

&  & LGBM
& .44 (8) & .65 (4) & .51 (9) & .27 (8) & .33 (6) & .75 (4) & .06 (6)
& 6.0 & .43 & .52 \\

\cmidrule(l){2-13}

\rowcolor{rowgray}
\multirow{-2}{*}{\textbf{MCC}} &  &
BERT
& .46 (7) & .35 (10) & .79 (4) & .17 (9) & .17 (7) & .00 (9) & $-.01$ (9)
& 9.0 & .27 & .34 \\

& & RoBERTa
& .59 (6) & .64 (5) & .77 (5) & .55 (3) & .55 (4) & .84 (3) & .00 (8)
& 5.0 & .56 & .66 \\

& \multirow{-2}{*}{\textbf{DL}} & CodeBERT
& .58 (6) & .52 (8) & .64 (6) & .40 (4) & .45 (5) & .67 (5) & .00 (8)
& 6.0 & .47 & .56 \\

&  & GraphCodeBERT
& .64 (4) & .61 (7) & .85 (2) & .55 (3) & .44 (5) & .53 (6) & .00 (8)
& 5.0 & .52 & .68 \\

\cmidrule(l){2-13}

\rowcolor{rowgray}
&  &
Gemini
& \textbf{.85 (1)} & .73 (2) & \textbf{.88 (1)} & \textbf{.78 (1)} & .65 (3) & \textbf{1.0 (1)} & \textbf{.73 (1)}
& \textbf{1.0} & \textbf{.80} & \textbf{.82} \\

& \textbf{LLM (few-shot)} & GPT-4o
& .78 (3) & .68 (3) & .79 (4) & .70 (2) & .68 (2) & .83 (3) & .70 (2)
& 3.0 & .74 & .76 \\

 &  & DeepSeek
& .79 (2) & \textbf{.75 (1)} & .83 (3) & .71 (2) & \textbf{.77 (1)} & .93 (2) & .63 (3)
& 2.0 & .77 & .80 \\

\bottomrule

\end{tabular}%
}

\vspace{2pt}

\end{table}

\begin{table}[t]
\caption{LLMs versus heuristic, ML and DL baselines for Qt.}
\label{tab:rq2-qt}
\centering

\fontsize{8.5}{10}\selectfont
\setlength{\tabcolsep}{3pt}
\renewcommand{\arraystretch}{0.5}

\adjustbox{max width=\textwidth, max totalheight=0.9\textheight}{%
\begin{tabular}{@{}lll ccccccc ccc@{}}

\toprule

\rowcolor{headerblack}
\multirow{2}{*}{\color{white}\textbf{Metric}} &
\multirow{2}{*}{\color{white}\textbf{Approach}} &
\multirow{2}{*}{\color{white}\textbf{Model}} &
\multicolumn{7}{c}{\color{white}\textbf{Categories}} &
\multirow{2}{*}{\color{white}\textbf{Median Rank}} &
\multirow{2}{*}{\color{white}\textbf{Ma. Avg}} &
\multirow{2}{*}{\color{white}\textbf{Mi. Avg}}
\\[5pt]

\rowcolor{headerblack}
& & &
\color{white}\textbf{bug} &
\color{white}\textbf{resource} &
\color{white}\textbf{test} &
\color{white}\textbf{feature} &
\color{white}\textbf{refactor} &
\color{white}\textbf{merge} &
\color{white}\textbf{deprec.} &
& & \\

\midrule

 &
\textbf{Heuristic} &
Wang et al.
& .60 (11) & .52 (12) & .72 (6) & .30 (9) & .42 (8) & .00 (5) & .20 (5)
& 8.0 & .39 & .51 \\

\cmidrule(l){2-13}

\rowcolor{rowgray}
&  &
DT
& .47 (12) & .68 (10) & .27 (9) & .19 (12) & .26 (9) & .00 (5) & .03 (7)
& 9.0 & .27 & .26 \\

& \textbf{ML (BR)} & RF
& .62 (10) & .64 (11) & .17 (10) & .33 (8) & .47 (7) & .00 (5) & .02 (7)
& 8.0 & .32 & .53 \\

&  & LGBM
& .68 (7) & .82 (6) & .57 (7) & .33 (8) & .59 (4) & .00 (5) & .25 (4)
& 6.0 & .46 & .61 \\

\cmidrule(l){2-13}

\rowcolor{rowgray}
&  &
DT
& .48 (12) & .68 (10) & .27 (9) & .23 (11) & .26 (9) & .00 (5) & .03 (7)
& 9.0 & .28 & .26 \\

& \textbf{ML (CC)} & RF
& .61 (11) & .70 (9) & .29 (9) & .35 (7) & .47 (7) & .00 (5) & .02 (7)
& 7.0 & .35 & .46 \\

&  & LGBM
& .63 (9) & .83 (5) & .53 (8) & .28 (10) & .59 (4) & .00 (5) & 1.0 (2)
& 5.0 & .55 & .59 \\

\cmidrule(l){2-13}

\rowcolor{rowgray}
\multirow{-2}{*}{\textbf{Precision}} &  &
BERT
& .66 (8) & .78 (8) & .88 (4) & .38 (6) & .43 (8) & .00 (5) & .00 (8)
& 8.0 & .45 & .61 \\

& & RoBERTa
& .70 (6) & .80 (7) & .92 (3) & .40 (5) & .65 (2) & .00 (5) & .16 (6)
& 5.0 & .52 & .59 \\

& \multirow{-2}{*}{\textbf{DL}} & CodeBERT
& .71 (5) & .79 (8) & .79 (5) & .37 (6) & .54 (5) & .33 (3) & .00 (8)
& 5.0 & .50 & .64 \\

&  & GraphCodeBERT
& .78 (3) & .90 (4) & .92 (3) & .49 (4) & .51 (6) & .50 (2) & \textbf{.75 (1)}
& 3.0 & .69 & .70 \\

\cmidrule(l){2-13}

\rowcolor{rowgray}
&  &
Gemini
& .74 (4) & .95 (2) & .95 (2) & .75 (2) & .63 (3) & .05 (4) & .67 (2)
& 2.0 & .68 & .75 \\

& \textbf{LLM (few-shot)} & GPT-4o
& \textbf{.97 (1)} & \textbf{.96 (1)} & .92 (3) & .60 (3) & .65 (2) & .33 (3) & .56 (3)
& 3.0 & .71 & .80 \\

 &  & DeepSeek
& .88 (2) & .92 (3) & \textbf{.97 (1)} & \textbf{.85 (1)} & \textbf{.77 (1)} & \textbf{1.0 (1)} & .67 (2)
& \textbf{1.0} & \textbf{.86} & \textbf{.87} \\

\midrule

 &
\textbf{Heuristic} &
Wang et al.
& .78 (6) & .45 (12) & .54 (6) & .28 (11) & .12 (10) & .00 (2) & .85 (3)
& 6.0 & .43 & .51 \\

\cmidrule(l){2-13}

\rowcolor{rowgray}
&  &
DT
& .78 (7) & .66 (8) & .46 (7) & .43 (7) & .30 (9) & .00 (2) & \textbf{1.0 (1)}
& 7.0 & .52 & .59 \\

& \textbf{ML (BR)} & RF
& .81 (5) & .80 (5) & .01 (11) & .09 (13) & .50 (8) & .00 (2) & .08 (8)
& 8.0 & .33 & .53 \\

&  & LGBM
& .46 (13) & .69 (7) & .32 (9) & .41 (8) & .50 (8) & .00 (2) & .08 (8)
& 8.0 & .35 & .48 \\

\cmidrule(l){2-13}

\rowcolor{rowgray}
&  &
DT
& .63 (11) & .66 (8) & .46 (7) & .50 (6) & .30 (9) & .00 (2) & \textbf{1.0 (1)}
& 7.0 & .51 & .55 \\

& \textbf{ML (CC)} & RF
& .69 (10) & .81 (4) & .03 (10) & .19 (12) & .50 (8) & .00 (2) & .23 (7)
& 8.0 & .35 & .52 \\

&  & LGBM
& .61 (12) & .69 (7) & .45 (8) & .34 (10) & .50 (8) & .00 (2) & .08 (8)
& 8.0 & .38 & .54 \\

\cmidrule(l){2-13}

\rowcolor{rowgray}
\multirow{-2}{*}{\textbf{Recall}} &  &
BERT
& .87 (3) & .53 (10) & .65 (4) & .41 (8) & .62 (6) & .00 (2) & .00 (9)
& 6.0 & .44 & .64 \\

& & RoBERTa
& .90 (2) & .61 (9) & .65 (4) & .69 (2) & .55 (7) & .00 (2) & .92 (2)
& 2.0 & .62 & .72 \\

& \multirow{-2}{*}{\textbf{DL}} & CodeBERT
& .72 (8) & .71 (6) & .59 (5) & .38 (9) & .64 (5) & \textbf{1.0 (1)} & .00 (9)
& 6.0 & .58 & .63 \\

&  & GraphCodeBERT
& .81 (5) & .52 (11) & .65 (4) & .60 (4) & .79 (4) & \textbf{1.0 (1)} & .46 (5)
& 4.0 & .69 & .69 \\

\cmidrule(l){2-13}

\rowcolor{rowgray}
&  &
Gemini
& \textbf{.94 (1)} & \textbf{.87 (1)} & .86 (3) & .67 (3) & \textbf{.95 (1)} & \textbf{1.0 (1)} & .31 (6)
& \textbf{1.0} & .80 & \textbf{.87} \\

& \textbf{LLM (few-shot)} & GPT-4o
& .70 (9) & .81 (3) & \textbf{.97 (1)} & \textbf{.88 (1)} & .94 (2) & \textbf{1.0 (1)} & .77 (4)
& 2.0 & \textbf{.87} & .83 \\

 &  & DeepSeek
& .82 (4) & .83 (2) & .87 (2) & .57 (5) & .82 (3) & \textbf{1.0 (1)} & .31 (6)
& 3.0 & .75 & .79 \\

\midrule

 &
\textbf{Heuristic} &
Wang et al.
& .68 (9) & .48 (10) & .61 (7) & .29 (9) & .19 (10) & .00 (5) & .32 (4)
& 9.0 & .37 & .51 \\

\cmidrule(l){2-13}

\rowcolor{rowgray}
&  &
DT
& .59 (12) & .67 (7) & .34 (10) & .26 (10) & .28 (9) & .00 (5) & .07 (8)
& 9.0 & .31 & .37 \\

& \textbf{ML (BR)} & RF
& .70 (8) & .71 (5) & .03 (12) & .14 (12) & .48 (8) & .00 (5) & .04 (10)
& 8.0 & .30 & .53 \\

&  & LGBM
& .55 (13) & .75 (4) & .41 (9) & .37 (6) & .54 (6) & .00 (5) & .12 (7)
& 6.0 & .39 & .54 \\

\cmidrule(l){2-13}

\rowcolor{rowgray}
&  &
DT
& .54 (13) & .67 (7) & .34 (10) & .32 (7) & .28 (9) & .00 (5) & .07 (8)
& 8.0 & .32 & .35 \\

& \textbf{ML (CC)} & RF
& .65 (10) & .75 (4) & .05 (11) & .25 (11) & .48 (8) & .00 (5) & .04 (9)
& 9.0 & .32 & .49 \\

&  & LGBM
& .62 (11) & .75 (4) & .49 (8) & .31 (8) & .54 (6) & .00 (5) & .14 (6)
& 6.0 & .41 & .57 \\

\cmidrule(l){2-13}

\rowcolor{rowgray}
\multirow{-2}{*}{\textbf{F1}} &  &
BERT
& .75 (6) & .63 (9) & .75 (5) & .39 (5) & .51 (7) & .00 (5) & .00 (11)
& 6.0 & .43 & .63 \\

& & RoBERTa
& .79 (5) & .69 (6) & .76 (4) & .51 (4) & .59 (5) & .00 (5) & .28 (5)
& 5.0 & .52 & .65 \\

& \multirow{-2}{*}{\textbf{DL}} & CodeBERT
& .71 (7) & .75 (4) & .68 (6) & .37 (6) & .59 (5) & .50 (3) & .00 (11)
& 6.0 & .51 & .63 \\

&  & GraphCodeBERT
& .79 (4) & .66 (8) & .76 (4) & .54 (3) & .62 (4) & .67 (2) & .57 (2)
& 4.0 & .66 & .69 \\

\cmidrule(l){2-13}

\rowcolor{rowgray}
&  &
Gemini
& .82 (2) & \textbf{.91 (1)} & .90 (3) & \textbf{.71 (1)} & .76 (3) & .10 (4) & .42 (3)
& 3.0 & .66 & .80 \\

& \textbf{LLM (few-shot)} & GPT-4o
& .81 (3) & .88 (2) & \textbf{.95 (1)} & \textbf{.71 (1)} & .77 (2) & .50 (3) & \textbf{.65 (1)}
& \textbf{2.0} & .75 & .82 \\

 &  & DeepSeek
& \textbf{.85 (1)} & .87 (3) & .92 (2) & .68 (2) & \textbf{.80 (1)} & \textbf{1.0 (1)} & .42 (3)
& \textbf{2.0} & \textbf{.79} & \textbf{.83} \\

\midrule

 &
\textbf{Heuristic} &
Wang et al.
& .41 (9) & .30 (10) & .55 (7) & .16 (6) & .13 (9) & .00 (5) & .37 (4)
& 7.0 & .27 & .39 \\

\cmidrule(l){2-13}

\rowcolor{rowgray}
&  &
DT
& .16 (12) & .54 (9) & .15 (10) & .08 (8) & .06 (10) & .00 (5) & .00 (8)
& 9.0 & .14 & .17 \\

& \textbf{ML (BR)} & RF
& .45 (8) & .58 (8) & $-.01$ (12) & .10 (7) & .34 (8) & .00 (5) & $-.02$ (9)
& 8.0 & .21 & .43 \\

&  & LGBM
& .33 (11) & .66 (4) & .34 (9) & .24 (5) & .43 (6) & .00 (5) & .12 (7)
& 6.0 & .30 & .45 \\

\cmidrule(l){2-13}

\rowcolor{rowgray}
&  &
DT
& .13 (13) & .54 (9) & .15 (10) & .15 (6) & .06 (10) & .00 (5) & .00 (8)
& 9.0 & .15 & .16 \\

& \textbf{ML (CC)} & RF
& .37 (10) & .64 (6) & .03 (11) & .17 (6) & .34 (8) & .00 (5) & $-.04$ (10)
& 8.0 & .22 & .36 \\

&  & LGBM
& .36 (10) & .67 (4) & .38 (8) & .17 (6) & .43 (6) & .00 (5) & .27 (6)
& 6.0 & .33 & .47 \\

\cmidrule(l){2-13}

\rowcolor{rowgray}
\multirow{-2}{*}{\textbf{MCC}} &  &
BERT
& .55 (6) & .54 (9) & .71 (5) & .28 (4) & .36 (7) & .00 (5) & $-.01$ (8)
& 6.0 & .35 & .54 \\

& & RoBERTa
& .61 (5) & .60 (7) & .73 (4) & .41 (3) & .50 (4) & $-.01$ (6) & .35 (5)
& 5.0 & .46 & .56 \\

& \multirow{-2}{*}{\textbf{DL}} & CodeBERT
& .51 (7) & .65 (5) & .63 (6) & .26 (5) & .47 (5) & .58 (3) & $-.03$ (9)
& 5.0 & .44 & .55 \\

&  & GraphCodeBERT
& .64 (4) & .61 (7) & .73 (4) & .45 (2) & .51 (4) & .71 (2) & .58 (2)
& 4.0 & .60 & .62 \\

\cmidrule(l){2-13}

\rowcolor{rowgray}
&  &
Gemini
& .69 (3) & \textbf{.88 (1)} & .88 (3) & \textbf{.66 (1)} & .70 (3) & .22 (4) & .44 (3)
& 3.0 & .64 & .76 \\

& \textbf{LLM (few-shot)} & GPT-4o
& .73 (2) & .84 (2) & \textbf{.93 (1)} & \textbf{.67 (1)} & .71 (2) & .58 (3) & \textbf{.64 (1)}
& 2.0 & .73 & .77 \\

 &  & DeepSeek
& \textbf{.75 (1)} & .83 (3) & .90 (2) & \textbf{.65 (1)} & \textbf{.74 (1)} & \textbf{1.0 (1)} & .44 (3)
& \textbf{1.0} & \textbf{.76} & \textbf{.79} \\

\bottomrule

\end{tabular}%
}

\vspace{2pt}

\end{table}

\textbf{Finding \#5: The three LLMs outperform the heuristic and all ML classifiers, with medium to large effect sizes.} DeepSeek reaches a macro-F1 of 0.80, and Gemini and GPT-4o 0.76, against 0.47 for the heuristic and at most 0.43 for the ML classifiers (LGBM). All 21 comparisons between an LLM and a traditional approach are statistically significant. For Gemini and GPT-4o, the effect size is medium against the heuristic and LGBM, and large against DT and, for Gemini, RF; for DeepSeek, it is large against all of them. At the change level, DeepSeek improves on the heuristic for 60\% of the changes and does worse for 10\%, and Gemini for 59\% and 11\%.

\textbf{Finding \#6: Among the traditional approaches, the untrained heuristic is as effective as the best ML classifier, and classifier chains do not improve on binary relevance.}The heuristic shares the third Scott-Knott group with LGBM, and its macro-F1 is slightly higher (0.47 versus 0.43). For every classifier, BR and CC reach a similar macro-F1 (within 0.02). DT is the weakest approach: it assigns about three labels per change, twice the true average of 1.35, and gives a label set that is at least half correct for only 13\%--16\% of the changes. Both the heuristic and LGBM-BR leave some changes without any label (6\% and 11\%), whereas the LLMs always return at least one intent.

\textbf{Finding \#7: The three LLMs outperform all fine-tuned encoders, including the code-domain ones.} The strongest baseline is GraphCodeBERT (macro-F1 0.56), followed by RoBERTa (0.50); both form the second Scott-Knott group. DeepSeek, Gemini and GPT-4o exceed GraphCodeBERT by 0.24 (95\% CI $[0.20, 0.27]$), 0.21 ($[0.17, 0.24]$) and 0.20 ($[0.17, 0.24]$) macro-F1, respectively. The differences with all four encoders are statistically significant. For Gemini and GPT-4o, the effect size is small against GraphCodeBERT and RoBERTa, and medium against CodeBERT and BERT; for DeepSeek, it is small against GraphCodeBERT, medium against RoBERTa and CodeBERT, and large against BERT. Among the encoders, the code-domain GraphCodeBERT achieves the highest performance, but CodeBERT remains below the general-purpose RoBERTa.

\textbf{Finding \#8: The advantage of the LLMs holds in every project, although its size varies and the strongest baseline differs by project.} The strongest baseline is the heuristic for Android, RoBERTa for OpenStack, and GraphCodeBERT for Qt. Against each of them, all three LLMs perform significantly better at the change level. The effect size is large for DeepSeek and medium for Gemini and GPT-4o on Android, small on Qt and for DeepSeek and Gemini on OpenStack, and negligible for GPT-4o against RoBERTa on OpenStack. On Qt, Gemini and GraphCodeBERT reach the same macro-F1 (0.66), while DeepSeek reaches 0.79. This is due to merge, which has a single positive change in Qt: on per-change Jaccard, Gemini remains clearly ahead (0.77 versus 0.63).

\begin{tcolorbox}[colback=gray!10, colframe=gray!80!black, title=RQ2 Summary]DeepSeek, Gemini and GPT-4o outperform the heuristic, all ML classifiers, and all fine-tuned encoders, with a macro-F1 of 0.76--0.80 against 0.56 for the strongest baseline (GraphCodeBERT). The untrained heuristic is as effective as the best ML classifier. The advantage of the LLMs holds in all three projects.
\end{tcolorbox}

\subsection{RQ3 Results: Change Characteristics and LLM Performance}

We built one instance space per prompting setting. Equations~\ref{eq:proj-zero} and~\ref{eq:proj-few} show how each space is built: they list the ten features that ISA selected and the weight of each feature on the two axes, $z_1$ and $z_2$.

\begin{small}
\begin{equation}
\vec{z}_{\mathrm{zero}} = \left[\begin{array}{c} z_1 \\ z_2 \end{array}\right] = \left[\begin{array}{rr}
-0.2890 & -0.0193 \\
-0.1605 & 0.1840 \\
-0.2300 & 0.2687 \\
0.0226 & -0.1656 \\
-0.4096 & -0.3415 \\
0.4066 & 0.3616 \\
-0.4164 & -0.1194 \\
-0.1047 & 0.5202 \\
-0.1831 & -0.1797 \\
0.3427 & -0.2109
\end{array}\right]^{T}
\left[\begin{array}{l}
\texttt{deletion} \\
\texttt{total\_added\_lines} \\
\texttt{source} \\
\texttt{other} \\
\texttt{redo} \\
\texttt{undorate} \\
\texttt{title\_length} \\
\texttt{description\_length} \\
\texttt{TokenDensity} \\
\texttt{LexicalDiversity}
\end{array}\right]
\label{eq:proj-zero}
\end{equation}
\end{small}
\begin{small}
\begin{equation}
\vec{z}_{\mathrm{few}} = \left[\begin{array}{c} z_1 \\ z_2 \end{array}\right] = \left[\begin{array}{rr}
0.1599 & 0.4353 \\
-0.0030 & 0.2077 \\
0.2723 & 0.1130 \\
-0.0882 & 0.2379 \\
0.3335 & -0.1682 \\
-0.3646 & 0.1562 \\
0.1737 & 0.3862 \\
0.2210 & -0.0496 \\
0.1840 & -0.0457 \\
-0.2336 & 0.1411
\end{array}\right]^{T}
\left[\begin{array}{l}
\texttt{total\_added\_lines} \\
\texttt{avg\_method} \\
\texttt{other} \\
\texttt{changed\_file\_90} \\
\texttt{redo} \\
\texttt{undorate} \\
\texttt{entropy} \\
\texttt{title\_length} \\
\texttt{TokenDensity} \\
\texttt{NumClauses}
\end{array}\right]
\label{eq:proj-few}
\end{equation}
\end{small}

\begin{figure*}[!htbp]
\centering
\begin{subfigure}[b]{0.31\textwidth}\centering\includegraphics[width=\linewidth]{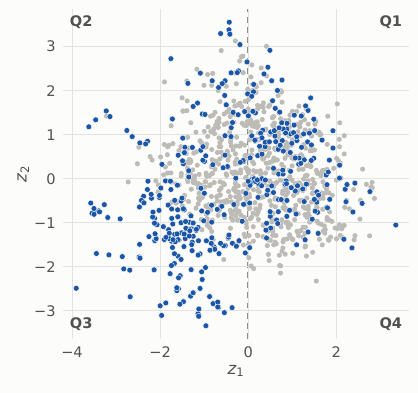}\caption{Android}\end{subfigure}
\hfill
\begin{subfigure}[b]{0.31\textwidth}\centering\includegraphics[width=\linewidth]{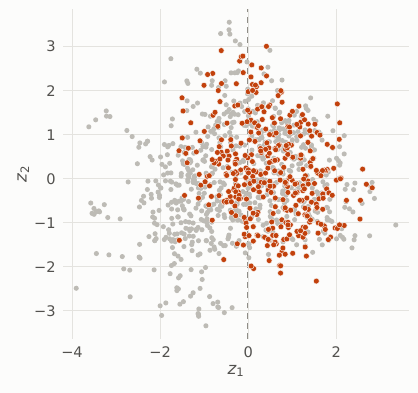}\caption{OpenStack}\end{subfigure}
\hfill
\begin{subfigure}[b]{0.31\textwidth}\centering\includegraphics[width=\linewidth]{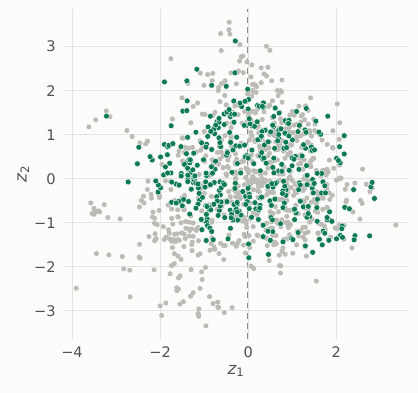}\caption{Qt}\end{subfigure}
\caption{Changes of each project in the zero-shot instance space, the dashed lines divide the space into quadrants Q1--Q4.}
\label{fig:rq3-sources-zero}
\end{figure*}

\begin{figure*}[!htbp]
\centering
\begin{subfigure}[b]{0.31\textwidth}\centering\includegraphics[width=\linewidth]{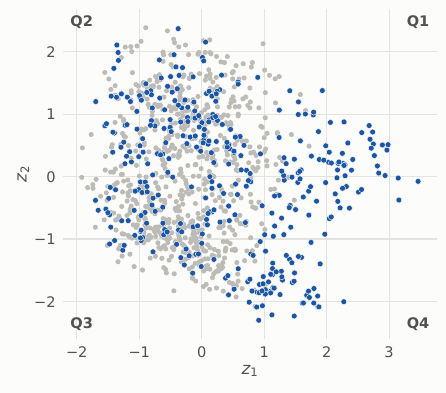}\caption{Android}\end{subfigure}
\hfill
\begin{subfigure}[b]{0.31\textwidth}\centering\includegraphics[width=\linewidth]{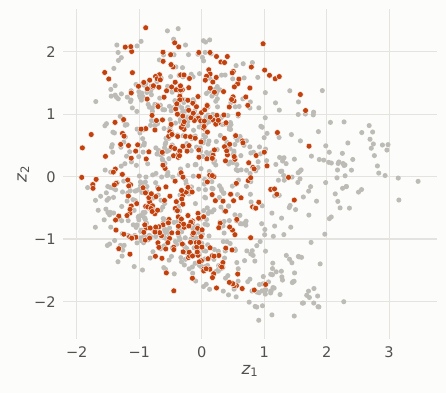}\caption{OpenStack}\end{subfigure}
\hfill
\begin{subfigure}[b]{0.31\textwidth}\centering\includegraphics[width=\linewidth]{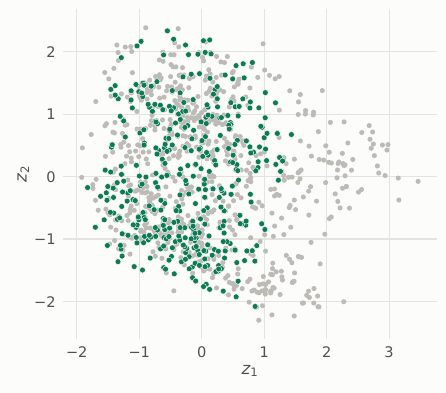}\caption{Qt}\end{subfigure}
\caption{Changes of each project in the few-shot instance space; the dashed lines divide the space into quadrants Q1--Q4.}
\label{fig:rq3-sources-few}
\end{figure*}

\begin{figure*}[!htbp]
\centering
\begin{subfigure}[b]{0.235\textwidth}\centering\includegraphics[width=\linewidth]{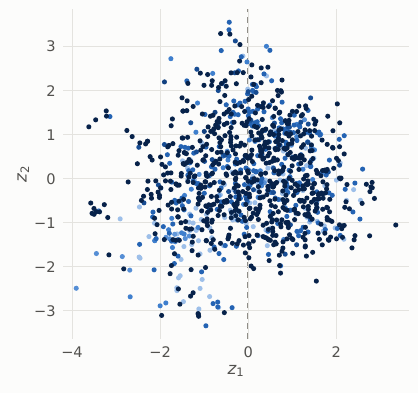}\caption{GPT-4o}\end{subfigure}
\hfill
\begin{subfigure}[b]{0.235\textwidth}\centering\includegraphics[width=\linewidth]{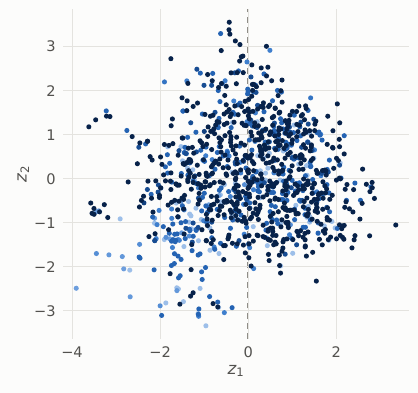}\caption{Gemini}\end{subfigure}
\hfill
\begin{subfigure}[b]{0.235\textwidth}\centering\includegraphics[width=\linewidth]{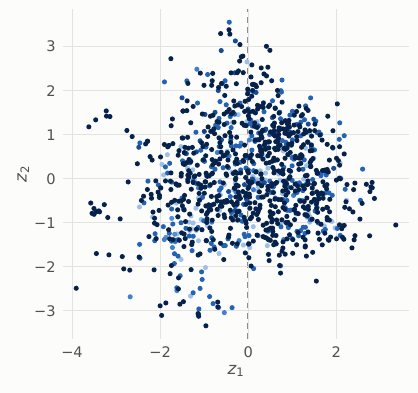}\caption{DeepSeek}\end{subfigure}
\hfill
\begin{subfigure}[b]{0.235\textwidth}\centering\includegraphics[width=\linewidth]{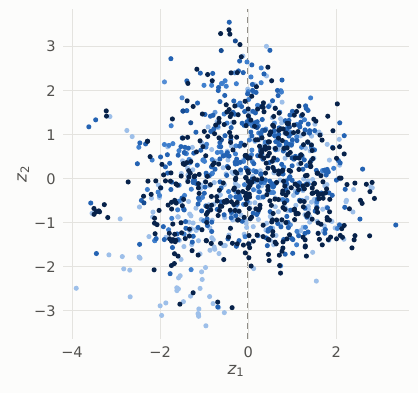}\caption{Qwen}\end{subfigure}
\\[4pt]
\begin{subfigure}[b]{0.235\textwidth}\centering\includegraphics[width=\linewidth]{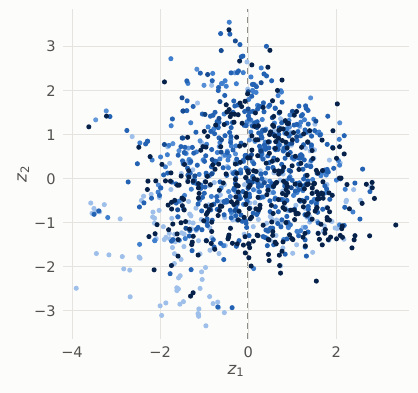}\caption{Gemma}\end{subfigure}
\hfill
\begin{subfigure}[b]{0.235\textwidth}\centering\includegraphics[width=\linewidth]{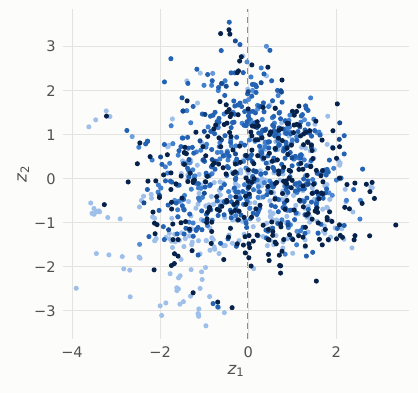}\caption{Llama}\end{subfigure}
\hfill
\begin{subfigure}[b]{0.235\textwidth}\centering\includegraphics[width=\linewidth]{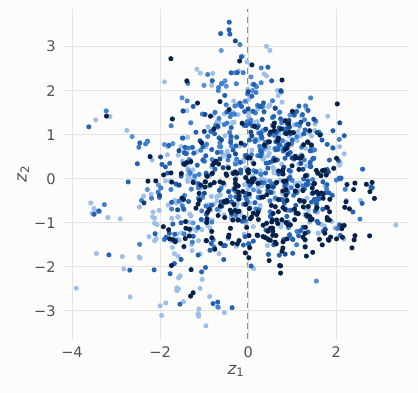}\caption{Mixtral}\end{subfigure}
\hfill
\begin{subfigure}[b]{0.235\textwidth}\centering\includegraphics[width=\linewidth]{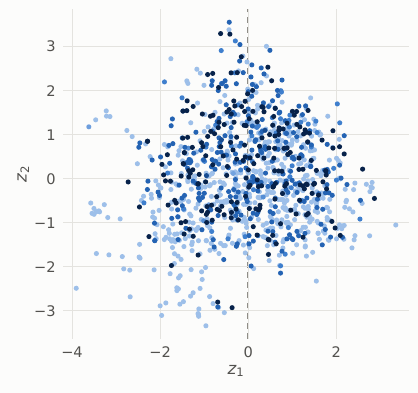}\caption{CodeLlama}\end{subfigure}
\\[4pt]
\includegraphics[width=0.45\textwidth]{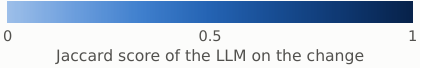}
\caption{Per-change Jaccard score of each LLM in the zero-shot instance space.}
\label{fig:llm-dist-zero}
\end{figure*}

\begin{figure*}[!htbp]
\centering
\begin{subfigure}[b]{0.235\textwidth}\centering\includegraphics[width=\linewidth]{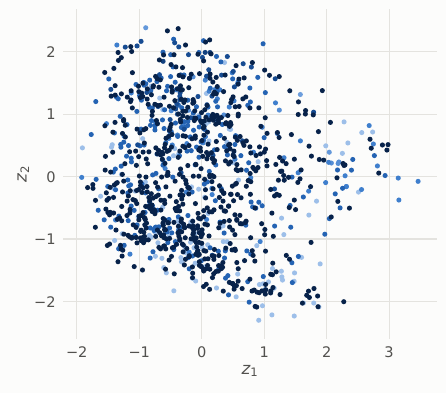}\caption{GPT-4o}\end{subfigure}
\hfill
\begin{subfigure}[b]{0.235\textwidth}\centering\includegraphics[width=\linewidth]{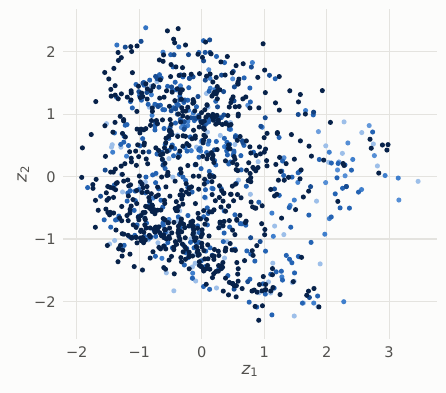}\caption{Gemini}\end{subfigure}
\hfill
\begin{subfigure}[b]{0.235\textwidth}\centering\includegraphics[width=\linewidth]{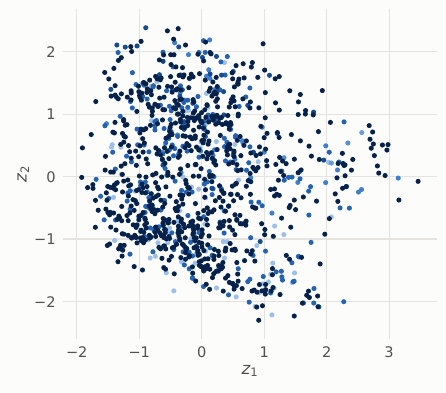}\caption{DeepSeek}\end{subfigure}
\hfill
\begin{subfigure}[b]{0.235\textwidth}\centering\includegraphics[width=\linewidth]{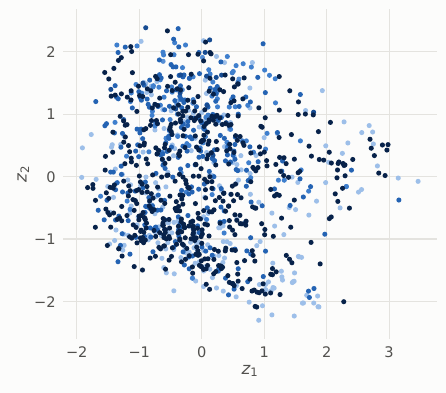}\caption{Qwen}\end{subfigure}
\\[4pt]
\begin{subfigure}[b]{0.235\textwidth}\centering\includegraphics[width=\linewidth]{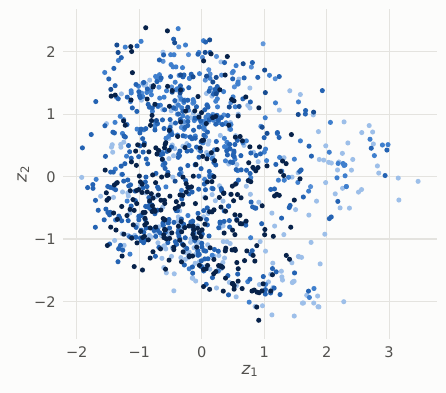}\caption{Gemma}\end{subfigure}
\hfill
\begin{subfigure}[b]{0.235\textwidth}\centering\includegraphics[width=\linewidth]{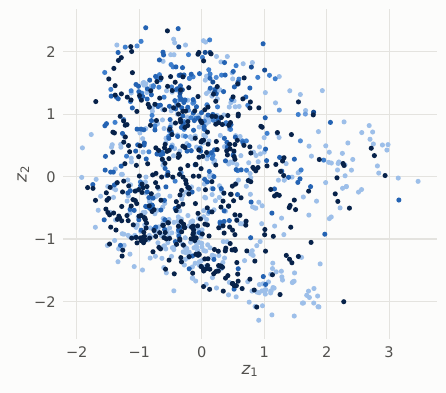}\caption{Llama}\end{subfigure}
\hfill
\begin{subfigure}[b]{0.235\textwidth}\centering\includegraphics[width=\linewidth]{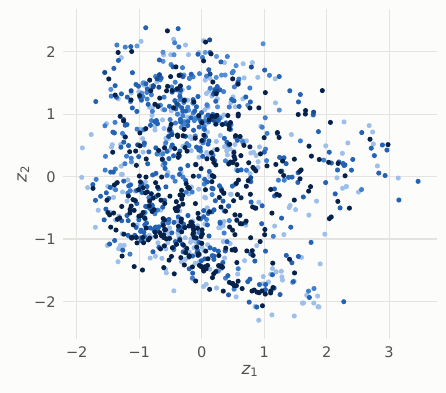}\caption{Mixtral}\end{subfigure}
\hfill
\begin{subfigure}[b]{0.235\textwidth}\centering\includegraphics[width=\linewidth]{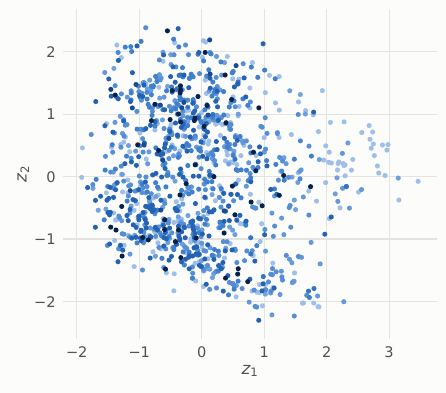}\caption{CodeLlama}\end{subfigure}
\\[4pt]
\includegraphics[width=0.45\textwidth]{legend_perf.pdf}
\caption{Per-change Jaccard score of each LLM in the few-shot instance space.}
\label{fig:llm-dist-few}
\end{figure*}

Figures~\ref{fig:rq3-sources-zero} and~\ref{fig:rq3-sources-few} show where the changes of each project lie in the two spaces, and Figures~\ref{fig:llm-dist-zero} and~\ref{fig:llm-dist-few} show the Jaccard score of each LLM on each change. The weights in the equations tell what each axis represents. In the zero-shot space, a change is placed high on $z_2$ mainly when it has a long description (weight 0.52) and an owner with a high share of high-effort changes (0.36), and low when its owner has many previous changes ($-0.34$). Along $z_1$, changes with long titles and very active owners ($-0.42$ and $-0.41$) lie on the left, and changes from owners with many high-effort changes (0.41) lie on the right. In the few-shot space, $z_2$ mainly reflects the size of the change and how widely it is spread over files (added lines 0.44, entropy 0.39), and $z_1$ again separates owners with many previous changes (0.33) from owners with many high-effort changes ($-0.36$).

\textbf{Finding \#9: Changes submitted by automated accounts are the hardest for almost all LLMs.} In the zero-shot space, quadrant Q3 gathers changes whose owners have a median of 10{,}000 previous changes and almost never needed more than two patch sets (median share 0.02). Three automated accounts, the Qt Cherry-pick Bot and two Android build accounts, own 219 of its 294 changes (74\%). Q3 also holds 56\% Android changes and 32\% merges, against 34\% and 9\% overall, and the longest titles (median 62 characters). Every LLM except Mixtral has its lowest mean Jaccard there. GPT-4o and Gemini drop to 0.66 and 0.65, against 0.77--0.82 in the other quadrants, and CodeLlama, Llama, Qwen and Gemma drop to 0.23--0.50. DeepSeek drops the least (0.74, against 0.79--0.81 elsewhere). In the few-shot space, changes with the same owner profile lie in Q4 (a median of 10{,}000 previous changes and a high-effort share of 0.02; 50\% Android and 22\% merges). The three top LLMs again score lowest there, but the gap is smaller (0.72--0.78, against 0.74--0.82 elsewhere).

\textbf{Finding \#10: The top LLMs perform evenly across the instance space, whereas each weaker LLM does best in its own region.} DeepSeek's mean Jaccard stays between 0.74 and 0.81 across the zero-shot quadrants and between 0.78 and 0.82 across the few-shot ones, and GPT-4o and Gemini drop only in the bot region (Finding~\#9). The weaker LLMs do best in different regions. In the zero-shot space, Mixtral and Gemma score highest (0.60) in Q4, which gathers small changes (a median of 4 added lines) with short descriptions (median 150 characters), 58\% of them resource changes. CodeLlama scores highest in Q2 (0.45), which gathers the largest changes (a median of 36 added lines and two source files) with the longest descriptions (median 763 characters), 56\% of them bug fixes.

\begin{figure*}[!htbp]
\centering
\begin{subfigure}[b]{0.19\textwidth}\centering\includegraphics[width=\linewidth]{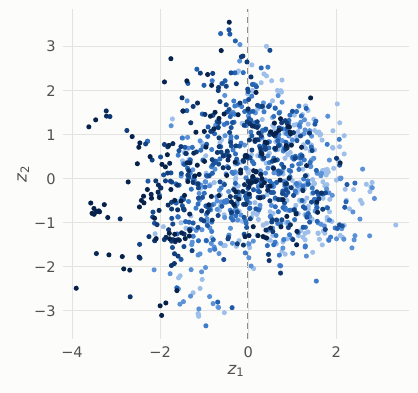}\caption{Deleted lines}\end{subfigure}
\hfill
\begin{subfigure}[b]{0.19\textwidth}\centering\includegraphics[width=\linewidth]{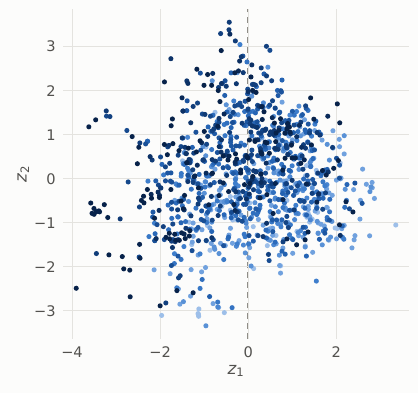}\caption{Added lines}\end{subfigure}
\hfill
\begin{subfigure}[b]{0.19\textwidth}\centering\includegraphics[width=\linewidth]{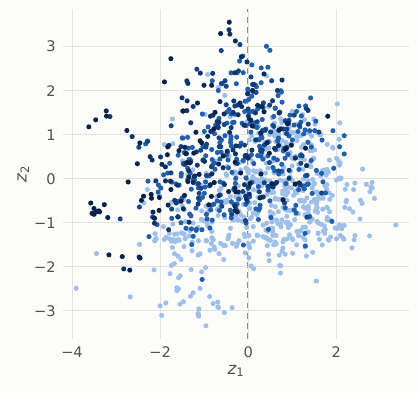}\caption{Source files}\end{subfigure}
\hfill
\begin{subfigure}[b]{0.19\textwidth}\centering\includegraphics[width=\linewidth]{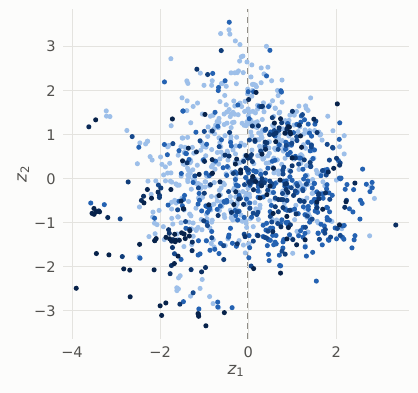}\caption{Other files}\end{subfigure}
\hfill
\begin{subfigure}[b]{0.19\textwidth}\centering\includegraphics[width=\linewidth]{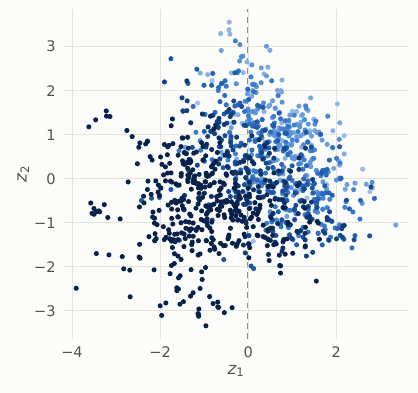}\caption{Owner's previous changes}\end{subfigure}
\\[4pt]
\begin{subfigure}[b]{0.19\textwidth}\centering\includegraphics[width=\linewidth]{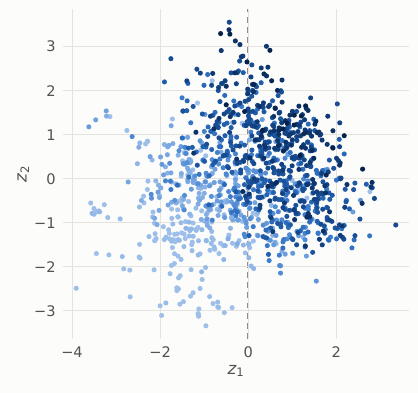}\caption{Owner's high-effort share}\end{subfigure}
\hfill
\begin{subfigure}[b]{0.19\textwidth}\centering\includegraphics[width=\linewidth]{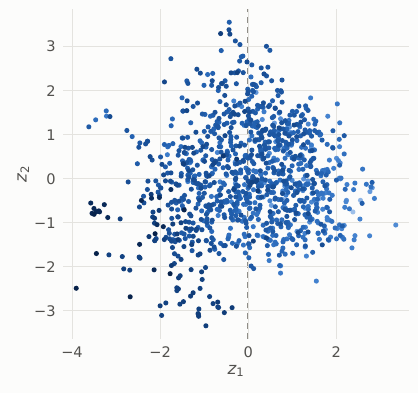}\caption{Title length}\end{subfigure}
\hfill
\begin{subfigure}[b]{0.19\textwidth}\centering\includegraphics[width=\linewidth]{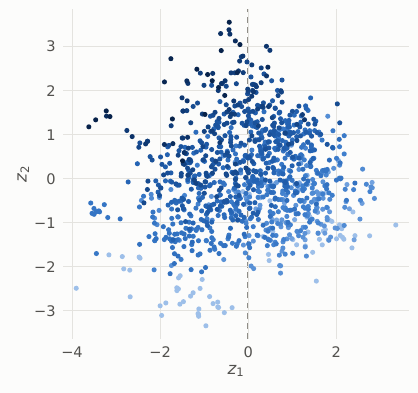}\caption{Description length}\end{subfigure}
\hfill
\begin{subfigure}[b]{0.19\textwidth}\centering\includegraphics[width=\linewidth]{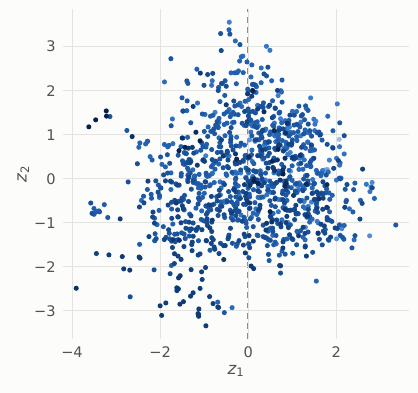}\caption{Token density}\end{subfigure}
\hfill
\begin{subfigure}[b]{0.19\textwidth}\centering\includegraphics[width=\linewidth]{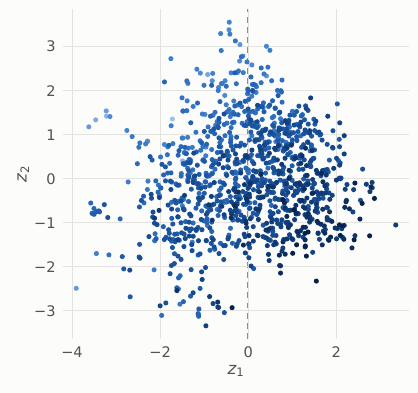}\caption{Lexical diversity}\end{subfigure}
\\[4pt]
\includegraphics[width=0.45\textwidth]{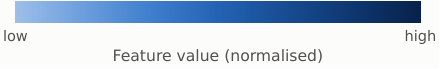}
\caption{Distribution of the features selected by ISA in the zero-shot instance space (values normalized by ISA).}
\label{fig:feature-dist-zero}
\end{figure*}

\begin{figure*}[!htbp]
\centering
\begin{subfigure}[b]{0.19\textwidth}\centering\includegraphics[width=\linewidth]{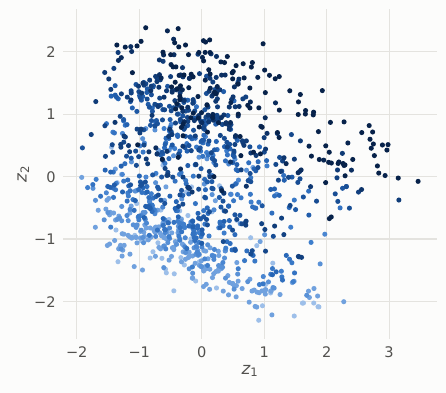}\caption{Added lines}\end{subfigure}
\hfill
\begin{subfigure}[b]{0.19\textwidth}\centering\includegraphics[width=\linewidth]{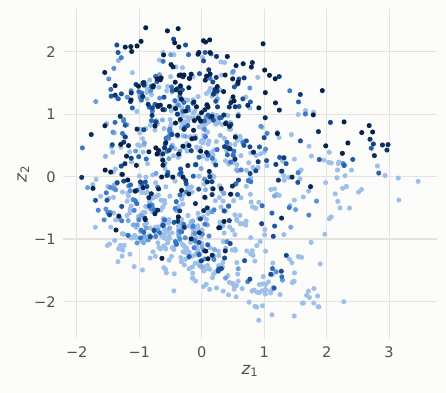}\caption{Share of methods touched}\end{subfigure}
\hfill
\begin{subfigure}[b]{0.19\textwidth}\centering\includegraphics[width=\linewidth]{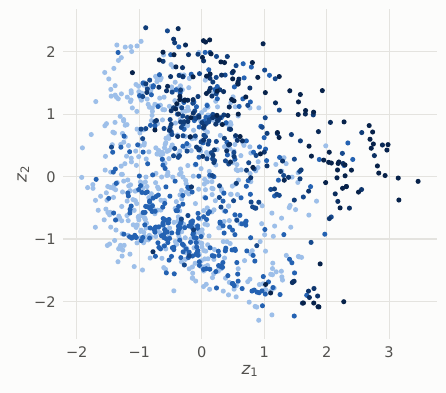}\caption{Other files}\end{subfigure}
\hfill
\begin{subfigure}[b]{0.19\textwidth}\centering\includegraphics[width=\linewidth]{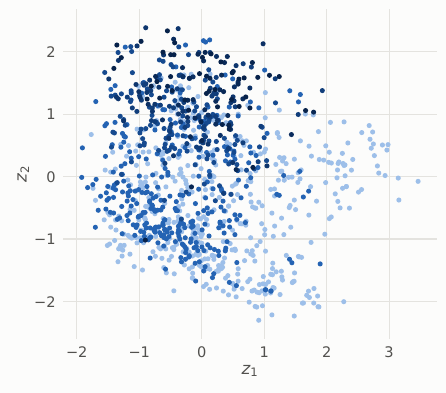}\caption{Files changed (90 days)}\end{subfigure}
\hfill
\begin{subfigure}[b]{0.19\textwidth}\centering\includegraphics[width=\linewidth]{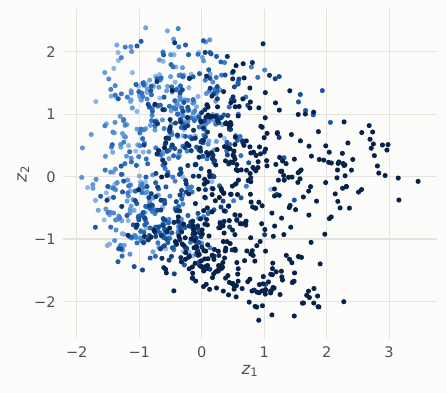}\caption{Owner's previous changes}\end{subfigure}
\\[4pt]
\begin{subfigure}[b]{0.19\textwidth}\centering\includegraphics[width=\linewidth]{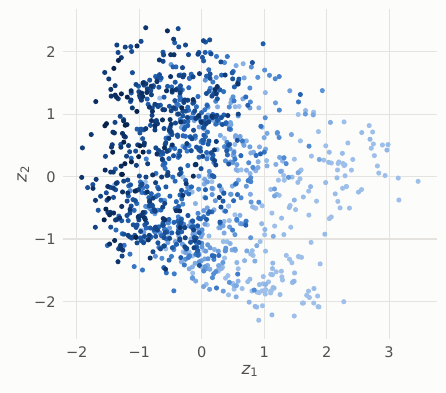}\caption{Owner's high-effort share}\end{subfigure}
\hfill
\begin{subfigure}[b]{0.19\textwidth}\centering\includegraphics[width=\linewidth]{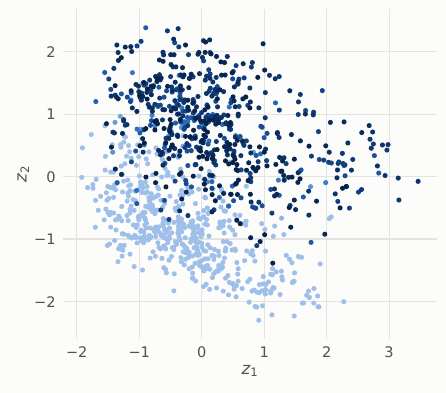}\caption{Change entropy}\end{subfigure}
\hfill
\begin{subfigure}[b]{0.19\textwidth}\centering\includegraphics[width=\linewidth]{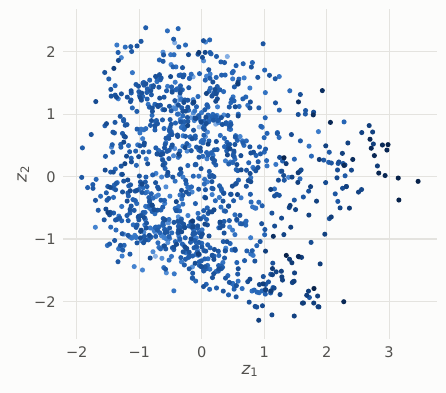}\caption{Title length}\end{subfigure}
\hfill
\begin{subfigure}[b]{0.19\textwidth}\centering\includegraphics[width=\linewidth]{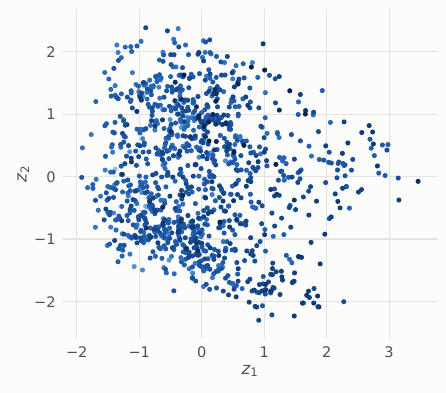}\caption{Token density}\end{subfigure}
\hfill
\begin{subfigure}[b]{0.19\textwidth}\centering\includegraphics[width=\linewidth]{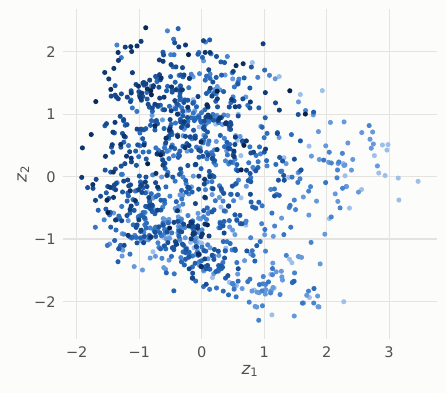}\caption{Number of clauses}\end{subfigure}
\\[4pt]
\includegraphics[width=0.45\textwidth]{legend_feature.pdf}
\caption{Distribution of the features selected by ISA in the few-shot instance space (values normalized by ISA).}
\label{fig:feature-dist-few}
\end{figure*}

Figures~\ref{fig:feature-dist-zero} and~\ref{fig:feature-dist-few} show how each selected feature varies across the two spaces.

\textbf{Finding \#11: Removing the commit message lowers performance, yet DeepSeek with only the code still outperforms GraphCodeBERT with the full input.} Table~\ref{tab:rq3-ablation} shows that the title is the most important field: removing it lowers the macro-F1 of DeepSeek by 0.080 (zero-shot) and 0.100 (few-shot), mostly for merge, whose titles usually name the merge. Removing the description, the changed files, or the diff alone changes macro-F1 by at most 0.024. Keeping only the code (changed files and diff) causes the largest drop, 0.179 (zero-shot) and 0.153 (few-shot), mainly for merge and bug, while keeping only the commit message lowers it by 0.076 and 0.032. GraphCodeBERT follows the same trend, with drops of 0.131 for the code only, 0.104 without the title, and 0.060 for the commit message only. All effect sizes are negligible, except for GraphCodeBERT with only the code ($\delta = -0.21$, small). Without any textual description, DeepSeek still performs well from the changed files and diff alone, reaching 0.612 (zero-shot) and 0.642 (few-shot), above GraphCodeBERT with the full input (0.557). GraphCodeBERT, in contrast, falls to 0.426 with the code only. The LLM therefore infers the intent from the code itself, so its advantage does not depend only on the commit message.

\begin{table}[t]
\centering
\footnotesize
\caption{Macro-F1 of DeepSeek and GraphCodeBERT with the full prompt, with each field of the change removed.}
\label{tab:rq3-ablation}
\setlength{\tabcolsep}{6pt}
\begin{adjustbox}{max width=\linewidth,max totalheight=0.88\textheight}
\begin{tabular}{l ccc}
\toprule
\rowcolor{headerblack}
\color{white}\textbf{Prompt} & \color{white}\textbf{DeepSeek (zs)} & \color{white}\textbf{DeepSeek (fs)} & \color{white}\textbf{GraphCodeBERT} \\
\midrule
Full prompt & 0.791 & 0.795 & 0.557 \\
\rowcolor{rowgray}
Without title & \textbf{0.711} & \textbf{0.695} & \textbf{0.452} \\
Without description & 0.770 & \textbf{0.771} & \textbf{0.541} \\
\rowcolor{rowgray}
Without changed files & 0.783 & 0.803 & \textbf{0.466} \\
Without diff & 0.768 & 0.802 & \textbf{0.492} \\
\midrule
\rowcolor{rowgray}
Title + description & \textbf{0.715} & \textbf{0.763} & \textbf{0.497} \\
Changed files + diff & \textbf{0.612} & \textbf{0.642} & \textbf{0.426}$^{*}$ \\
\bottomrule
\end{tabular}
\end{adjustbox}
\end{table}

\begin{figure}[t]
\centering
\begin{subfigure}[t]{0.48\textwidth}\centering\includegraphics[width=\linewidth]{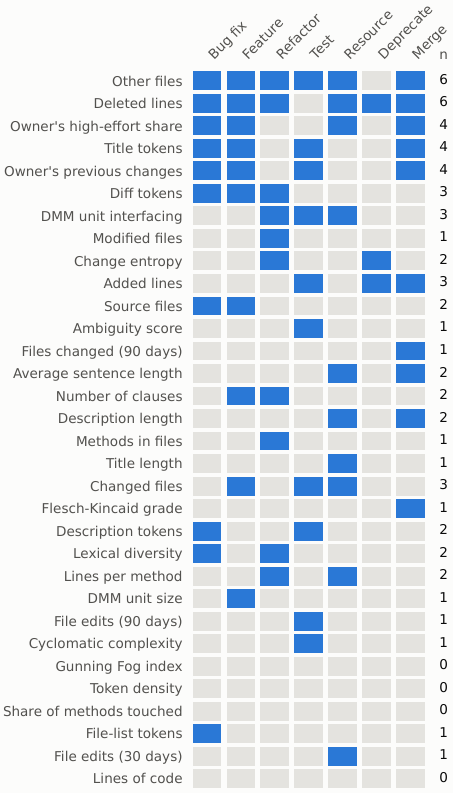}\caption{Zero-shot}\end{subfigure}\hfill
\begin{subfigure}[t]{0.48\textwidth}\centering\includegraphics[width=\linewidth]{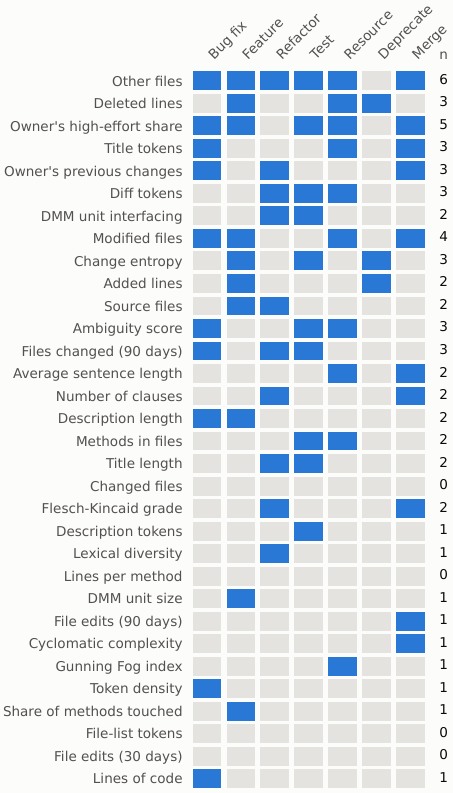}\caption{Few-shot}\end{subfigure}
\caption{Features selected by ISA in the instance space of each intent.}
\label{fig:feature-frequency}
\end{figure}

\textbf{Finding \#12: Each intent relies on its own features, but the changed file types and the owner's history matter for almost all of them.} Figure~\ref{fig:feature-frequency} shows the features that ISA selects in the instance space of each intent. In both settings, the share of changed files of unspecified types is selected for every intent except deprecate, and at least one of the two owner-history features (the owner's previous changes and high-effort share) is selected for five intents under zero-shot and six under few-shot prompting. The other features depend on the intent. For resource and merge, three of the selected features describe the text of the title or description (e.g., its length, sentence length, or readability) in both settings, and merge also relies on three history features, which agrees with the automated accounts that submit most merges (Finding~\#9). Refactor relies mostly on the structure of the code under zero-shot prompting (methods, lines per method, change entropy, and DMM unit interfacing). Deprecate, the rarest intent (45 changes), is described by only three features in both settings, all about the size and spread of the change (deleted lines, added lines, and change entropy): ISA finds few features that separate the changes on which the LLMs get deprecate right from those on which they miss it.

\begin{tcolorbox}[colback=gray!10, colframe=gray!80!black, title=RQ3 Summary]The hardest changes for the LLMs come from automated accounts. Elsewhere, the top LLMs perform evenly, while each weaker LLM does best in its own region, for example small resource changes for Mixtral and Gemma. The title is the field of the prompt that matters most, and each intent relies on its own features, but the changed file types and the owner's history matter for almost all of them.
\end{tcolorbox}

\subsection{RQ4 Results: Strengths and Weaknesses of the LLMs}

\begin{figure*}[!htbp]
\centering
\begin{subfigure}[b]{0.235\textwidth}\centering\includegraphics[width=\linewidth]{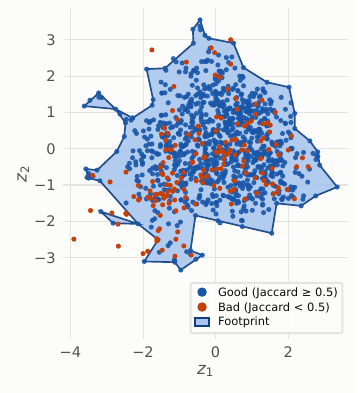}\caption{GPT-4o}\end{subfigure}
\hfill
\begin{subfigure}[b]{0.235\textwidth}\centering\includegraphics[width=\linewidth]{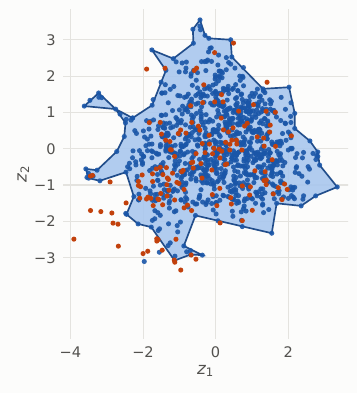}\caption{Gemini}\end{subfigure}
\hfill
\begin{subfigure}[b]{0.235\textwidth}\centering\includegraphics[width=\linewidth]{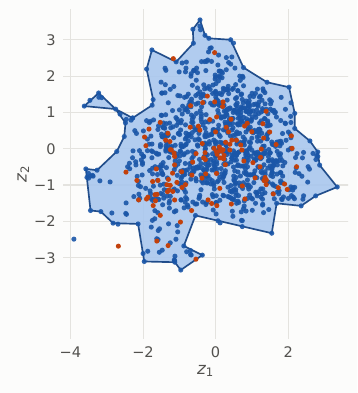}\caption{DeepSeek}\end{subfigure}
\hfill
\begin{subfigure}[b]{0.235\textwidth}\centering\includegraphics[width=\linewidth]{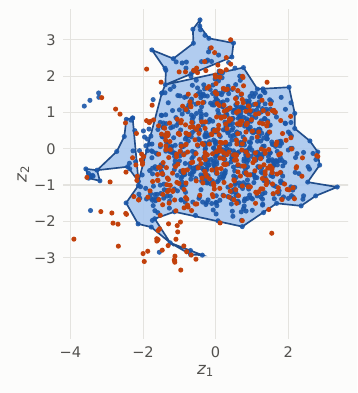}\caption{Qwen}\end{subfigure}
\\[4pt]
\begin{subfigure}[b]{0.235\textwidth}\centering\includegraphics[width=\linewidth]{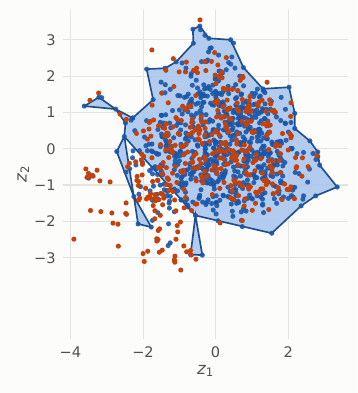}\caption{Gemma}\end{subfigure}
\hfill
\begin{subfigure}[b]{0.235\textwidth}\centering\includegraphics[width=\linewidth]{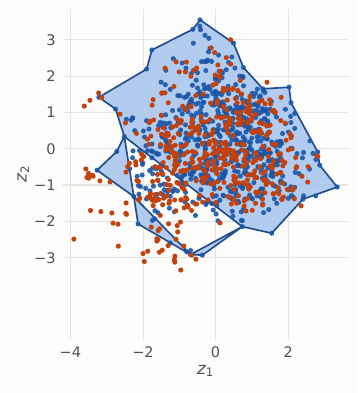}\caption{Llama}\end{subfigure}
\hfill
\begin{subfigure}[b]{0.235\textwidth}\centering\includegraphics[width=\linewidth]{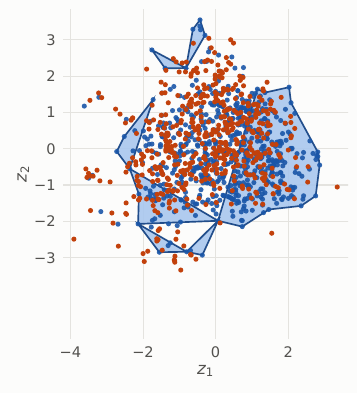}\caption{Mixtral}\end{subfigure}
\hfill
\begin{subfigure}[b]{0.235\textwidth}\centering\includegraphics[width=\linewidth]{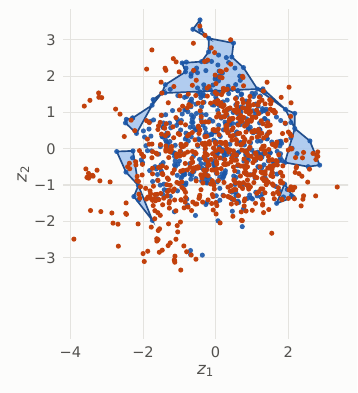}\caption{CodeLlama}\end{subfigure}
\\[4pt]
\caption{Footprints of the LLMs (blue regions) in the zero-shot instance space. Blue points are changes with a Jaccard score of at least 0.5 (good), orange points changes below 0.5 (bad).}
\label{fig:llm-perf-zero}
\end{figure*}

\begin{figure*}[!htbp]
\centering
\begin{subfigure}[b]{0.235\textwidth}\centering\includegraphics[width=\linewidth]{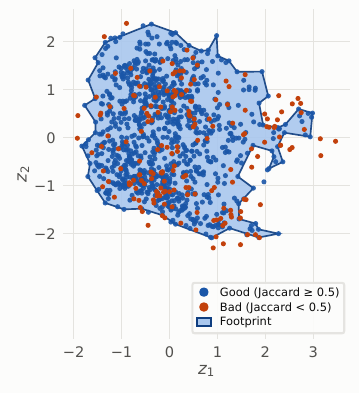}\caption{GPT-4o}\end{subfigure}
\hfill
\begin{subfigure}[b]{0.235\textwidth}\centering\includegraphics[width=\linewidth]{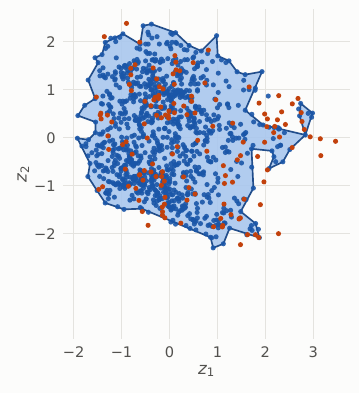}\caption{Gemini}\end{subfigure}
\hfill
\begin{subfigure}[b]{0.235\textwidth}\centering\includegraphics[width=\linewidth]{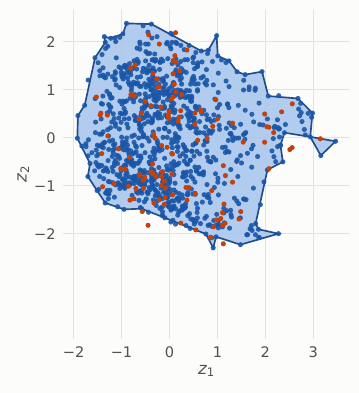}\caption{DeepSeek}\end{subfigure}
\hfill
\begin{subfigure}[b]{0.235\textwidth}\centering\includegraphics[width=\linewidth]{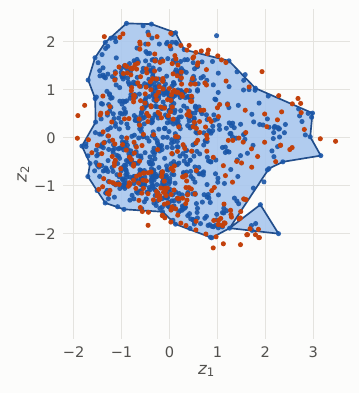}\caption{Qwen}\end{subfigure}
\\[4pt]
\begin{subfigure}[b]{0.235\textwidth}\centering\includegraphics[width=\linewidth]{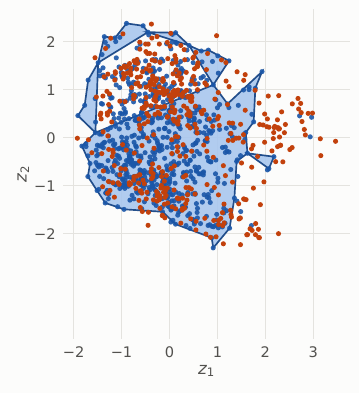}\caption{Gemma}\end{subfigure}
\hfill
\begin{subfigure}[b]{0.235\textwidth}\centering\includegraphics[width=\linewidth]{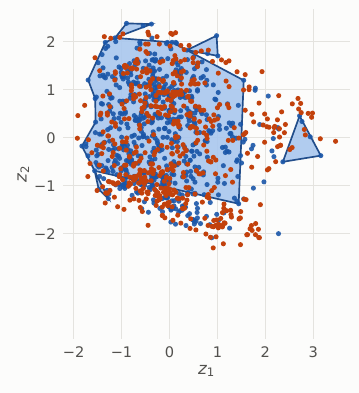}\caption{Llama}\end{subfigure}
\hfill
\begin{subfigure}[b]{0.235\textwidth}\centering\includegraphics[width=\linewidth]{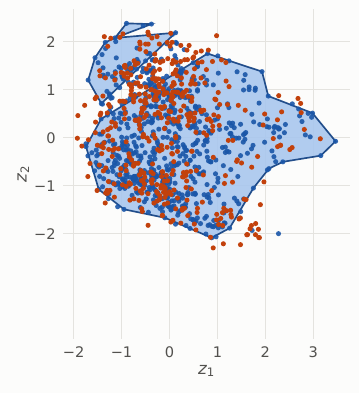}\caption{Mixtral}\end{subfigure}
\hfill
\begin{subfigure}[b]{0.235\textwidth}\centering\includegraphics[width=\linewidth]{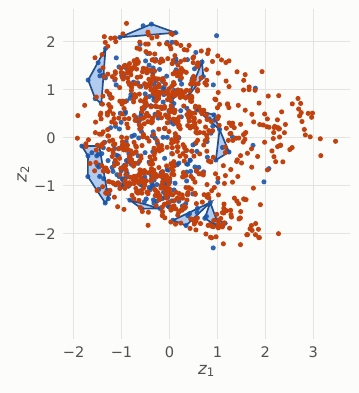}\caption{CodeLlama}\end{subfigure}
\\[4pt]
\caption{Footprints of the LLMs (blue regions) in the few-shot instance space. Blue points are changes with a Jaccard score of at least 0.5 (good), orange points changes below 0.5 (bad).}
\label{fig:llm-perf-few}
\end{figure*}

Table~\ref{tab:isa} reports the footprint measures of each LLM in both settings, and Figures~\ref{fig:llm-perf-zero} and~\ref{fig:llm-perf-few} show the footprints.

\begin{table}[ht]
\centering
\caption{Footprints of the LLMs in the zero-shot and few-shot instance spaces: area ($\alpha$), density ($d$), and purity ($p$) of the ``good'' (G) and ``best'' (B) footprints. The highest area and purity in each setting are in bold.}
\label{tab:isa}
\footnotesize
\begin{adjustbox}{max width=\linewidth,max totalheight=0.88\textheight}
\begin{tabular}{ l l r r r r r r }
\toprule
\rowcolor{headerblack}
\color{white}\textbf{Setting} & \color{white}\textbf{LLM} & \multicolumn{3}{c}{\color{white}\textbf{``Good''}} & \multicolumn{3}{c}{\color{white}\textbf{``Best''}} \\
\rowcolor{headerblack}
 & & \color{white}$\alpha_G$ & \color{white}$d_G$ & \color{white}$p_G$ & \color{white}$\alpha_B$ & \color{white}$d_B$ & \color{white}$p_B$ \\
\midrule
\multirow{8}{*}{\textbf{Zero-shot}} & GPT-4o & 0.933 & 1.060 & 0.860 & 0.018 & 0.243 & \textbf{1.000} \\
 & Gemini & 0.873 & 1.118 & 0.886 & 0.004 & 1.324 & 0.667 \\
 & DeepSeek & \textbf{0.976} & 1.022 & \textbf{0.894} & \textbf{0.115} & 0.614 & 0.700 \\
 & Qwen & 0.747 & 1.246 & 0.680 & 0.000 & 0.000 & 0.000 \\
 & Gemma & 0.768 & 1.161 & 0.690 & 0.017 & 0.818 & 0.625 \\
 & Llama & 0.831 & 1.031 & 0.614 & 0.006 & 2.099 & 0.643 \\
 & Mixtral & 0.383 & 1.006 & 0.664 & 0.019 & 1.446 & 0.710 \\
 & CodeLlama & 0.138 & 0.844 & 0.626 & 0.000 & 0.000 & 0.000 \\
\midrule
\multirow{8}{*}{\textbf{Few-shot}} & GPT-4o & 0.891 & 1.079 & 0.863 & 0.034 & 0.798 & 0.774 \\
 & Gemini & 0.894 & 1.082 & 0.898 & 0.048 & 0.669 & 0.667 \\
 & DeepSeek & \textbf{1.009} & 0.983 & \textbf{0.899} & \textbf{0.066} & 0.846 & \textbf{0.825} \\
 & Qwen & 0.970 & 0.999 & 0.721 & 0.034 & 0.448 & 0.706 \\
 & Gemma & 0.585 & 1.129 & 0.709 & 0.003 & 2.383 & 0.750 \\
 & Llama & 0.653 & 1.098 & 0.611 & 0.025 & 1.465 & 0.634 \\
 & Mixtral & 0.876 & 0.985 & 0.641 & 0.023 & 1.210 & 0.656 \\
 & CodeLlama & 0.070 & 1.014 & 0.638 & 0.000 & 0.000 & 0.000 \\
\bottomrule
\end{tabular}
\end{adjustbox}
\end{table}

\textbf{Finding \#13: DeepSeek has the largest and purest footprint in both settings, followed by GPT-4o and Gemini.} DeepSeek's good footprint covers almost the whole instance space ($\alpha_G=0.976$ zero-shot and $1.009$ few-shot\footnote{The area is measured relative to the area covered by all the changes, so a footprint that extends slightly beyond them can exceed 1.}) with the highest purity ($p_G=0.894$ and $0.899$). GPT-4o and Gemini also cover most of the space ($\alpha_G=0.873$--$0.933$) with a similar purity ($0.860$--$0.898$). DeepSeek also has the largest best footprint in both settings ($\alpha_B=0.115$ and $0.066$, against at most $0.048$ for the other LLMs): it is the only LLM that clearly outperforms all the others in a region of the space. These results agree with RQ1, where the three LLMs form the top group and DeepSeek ranks first.

\textbf{Finding \#14: The open-weight LLMs can cover large regions, but their footprints are much less pure.} In the zero-shot space, Llama's footprint covers 83\% of the space ($\alpha_G=0.831$), but only 61\% of the changes inside it are good ($p_G=0.614$). In the few-shot space, Qwen covers almost the whole space ($\alpha_G=0.970$) with a purity of $0.721$. Overall, the purity of the open-weight LLMs ranges from $0.611$ to $0.721$, against $0.860$--$0.899$ for the top three LLMs. A large footprint therefore does not mean that an open-weight LLM can be trusted in that region: good and bad changes are mixed inside it. Few-shot prompting changes the footprints in the same direction as the scores in RQ1: it enlarges those of Qwen ($0.747$ to $0.970$) and Mixtral ($0.383$ to $0.876$), and shrinks those of Gemma ($0.768$ to $0.585$) and Llama ($0.831$ to $0.653$).

\textbf{Finding \#15: CodeLlama has the smallest footprint and no region where it is the best LLM.} CodeLlama's good footprint covers only 14\% of the zero-shot space and 7\% of the few-shot space ($\alpha_G=0.138$ and $0.070$), and it has no best footprint in either setting ($\alpha_B=0$). This agrees with RQ1, where CodeLlama forms the lowest group, and shows that it is not a viable choice for intent classification, whatever the region of the space.

\begin{figure*}[!htbp]
\centering
\begin{subfigure}[b]{0.48\textwidth}\centering\includegraphics[width=\linewidth]{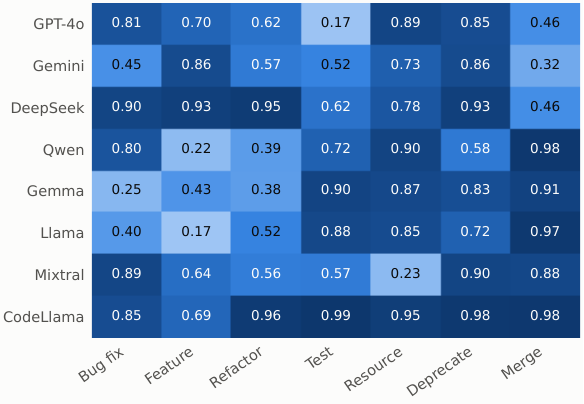}\caption{False-negative rate (missed intents)}\end{subfigure}
\hfill
\begin{subfigure}[b]{0.48\textwidth}\centering\includegraphics[width=\linewidth]{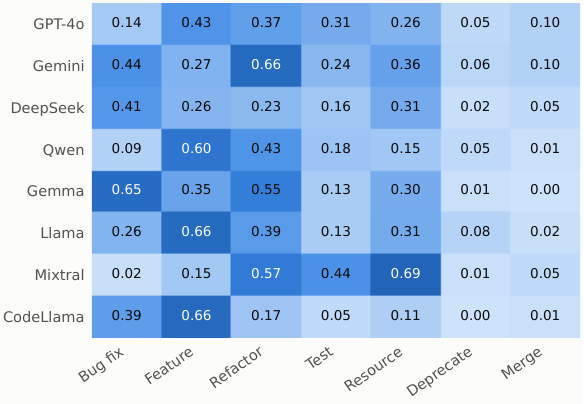}\caption{False-positive rate (added intents)}\end{subfigure}
\caption{Per-intent error rates computed only on the changes that each LLM fails to classify (Jaccard below 0.5), zero-shot prompting.}
\label{fig:rq4-failure-zero}
\end{figure*}

\begin{figure*}[!htbp]
\centering
\begin{subfigure}[b]{0.48\textwidth}\centering\includegraphics[width=\linewidth]{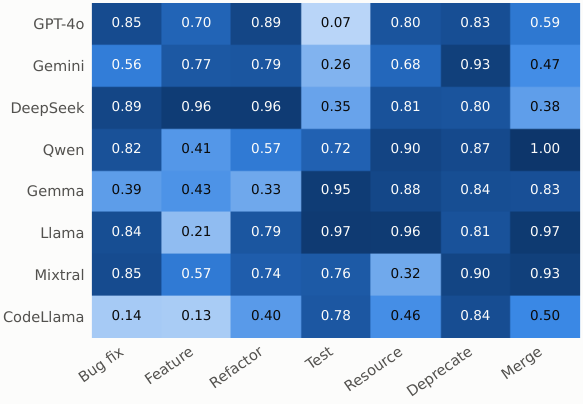}\caption{False-negative rate (missed intents)}\end{subfigure}
\hfill
\begin{subfigure}[b]{0.48\textwidth}\centering\includegraphics[width=\linewidth]{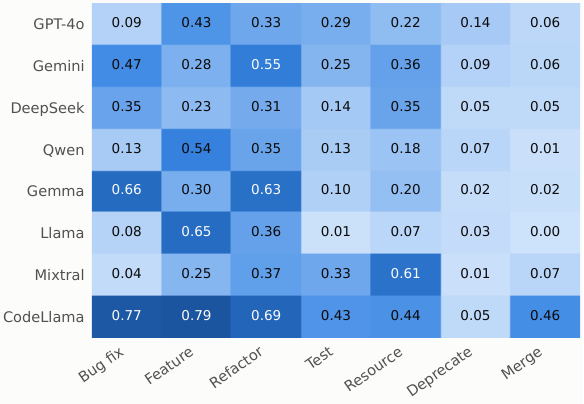}\caption{False-positive rate (added intents)}\end{subfigure}
\caption{Per-intent error rates computed only on the changes that each LLM fails to classify (Jaccard below 0.5), few-shot prompting.}
\label{fig:rq4-failure-few}
\end{figure*}

Figures~\ref{fig:rq4-failure-zero} and~\ref{fig:rq4-failure-few} show, for the changes that each LLM fails to classify, how often it misses each intent and how often it adds it. DeepSeek fails on the fewest changes (121 zero-shot and 119 few-shot), followed by Gemini (148 and 139) and GPT-4o (169 and 188), while the open-weight LLMs fail on 343 to 839 changes.

\textbf{Finding \#16: When the LLMs fail, they mostly miss intents rather than add them; deprecate and resource are the intents they miss most often, and feature and refactor the ones they add most often.} On its failed changes, DeepSeek misses bug, feature, refactor, resource and deprecate 78\%--96\% of the time in both settings, but adds them at most 41\% of the time: its failures come almost only from missing intents, in line with its conservative labeling in RQ1. Deprecate is missed in 58\%--98\% of the failed changes that have it in the zero-shot setting, depending on the LLM, and resource in 73\%--95\% for all LLMs except Mixtral, which instead adds resource too often (false-positive rate $0.69$). Feature and refactor are the intents that the LLMs add most often when they are absent (false-positive rates of up to $0.66$ in the zero-shot setting), which explains the low precision of refactor in RQ1. Merges separate the top LLMs from the open-weight LLMs: on failed changes, the top three miss merges in 32\%--46\% of the cases in the zero-shot setting, against 88\%--98\% for the open-weight LLMs; 80\% of the merges (82 of 103) come from the automated accounts of the hardest region (Finding~\#9). Few-shot prompting leaves this error profile largely unchanged, with one exception: CodeLlama, which mostly misses intents in the zero-shot setting, adds them in the few-shot setting (false-positive rates of $0.69$--$0.79$ for bug, feature and refactor), consistent with the jump in its number of predicted labels in RQ1.

\begin{tcolorbox}[colback=gray!10, colframe=gray!80!black, title=RQ4 Summary]DeepSeek has the largest and purest footprint in both settings, followed by GPT-4o and Gemini. The open-weight LLMs can cover large regions, but their footprints mix good and bad changes. CodeLlama has no region where it is the best LLM, so it is not a viable choice. When the LLMs fail, they mostly miss intents rather than add them, deprecate and resource are missed most often, and feature and refactor are added most often.
\end{tcolorbox}

\section{Implications}
\label{implication}
This section derives the implications for researchers, practitioners, and tool builders.

\textbf{DeepSeek's small lead comes from robustness on hard changes rather than a higher average.} In RQ1, DeepSeek's lead over GPT-4o and Gemini is statistically significant but negligible in size (Finding~\#1). The instance spaces show where it comes from. DeepSeek is the most uniform LLM across the instance space and the one that drops least on the hardest changes (mean Jaccard 0.74 in the region of automated changes, against 0.79--0.81 elsewhere; Findings~\#9 and~\#10), and it is the only LLM with a sizeable best footprint ($\alpha_B=0.115$ and $0.066$, against at most $0.048$ for the others; Finding~\#13). Its advantage therefore lies less in its average score than in the regions where the other LLMs fail.

\textbf{How an LLM labels determines how it fails.} DeepSeek labels conservatively: it assigns 1.27--1.29 labels per change, so its precision exceeds its recall (Finding~\#1). As a result, it scores lower on multi-label changes (Section~\ref{sec:rq1-results}), and its failures come almost only from missed intents (Finding~\#16). GPT-4o and Gemini assign more labels than the ground truth (1.51--1.69 per change; Finding~\#1), which explains the low precision of refactor (Finding~\#4) and why feature and refactor are the intents most often added when absent (Finding~\#16). The two kinds of LLMs therefore make complementary errors.

\textbf{What makes a change hard is its nature, not its length.} Removing the diff or the list of changed files from the prompt barely changes performance (Finding~\#11), and few-shot examples do not meaningfully change the top LLMs (Finding~\#2). The difficulty lies instead in who submitted the change (Finding~\#9) and in rare intents that are hard to define: deprecate is the hardest intent for the top LLMs (Findings~\#4 and~\#16), and also the one on which the annotators agreed least (Cohen's Kappa 0.42; Table~\ref{tab:kappa-agreement}).

\subsection{Implications for Researchers}
\textit{Report where models fail, not only how well they perform on average.} Our results show that average metrics hide where the LLMs fail. ISA locates these failures; we therefore encourage researchers to complement aggregate metrics with instance-level analyses such as ISA. Future work could look for features that better explain the hard changes, for example features that describe the meaning of the diff or how well the title matches the code. Moreover, when the LLMs fail, they mostly miss intents, especially deprecate and resource, and few-shot examples change little. Prompts that target the rare intents, for example with more precise definitions or with a separate question per intent, are worth studying. Finally, our study covers three projects that use Gerrit; whether our findings hold in other projects and review platforms remains open.

\subsection{Implications for Practitioners}
\textit{Choose one of the top LLMs, and check its predictions where it is known to fail.} DeepSeek, GPT-4o, and Gemini form the top group and have the largest and purest footprints. Among them, DeepSeek is the most uniform across the instance space and the least affected by the hardest changes. Teams that need a locally hosted model, for privacy or cost reasons, can use Qwen, the strongest open-weight LLM, with care: it scores at least 0.13 macro-F1 below the top group, and its footprint mixes good and bad predictions. Few-shot prompting improves Qwen slightly, but brings no meaningful gain for the top LLMs, so zero-shot prompting is enough for them. CodeLlama is not a viable choice: it forms the lowest group and has no region where it is the best LLM. Whatever the LLM, practitioners should check its predictions on changes from automated accounts, such as bot merges and cherry-picks, and on deprecate changes, which all LLMs often miss. Finally, longer titles are associated with lower performance, so short and focused titles may help.

\subsection{Implications for Tool Builders}
\textit{Use the instance space to choose a model and to warn reviewers.} First, a tool can compute the features of a new change, place it in the instance space, and use the footprints to choose the LLM, or to warn the reviewer when the change falls in a region where no LLM is reliable. Second, changes from automated accounts can be recognized from their owner, so a tool can flag them or handle them separately instead of relying on the LLM alone. Third, since the LLMs mostly miss intents rather than add them, a tool can ask the LLM a second, intent-specific question for the intents it most often misses, such as deprecate and resource, and show the answer to the reviewer for confirmation. Finally, the ISA maps can be shown to developers to explain in which kinds of changes a prediction can be trusted.

\section{Threats to Validity}
\label{thread}
In this section, we discuss potential threats to the validity of our findings and outline the steps taken to mitigate them.

\subsection{Construct Validity}
Construct validity concerns whether our measures capture what we intend to measure. First, the ground truth is a proxy for the developer's actual intent: the labels are assigned by annotators from the information available in each change, not by the developers themselves. Agreement before discussion was moderate, and a third annotator resolved the disagreements, intents that are hard to tell apart for annotators, such as deprecate, may also be hard to define precisely. Second, the seven categories of Wang et al.~\cite{wang2021large} are one possible taxonomy; a finer-grained taxonomy could lead to different results. Third, our measures of performance involve choices. We use macro-F1 as our primary metric so that rare intents count as much as frequent ones, and we complement it with micro-F1, MCC, and the per-change Jaccard score. In ISA, a prediction is considered good when its Jaccard score is at least 0.5, another threshold would change the footprints, but not the scores on which our statistical tests are based.

\subsection{Internal Validity}
\textit{Labeling.} The ground truth comes from manual labeling, which involves some subjectivity. Two annotators labeled each change independently, following the definitions of Wang et al.~\cite{wang2021large}. Their agreement before discussion was moderate. This shows that some intents are hard to tell apart even for humans. To reduce this threat, a third experienced annotator resolved the 524 changes on which the two annotators disagreed. The low agreement on deprecate may also partly explain why it is the hardest intent for the LLMs.

\textit{Prompts and decoding.} LLMs can be sensitive to the wording of the prompt. We used the same prompt template for all LLMs, and decoded deterministically: greedy decoding for the open-weight LLMs and a temperature of 0 for the API models. Providers do not guarantee deterministic serving, so repeated API calls may give slightly different outputs; we therefore release all raw outputs.

\textit{Data leakage.} Proprietary LLMs are trained on large-scale web corpora and may therefore have encountered some of the code changes included in our dataset. To mitigate this risk, we sampled recent changes introduced after the knowledge cutoffs reported by the model providers (Table~\ref{tab:study_subjects}). When an official knowledge cutoff was unavailable, we used the model's release date as an upper bound, assuming that its training data predates its release. However, this mitigation could not be reliably applied to DeepSeek-V4.1-Flash, for which no official knowledge cutoff is available. Furthermore, the ground-truth intent labels were independently annotated by our team and have not been publicly released. Thus, even if a model encountered a code change during training, it would not necessarily have access to its corresponding intent label. Nevertheless, we cannot entirely rule out potential exposure to some evaluated changes during pre-training, a limitation common to empirical evaluations of LLMs.

\textit{Baselines.} The training data of the baselines is small: when two projects are used for training and the third for testing, each fold has 604--610 training changes. This may disadvantage encoders such as BERT, RoBERTa, CodeBERT, and GraphCodeBERT, which usually need larger data sets to be fine-tuned. The gap between the LLMs and these baselines should be read with this constraint in mind; baselines trained on larger corpora may narrow it. The encoders also receive less input than the LLMs: their 512-token limit truncates 74\%--77\% of the changes, mostly within the diff, whereas the context windows of the top LLMs truncate at most 2.2\%. This difference could explain part of the gap. However, the title and description, which the encoders keep in full for at least 97\% of the changes, are the fields that matter most, and removing the diff from the prompt of DeepSeek does not significantly change its performance (Finding~\#11). Moreover, fine-tuning an open-weight LLM, such as Llama or Gemma, on the same training changes could narrow the gap with the top LLMs, and we leave it to future work.

\textit{Instance Space Analysis.} The instance space depends on the features~\cite{neelofar2022instance}. A different feature set could give a different map and different footprints. To limit this threat, we used 43 features from prior work that describe the structure, complexity, history, and text of each change, and let ISA select the most informative ones. The map also depends on the projection: projecting the features into two dimensions may distort their topology. To limit this effect, we use PILOT, the standard projection of ISA~\cite{smith2023instance}, which keeps, among 30 candidate projections, the one that best preserves the pairwise distances between the changes (a topological preservation of 0.66 and 0.67 in the two spaces)~\cite{munoz2018instance,neelofar2022instance}. Finally, the footprints depend on the threshold that defines a good prediction (a Jaccard score of at least 0.5); another threshold would change their size.

\subsection{Conclusion Validity}
We use non-parametric tests that do not assume normality: since all models classify the same changes, we rank them with SK-ESD and compare pairs of them with the paired Wilcoxon signed-rank test, and we use the Mann-Whitney U test only for the unpaired comparison of single-label and multi-label changes. We correct for multiple comparisons with Holm's method, and report effect sizes (Cliff's $\delta$) and bootstrap confidence intervals~\cite{arcuri2011practical,kitchenham2017robust}, so that statistically significant but negligible differences are not over-interpreted. Finally, the comparisons per project rely on fewer changes (376--380 per project), and some intents are rare in some projects (e.g., merge has 7 positive changes in OpenStack and 1 in Qt), so per-project and per-intent results are less precise than the pooled ones; we report them with this caveat (Finding~\#3).

\subsection{External Validity}
Concerning the generalization of our findings, we studied three large open-source projects, Android, OpenStack, and Qt, which differ in domain, size, and activity. Our findings may not hold for private repositories, small projects, or projects that use other review platforms. For each project, we randomly sampled changes so that the sample is representative at a 95\% confidence level with a 5\% margin of error, which gives 1,134 changes. Since automated changes are the hardest for the LLMs, the performance of the LLMs may differ in projects with fewer or more automated changes. Some intents are rare: deprecate appears in only 45 changes, and merge in only 8 changes outside Android, so the results for these intents are less stable.

\section{Conclusion}
\label{conclusion}
This paper presents LLM4CCI, an approach that uses LLMs to predict the intent of a code change from both its commit message and its source code modifications. We evaluated eight LLMs, under zero-shot and few-shot prompting, on 1,134 recent code changes from Android, OpenStack, and Qt, and compared the best ones with a keyword heuristic, traditional ML classifiers, and fine-tuned transformer encoders. DeepSeek, GPT-4o, and Gemini form the top group, with a macro-F1 of 0.76--0.80, and outperform all baselines; the strongest baseline, GraphCodeBERT, reaches 0.56. This holds in every project at the change level, although the gap is small or negligible on Qt and OpenStack. The open-weight LLMs perform significantly lower (small to medium effect sizes), and CodeLlama is the weakest. Few-shot prompting does not meaningfully change the top LLMs, and deprecate is the hardest intent.

We then used ISA to study the LLMs at the level of individual changes. Changes submitted by automated accounts are the hardest for almost all LLMs. Elsewhere, the top LLMs perform evenly, whereas each weaker LLM does best in its own region. The title is the field of the prompt that matters most. DeepSeek has the largest and purest footprint, the open-weight LLMs have footprints that mix good and bad predictions, and CodeLlama has no region where it is the best LLM. When the LLMs fail, they mostly miss intents rather than add them. Our contributions include \textit{(i)} a new labeled data set of 1,134 recent code changes, \textit{(ii)} an evaluation of eight closed and open-weight LLMs for multi-label intent classification against heuristic, ML, and transformer-based baselines, and \textit{(iii)} the use of ISA, to find where each LLM succeeds or fails and why. In future work, we plan to study intent-specific prompting for the rare intents, to fine-tune open-weight LLMs on labeled code changes, and to build tools that choose an LLM according to the region of a change in the instance space.

\section*{Declarations}

\vspace{-.05cm}
\textbf{Funding.}
This research was funded by the Natural Sciences and Engineering Research Council of Canada (NSERC), Grant No. RGPIN-2025-05416. Additionally, we thank the Google Research Credits program for providing credits to run the RQ1 experiments.

\vspace{.3cm}
\noindent
\textbf{Ethical Approval.}
Not applicable.

\vspace{.3cm}
\noindent
\textbf{Informed Consent.}
Not applicable.

\vspace{.3cm}
\noindent
\textbf{Author Contributions.} Issam Oukhay: Conceptualization, Methodology, Data curation, Validation, Formal analysis, Writing - original draft, Investigation. Moataz Chouchen: Conceptualization, Methodology, Analysis, Writing - review \& editing, Supervision. Ali Ouni: Conceptualization, Methodology, Validation, Writing - review \& editing, Supervision. Mahi Begoug: Methodology, Interpretation, Validation, Writing - review \& editing. Fatemeh H. Fard: Methodology, Interpretation, Writing - review \& editing.

\vspace{.3cm}
\noindent
\textbf{Data Availability Statement.} We provide our comprehensible replication package of our empirical study including the scripts, datasets and results publicly available at \url{https://zenodo.org/records/24098069}.

\vspace{.3cm}
\noindent
\textbf{Conflict of Interest.} The authors declare that Ali Ouni is a member of the EMSE Editorial Board. The authors declare that they have no conflicts of interest or competing interests.

\vspace{.3cm}
\noindent
\textbf{Clinical Trial Number.}
Clinical trial number: not applicable.

\setlength\bibitemsep{0pt}     %
\setlength\bibhang{0pt}        %
\renewcommand*{\bibfont}{\small\sloppy} %
\printbibliography

\end{document}